\documentclass[11pt,a4paper]{article}
\usepackage[T1]{fontenc}
\usepackage[utf8]{inputenc}
\usepackage{lmodern,amsmath,amssymb,bm,mathrsfs,booktabs}
\usepackage[margin=27mm]{geometry}
\usepackage{tikz}
\usepackage{pgfplots}
\pgfplotsset{compat=1.18}
\usetikzlibrary{arrows.meta,decorations.markings,decorations.pathmorphing,patterns}
\tikzset{
 cc fermion/.style={line width=.65pt,postaction={decorate},
  decoration={markings,mark=at position .55 with {\arrow{Stealth[length=1.8mm,width=1.3mm]}}}},
 cc nucleon/.style={cc fermion,line width=1pt},
 cc weak/.style={line width=.7pt,dash pattern=on 3pt off 2pt},
 cc photon/.style={line width=.65pt,decorate,
  decoration={snake,amplitude=1.1pt,segment length=4.5pt}},
 cc vertex/.style={circle,fill=black,inner sep=1.1pt}
}
\newcommand{\CChandbag}[1]{%
\begin{tikzpicture}[x=.9cm,y=.9cm,font=\small]
 \coordinate (L) at (-.72,1.45);
 \coordinate (R) at (.72,1.45);
 \coordinate (V) at (-1.65,2.8);
 \draw[cc nucleon] (-2.4,-.78) -- (-.93,-.20);
 \draw[cc nucleon] (.93,-.20) -- (2.4,-.78);
 \node[below] at (-2.05,-.72) {$n(p)$};
 \node[below] at (2.02,-.72) {$p(p')$};
 \path[fill=yellow!12] (0,0) ellipse (1.12 and .43);
 \path[pattern=north east lines,pattern color=gray!35] (0,0) ellipse (1.12 and .43);
 \draw[line width=.65pt] (0,0) ellipse (1.12 and .43);
 \draw[cc fermion] (-.72,.33) -- (L);
 \draw[cc fermion] (L) -- (R);
 \draw[cc fermion] (R) -- (.72,.33);
 \node[left] at (-.72,.85) {$d$};
 \node[right] at (.72,.85) {$u$};
 \draw[cc fermion] (-2.65,2.8) -- (V);
 \draw[cc fermion] (V) -- (-.55,3.35);
 \node[above] at (-2.34,2.88) {$\nu_\ell(k)$};
 \node[above] at (-.55,3.35) {$\ell^-(k')$};
 \ifnum#1=1
  \draw[cc weak] (V) -- (L);
  \node[anchor=east] at (-1.65,1.95) {$W^+(q)$};
  \draw[cc photon] (R) -- (2.15,2.96);
  \node[above right] at (1.95,2.86) {$\gamma(q')$};
  \node[above] at (0,1.48) {$u$};
  \node at (0,-1.38) {(a) Direct: $Q_u$};
 \else
  \draw[cc weak] (V) -- (R);
  \node[anchor=east] at (-1.65,1.95) {$W^+(q)$};
  \draw[cc photon,preaction={draw=white,line width=3.5pt}] (L) -- (2.15,2.96);
  \node[above right] at (1.95,2.86) {$\gamma(q')$};
  \node[above] at (0,1.48) {$d$};
  \node at (0,-1.38) {(b) Crossed: $Q_d$};
 \fi
 \node[cc vertex] at (L) {};
 \node[cc vertex] at (R) {};
 \node[cc vertex] at (V) {};
\end{tikzpicture}%
}
\newcommand{\CCBetheHeitler}[1]{%
\begin{tikzpicture}[x=.9cm,y=.9cm,font=\small]
 \coordinate (V) at (-.6,1.9);
 \coordinate (C) at (.65,2.45);
 \coordinate (I) at (-2.6,3.05);
 \coordinate (O) at (2.45,3.24);
 \draw[cc photon] (C) -- (2.05,1.85);
 \node[right] at (2.05,1.85) {$\gamma(q')$};
 \draw[cc weak] (V) -- (-.6,.27);
 \draw[cc nucleon] (-2.35,-.65) -- (-.98,-.12);
 \draw[cc nucleon] (-.22,-.12) -- (2.35,-.65);
 \path[fill=gray!10] (-.6,0) ellipse (.43 and .29);
 \draw[line width=.65pt] (-.6,0) ellipse (.43 and .29);
 \node[font=\footnotesize] at (-.6,0) {$J_W$};
 \ifnum#1=1
  \draw[cc fermion] (I) -- (V);
  \draw[cc fermion] (V) -- (C);
  \draw[cc fermion] (C) -- (O);
  \node[above] at (-2.25,2.98) {$\nu_\ell(k)$};
  \node[above] at (2.08,3.18) {$\ell^-(k')$};
  \node[anchor=east] at (-1.3,1.04) {$W^+(\Delta)$};
  \node[below] at (-2.05,-.65) {$n(p)$};
  \node[below] at (2.02,-.65) {$p(p')$};
  \node at (0,-1.35) {(a) $\nu_\ell n\to\ell^-p\gamma$};
 \else
  \draw[cc fermion] (V) -- (I);
  \draw[cc fermion] (C) -- (V);
  \draw[cc fermion] (O) -- (C);
  \node[above] at (-2.25,2.98) {$\bar\nu_\ell(k)$};
  \node[above] at (2.08,3.18) {$\ell^+(k')$};
  \node[anchor=east] at (-1.3,1.04) {$W^-(\Delta)$};
  \node[below] at (-2.05,-.65) {$p(p)$};
  \node[below] at (2.02,-.65) {$n(p')$};
  \node at (0,-1.35) {(b) $\bar\nu_\ell p\to\ell^+n\gamma$};
 \fi
 \node[above,rotate=24,font=\footnotesize] at (.02,2.22) {$k'+q'$};
 \node[cc vertex] at (V) {};
 \node[cc vertex] at (C) {};
\end{tikzpicture}%
}
\usepackage[colorlinks=true,linkcolor=blue,citecolor=blue,urlcolor=blue]{hyperref}
\newcommand{\slsh}[1]{\mathord{\not\mathrel{#1}}}
\newcommand{\dd}{\mathrm{d}}

\title{\LARGE\bfseries Deeply Virtual Neutrino Scattering at DUNE}
\author{\normalsize Claudio Corian\`o \\[5pt]
\small Dipartimento di Matematica e Fisica ``Ennio De Giorgi''\\
\small Universit\`a del Salento and INFN, Sezione di Lecce\\
\small Via Arnesano, 73100 Lecce, Italy\\[4pt]
\small CNR NANOTEC, Institute of Nanotechnology, Lecce, Italy}
\date{}

\newcommand{\ReactionOverview}[1]{%
\begin{tikzpicture}[x=.69cm,y=.69cm,font=\scriptsize]
 \coordinate (V) at (-.65,1.8);
 \draw[-{Stealth[length=1.5mm]}] (-2.45,2.65) -- (V);
 \draw[-{Stealth[length=1.5mm]}] (V) -- (1.05,2.65);
 \draw[cc weak] (V) -- (-.12,.32);
 \draw[fill=blue!7] (0,0) ellipse (.65 and .37);
 \draw[-{Stealth[length=1.5mm]},line width=.8pt] (-2.35,-.95) -- (-.57,-.17);
 \draw[-{Stealth[length=1.5mm]},line width=.8pt] (.57,-.17) -- (2.15,-.95);
 \node[below] at (-2.05,-1.0) {$p$};
 \ifnum#1=2
  \node[above] at (-2.04,2.68) {$\nu\;(\bar\nu)$};
  \node[above] at (1.03,2.68) {$\nu\;(\bar\nu)$};
  \node[left] at (-.60,.96) {$Z^0$};
  \node[below] at (1.95,-1.0) {$p$};
 \else
  \node[above] at (-2.04,2.68) {$\bar\nu_\mu$};
  \node[above] at (1.03,2.68) {$\mu^+$};
  \node[left] at (-.60,.96) {$W^-$};
  \node[below] at (1.95,-1.0) {$n$};
 \fi
 \ifnum#1=3
  \draw[line width=.7pt] (.55,.18) -- (1.25,.73);
  \node[above left] at (1.18,.76) {$\pi^0$};
  \draw[cc photon] (1.25,.73) -- (2.47,1.60);
  \draw[cc photon] (1.25,.73) -- (2.47,.40);
  \node[right] at (2.43,1.60) {$\gamma$};
  \node[right] at (2.43,.40) {$\gamma$};
 \else
  \draw[cc photon] (.55,.18) -- (2.28,1.30);
  \node[right] at (2.24,1.30) {$\gamma$};
 \fi
 \fill (V) circle (1pt);
\end{tikzpicture}%
}
\newcommand{\NChandbag}[1]{%
\begin{tikzpicture}[x=.9cm,y=.9cm,font=\small]
 \coordinate (L) at (-.72,1.45);
 \coordinate (R) at (.72,1.45);
 \coordinate (V) at (-1.65,2.8);
 \draw[cc nucleon] (-2.4,-.78) -- (-.93,-.20);
 \draw[cc nucleon] (.93,-.20) -- (2.4,-.78);
 \node[below] at (-2.05,-.72) {$p(p)$};
 \node[below] at (2.02,-.72) {$p(p')$};
 \draw[fill=blue!7] (0,0) ellipse (1.12 and .43);
 \draw[cc fermion] (-.72,.33) -- (L);
 \draw[cc fermion] (L) -- (R);
 \draw[cc fermion] (R) -- (.72,.33);
 \node[left] at (-.72,.85) {$f$};
 \node[right] at (.72,.85) {$f$};
 \draw[cc fermion] (-2.65,3.35) -- (V);
 \draw[cc fermion] (V) -- (-.55,3.35);
 \node[above] at (-2.55,3.38) {$\nu(k)$};
 \node[above] at (-.45,3.38) {$\nu(k')$};
 \ifnum#1=1
  \draw[cc weak] (V) -- (L);
  \draw[cc photon] (R) -- (2.15,2.96);
  \node[anchor=north] at (0,-1.85) {(a) Photon after the weak vertex};
 \else
  \draw[cc weak] (V) -- (R);
  \draw[cc photon,preaction={draw=white,line width=3.5pt}] (L) -- (2.15,2.96);
  \node[anchor=north] at (0,-1.85) {(b) Photon before the weak vertex};
 \fi
 \node[anchor=east] at (-1.65,1.95) {$Z^0(q)$};
 \node[above right] at (1.95,2.86) {$\gamma(q')$};
 \node[cc vertex] at (L) {};
 \node[cc vertex] at (R) {};
 \node[cc vertex] at (V) {};
\end{tikzpicture}%
}

\begin{document}
\maketitle

\begin{abstract}
We calculate charged-current (CC) photon, neutral-current (NC) photon and longitudinal neutral-pion production on free protons in the DUNE near-detector beam, using common generalized parton distributions (GPDs) and consistently normalized local currents. For the antineutrino-enriched reference flux in $3<E_\nu<20$ GeV, $10^{21}$ protons on target and $10^{30}$ free protons, the predicted counts are $(3.1,2.5,1.4)$ for an analytic model and $(2.6,4.7,1.8)$ for a phenomenological GPD input, before detector losses. Matching the latter input's local form factors to the analytic reference gives $1.77$ CC photon interactions, with about $98\%$ of the decrease arising from interference. A common change of the pion distribution amplitude with $a_2=0.10$ raises CC photon counts by $15$--$20\%$ and longitudinal-pion counts by about $38\%$. These comparisons separate changes of GPD shape from local-current normalization and expose correlated photon--pion responses. For $0.7$ tonnes of hydrogen, an illustrative $10^{22}$-POT antineutrino-mode exposure and $20\%$ selection efficiency give only $(2.57,2.11,1.18)$ and $(2.19,3.90,1.47)$ selected signal events. A calculation of event-count probabilities shows that these samples would usually fail to distinguish the inputs, even without background. The rates are restricted to the stated energy interval and use leading-order photon and longitudinal-pion amplitudes. They provide reference cross sections for rare-process searches; detector efficiencies, backgrounds and omitted perturbative and power corrections require further assessment.
\end{abstract}

\clearpage
\section{Introduction}
\label{sec:intro}
The intense neutrino beam at the DUNE near detector offers an opportunity to examine nucleon structure through rare exclusive weak reactions~\cite{DUNEND,KumanoPetti}. When the final hadronic state contains a recoiling nucleon and a real photon or a specified meson, the weak interaction probes correlations that are absent from an inclusive parton density. The experimental opportunity is accompanied by a kinematic restriction: the hard exclusive description requires a large current virtuality and hadronic invariant mass together with a small recoil transfer, conditions that select only part of the broad incident spectrum.

The relevant nonforward correlations are encoded in generalized parton distributions (GPDs), whose universality connects weak exclusive scattering to nucleon-structure studies with electromagnetic probes. Neutrinos do not introduce a separate class of parton distributions; their vector and axial currents instead select different flavor and spin combinations of the same nucleon matrix elements. This change of probe is useful because it alters the relative contributions of those correlations, while their first moments remain tied to the local vector, axial and induced-pseudoscalar form factors~\cite{DiehlGPD,Amore,CorianoGuzziLeadingTwist}.

\begin{figure}[!t]
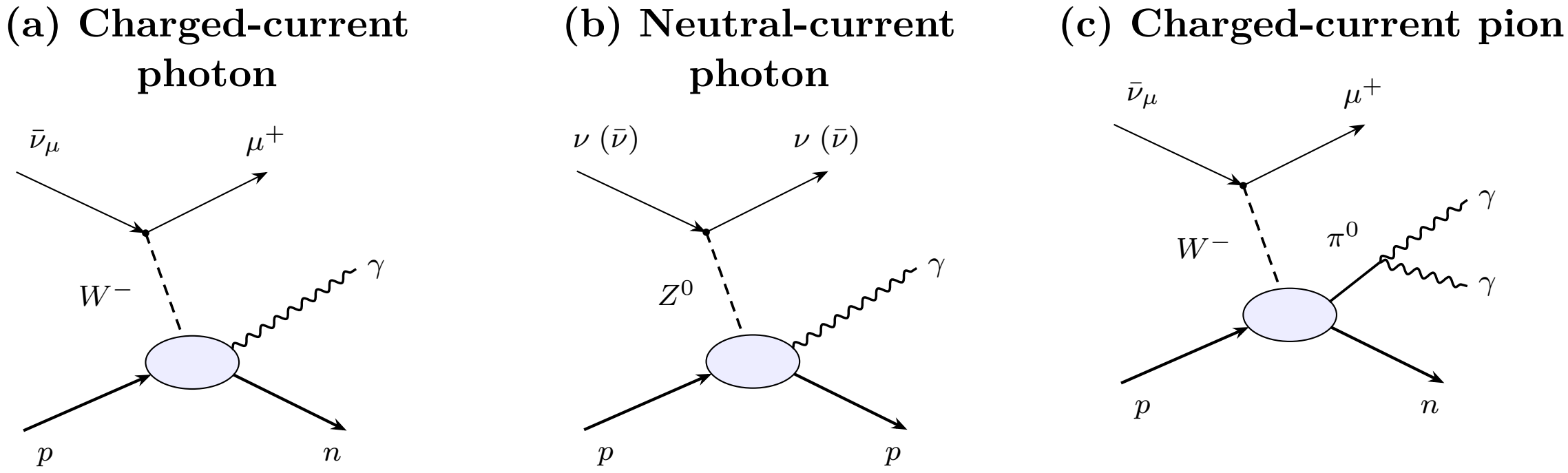

\centering
\begin{minipage}[t]{.32\linewidth}\centering
\textbf{(a) Charged-current photon}\\[4pt]\ReactionOverview{1}
\end{minipage}\hfill
\begin{minipage}[t]{.32\linewidth}\centering
\textbf{(b) Neutral-current photon}\\[4pt]\ReactionOverview{2}
\end{minipage}\hfill
\begin{minipage}[t]{.32\linewidth}\centering
\textbf{(c) Charged-current pion}\\[4pt]\ReactionOverview{3}
\end{minipage}
\caption{The three reactions compared on an initial free proton. The blue region represents the nucleon's strong-interaction structure. In (a) and (c), a positive muon and a neutron accompany the produced particle. In (b), the neutrino escapes and the proton recoils. In (c), the two photons come from the decay of a real $\pi^0$.}
\label{fig:reaction-overview}
\end{figure}

For a free-proton target, we consider the three reactions
\begin{align}
 \bar\nu_\mu p&\longrightarrow\mu^+n\gamma,
 &\text{charged-current photon production},\nonumber\\
 \nu p\;(\bar\nu p)&\longrightarrow\nu p\gamma\;(\bar\nu p\gamma),
 &\text{neutral-current photon production},\\
 \bar\nu_\mu p&\longrightarrow\mu^+n\pi^0,
 &\text{charged-current pion production}.
 \label{eq:reactions-overview}
\end{align}
Their different charge flow and final states, illustrated in Fig.~\ref{fig:reaction-overview}, determine both the partonic combinations being probed and the reconstruction problem: the charged-current channels contain a positive muon and a recoil neutron, whereas the neutral-current channel contains an escaping neutrino and a recoil proton. Neutral-pion decay into two photons also connects the meson calculation to the interpretation of an exclusive single-photon sample.

In the charged-current photon reaction, radiation from the outgoing lepton interferes with emission from the quark system, so a change of GPD input can modify the total rate through coherent cancellation rather than through the hadronic intensity alone. Electromagnetic current conservation relates the two mechanisms and requires consistent local-current normalization, as established in the weak Compton formalism~\cite{Psaker}. Longitudinal pion production involves the same transition GPDs with different hard coefficients and an additional pion distribution amplitude~\cite{PireMeson2017}. Existing work on pion production in the LBNF beam~\cite{ChenPion2024} provides a starting point for comparing these channels under common experimental conditions.

We calculate reference cross sections under a common flux, target normalization and selection, comparing an analytic model with an adaptation of the Goloskokov--Kroll (GK) parametrization~\cite{GK2013,GK2009}. A second comparison matches their local form factors, keeping the lepton-radiation current fixed while changing the GPD shapes. Varying the pion distribution amplitude and its associated pole contribution then shows how the photon and pion rates respond to these shared inputs. The additional result is the correlated response of the three channels under identical beam and target assumptions: local-current matching isolates the charged-current interference change, whereas a normalized pion-DA variation connects photon and pion production. The individual hard amplitudes and their factorization are established results~\cite{Psaker,PireMeson2017,ChenPion2024}. The two inputs are specified models, not a fitted uncertainty ensemble~\cite{BertoneDeconvolution}.

We quantify the limited counting information for a hydrogen-target scenario and assess the empirical status of the local axial input. These leading-order benchmarks distinguish detector response and omitted corrections from numerical convergence.

\newpage

\section{Kinematics and the deeply virtual region}
\label{sec:kin}
A high incident neutrino energy does not by itself guarantee a short-distance interaction. Part of that energy remains with the final lepton, and the energy transferred to the hadrons must provide both a large virtuality and a sufficiently massive photon--nucleon system. This competition explains why the beam's most intense energy range need not provide most of the events described by hard exclusive factorization.

\begin{figure}[tbp]
\centering
\begin{minipage}[t]{.49\linewidth}
\vspace{0pt}\centering
{\footnotesize (a) Hydrogen channel\par}
\vspace{10pt}
\begin{tikzpicture}[x=.94cm,y=.94cm,font=\footnotesize]
 \coordinate (L) at (0,1.05);
 \draw[-{Stealth[length=2mm]},line width=.7pt] (-2.4,2.10) -- (L);
 \draw[-{Stealth[length=2mm]},line width=.7pt] (L) -- (2.45,2.10);
 \node[above] at (-1.50,2.35) {$\bar\nu_\mu(k),\ E_\nu$};
 \node[above] at (1.55,2.35) {$\mu^+(k'),\ E_\ell$};
 \draw[-{Stealth[length=1.8mm]},cc weak] (L) -- (0,-.62);
 \node[left,align=right] at (-.13,.28) {virtual\\$W^-$};
 \node[right] at (.22,.70) {$q=k-k'$};
 \draw[fill=blue!8,line width=.7pt] (0,-1.0) ellipse (.65 and .38);
 \draw[-{Stealth[length=2mm]},line width=.85pt] (-2.4,-1.85) -- (-.56,-1.19);
 \node[below,align=center] at (-1.65,-1.68) {proton at rest\\[3pt]$p=(M,\bm0)$};
 \draw[cc photon] (.56,-.81) -- (2.70,.12);
 \node[above] at (2.45,.25) {$\gamma(q')$};
 \draw[-{Stealth[length=2mm]},line width=.85pt] (.56,-1.19) -- (2.70,-2.10);
 \node[below] at (2.48,-2.20) {$n(p')$};
 \fill (L) circle (1.2pt);
\end{tikzpicture}
\end{minipage}\hfill
\begin{minipage}[t]{.49\linewidth}
\vspace{0pt}\centering
\begin{tikzpicture}
\begin{axis}[width=\linewidth,height=6.3cm,
 xmin=0,xmax=5,ymin=0,ymax=9,
 xlabel={$Q^2\ [\mathrm{GeV}^2]$},ylabel={$W^2\ [\mathrm{GeV}^2]$},
 title={(b) Necessary cuts, $y\leq0.8$},
 title style={font=\footnotesize},
 label style={font=\footnotesize},tick label style={font=\scriptsize},
 grid=major,grid style={gray!15},clip=false]
 \addplot[draw=none,fill=blue!15] coordinates
  {(2,4) (4.393721,4) (2,6.393721)} -- cycle;
 \addplot[blue!75!black,thick] coordinates {(0,8.393721) (5,3.393721)};
 \addplot[orange!85!black,thick] coordinates {(0,4.637721) (4.637721,0)};
 \addplot[black,dashed] coordinates {(2,0) (2,9)};
 \addplot[black,dashed] coordinates {(0,4) (5,4)};
 \node[font=\scriptsize,text=blue!75!black] at (axis cs:1.0,8.35) {$E_\nu=5$ GeV};
 \node[font=\scriptsize,text=orange!85!black] at (axis cs:1.0,2.0) {$E_\nu=2.5$ GeV};
 \node[font=\scriptsize,align=center] at (axis cs:2.75,4.8) {passes these\\necessary cuts};
\end{axis}
\end{tikzpicture}
\end{minipage}
\caption{(a) The reaction $\bar\nu_\mu p\to\mu^+n\gamma$ on a proton at rest. The exchanged $W^-$ carries momentum $q=k-k'$, whereas $W^2=(p'+q')^2$ is the invariant mass squared of the final neutron--photon pair. (b) The descending lines give the largest pair mass squared allowed by $y\leq0.8$ at $E_\nu=5$ GeV (blue) and $2.5$ GeV (orange). The blue triangle satisfies $Q^2\geq2\,\mathrm{GeV}^2$ and $W\geq2$ GeV while remaining below the $5$ GeV energy ceiling. No corresponding region exists at $2.5$ GeV. Recoil, lepton and isolation restrictions are not included in the shaded region.}
\label{fig:dune-kinematics}
\end{figure}
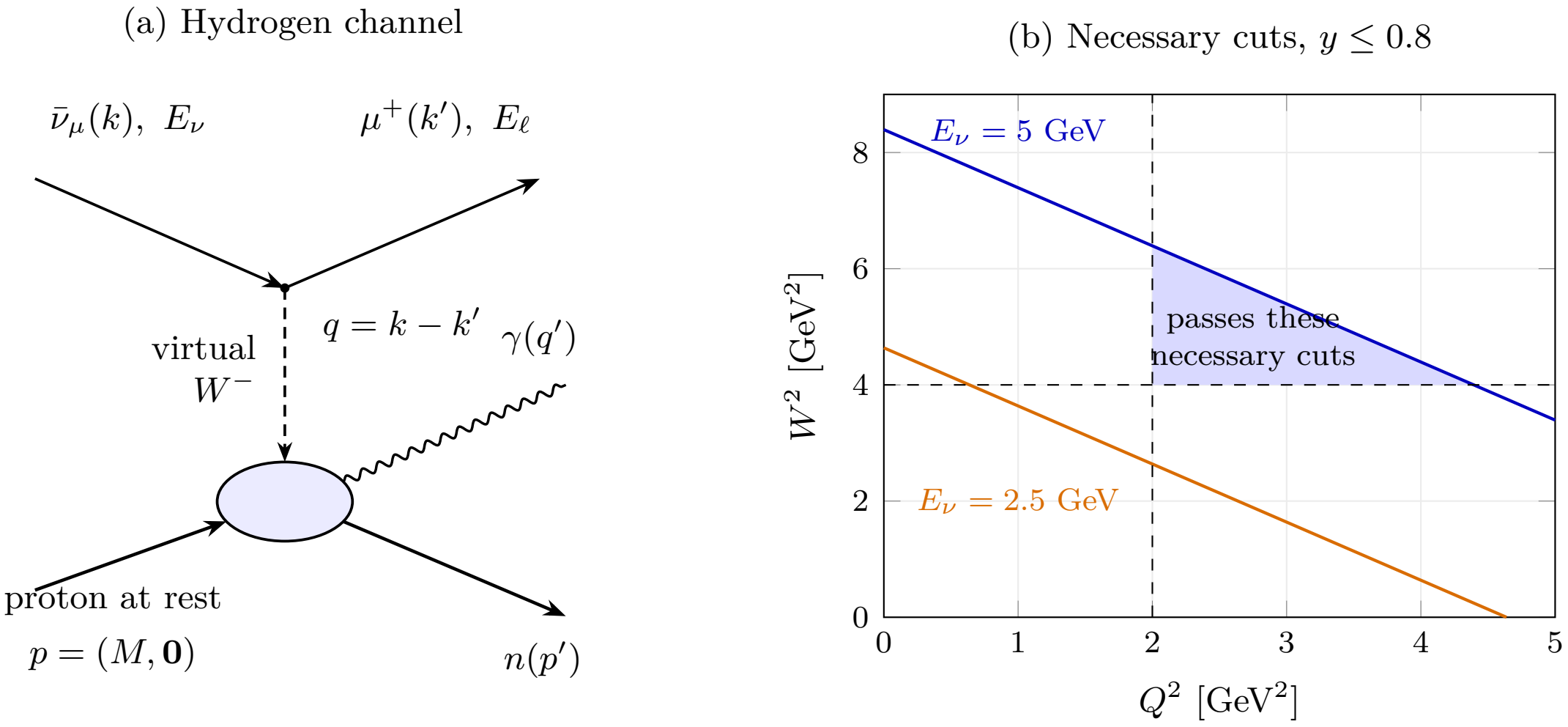

Panel (a) of Fig.~\ref{fig:dune-kinematics} shows the reaction $\bar\nu_\mu p\to\mu^+n\gamma$. The incoming antineutrino has momentum $k$ and the outgoing positive muon has momentum $k'$. Their difference is
\begin{equation}
 q=k-k'.
 \label{eq:weak-momentum-transfer}
\end{equation}
This four-momentum is transferred through the virtual $W^-$ to the nucleon. The initial proton is at rest, and its response is represented by the blue region. The final hadronic particles are the recoil neutron, with momentum $p'$, and the real photon, with momentum $q'$. The GPD description concerns the structure contained in that nucleon response.

Two quantities characterize the energy transfer. The virtuality is defined by
\begin{equation}
 Q^2=-q^2>0.
 \label{eq:virtuality-definition}
\end{equation}
It sets the resolution scale of the weak interaction, while $y$ specifies the fraction of incident energy transferred away from the muon. Together with the Bjorken variable $x_B$, they obey
\begin{equation}
 y={E_\nu-E_\ell\over E_\nu},\qquad
 x_B={Q^2\over2p\cdot q},\qquad
 Q^2=2ME_\nu x_By.
 \label{eq:lab-Q2}
\end{equation}
Here $M$ is the nucleon mass. The other relevant scale is the invariant mass $W$ of the complete neutron--photon pair. Energy--momentum conservation gives
\begin{align}
 W^2&=(p'+q')^2=M^2+2ME_\nu y-Q^2.\label{eq:W2}\\
 Q^2+W^2-M^2&=2ME_\nu y.\label{eq:budget}
\end{align}
Here $W$ denotes a final-state invariant mass (and must be distinguished from the exchanged $W^-$ boson). A lower cut on $W$ selects a region away from low-mass nucleon resonances, while a lower cut on $Q^2$ selects a hard interaction. Equation~\eqref{eq:budget} shows the competition between these requirements. At fixed incident energy and fixed $y$, increasing $Q^2$ leaves a smaller invariant mass available to the neutron--photon system.

The illustrative cuts are
\begin{equation}
 Q^2\geq Q_0^2=2\,\mathrm{GeV}^2,\qquad W\geq W_0=2\,\mathrm{GeV},\qquad y\leq y_{\max}=0.8.
 \label{eq:illustrative-hard-cuts}
\end{equation}
The last cut leaves at least $20\%$ of the incident energy with the final muon. Substituting these three limits into Eq.~\eqref{eq:budget} gives the necessary incident-energy condition and, at a specified $Q^2$, the allowed interval in $x_B$:
\begin{equation}
 \begin{aligned}
 E_\nu&\geq\frac{Q_0^2+W_0^2-M^2}{2My_{\max}}
 \simeq3.41\,\mathrm{GeV},\\
 \frac{Q^2}{2ME_\nu y_{\max}}&\leq x_B
 \leq\frac{Q^2}{Q^2+W_0^2-M^2}.
 \end{aligned}
 \label{eq:window-bounds}
\end{equation}
The numerical estimate uses $M=0.939$ GeV. The energy bound says that a beam particle must provide enough energy to satisfy both hard cuts without exceeding the permitted energy transfer. It is a necessary condition for such an event, before the recoil and angular restrictions are imposed. The lower $x_B$ bound follows from the maximum allowed $y$; the upper bound follows from the minimum allowed $W$. At $E_\nu=5$ GeV and $Q^2=2\,\mathrm{GeV}^2$, the interval is approximately $0.266<x_B<0.391$.

Panel (b) translates this energy condition into the $(Q^2,W^2)$ plane. The horizontal axis is the virtuality and the vertical axis is the squared invariant mass of the neutron--photon pair. The dashed vertical line imposes $Q^2\geq2\,\mathrm{GeV}^2$, and the dashed horizontal line imposes $W^2\geq4\,\mathrm{GeV}^2$. Each colored line is the largest $W^2$ available at its incident energy when $y=0.8$; smaller allowed energy transfers lie below that line. The blue and orange lines therefore describe two different beam energies.

At $E_\nu=5$ GeV, the blue shaded triangle lies to the right of the virtuality cut, above the invariant-mass cut and below the blue energy ceiling. It satisfies these necessary conditions. At $E_\nu=2.5$ GeV, the orange ceiling leaves no overlap with both hard cuts, so the selected region is inaccessible. The higher-energy part of the beam is consequently needed for this analysis. The shaded triangle is not yet the complete accepted phase space: nucleon recoil, lepton kinematics and photon isolation restrict it further.

The nucleon recoil is measured by 
\begin{equation}
 t=(p'-p)^2<0.
 \label{eq:recoil-definition}
\end{equation}
The deeply virtual approximation requires its magnitude to be small compared with $Q^2$. We impose $|t|/Q^2<0.1$, alongside the exact two-body recoil boundary. This can leave little accepted transfer range: increasing the available beam energy does not remove the recoil restriction. The photon must also have energy above $0.5$ GeV and, in the charged-current sample, be separated from the muon by more than $10^\circ$. The latter cut suppresses the region in which photon emission along the charged-lepton direction becomes large. Finite muon masses are included in the photon amplitudes and their allowed phase space. The exact boundaries are given in Section~\ref{sec:phase}.

The cuts alone do not establish the accuracy of the approximation. Although we retain the external-particle masses in the photon kinematics, the leading-power description of the quark interaction omits contributions that become smaller as $Q^2$ increases. The role of finite-transfer and target-mass terms is established in electromagnetic Compton scattering~\cite{BraunPowerCorrections}; those results motivate the caution here, without providing a calculated correction to the weak amplitudes used below. At $Q^2=2\,\mathrm{GeV}^2$, the ratio $M^2/Q^2\simeq0.44$ shows that the nucleon mass scale is not much smaller than the hard scale. To estimate the change in the cross section, one must calculate the omitted contributions to the amplitude and their interference with the retained terms. We have not calculated those contributions here. Repeating the analysis with a higher minimum $Q^2$ shows how strongly the results depend on including the lower-$Q^2$ region, but does not by itself determine their accuracy.

\section{Nucleon structure and photon production}
\label{sec:gpds}
The exclusive reactions considered here leave a recoiling nucleon in the final state. Their hadronic input must therefore describe a quark correlation between nucleons of different momenta. This is the information contained in a generalized parton distribution (GPD). An ordinary parton density is recovered only in the forward limit, when the initial and final nucleon momenta coincide. We give the operator definition before discussing its role in the three reactions, so that the meaning of the distributions and their normalization are explicit~\cite{JiDVCS,RadyushkinNFPD,BelitskyRadyushkin}.

Let $p$ and $p'$ denote the initial and final nucleon momenta. In the isospin approximation both nucleons have mass $M$. We introduce the average momentum $P$, the momentum transfer $\Delta$ and a lightlike direction $n$ through
\begin{equation}
 \begin{aligned}
 P&=\frac{p+p'}2,&\Delta&=p'-p,&t&=\Delta^2,\\
 n^2&=0,&P\cdot n&=1,&\xi&=-\frac{\Delta\cdot n}{2}.
 \end{aligned}
 \label{eq:main-gpd-kinematics}
\end{equation}
The variable $\xi$, called skewness, specifies the longitudinal momentum asymmetry between the two nucleon states. To make the parton kinematics explicit, choose the longitudinal axis along the average nucleon momentum and define a longitudinal light-cone component by
\begin{equation}
 v^+=\frac{v^0+v^3}{\sqrt2}.
 \label{eq:plus-component}
\end{equation}
With the normalization of $n$ specified above, we choose its direction so that
\begin{equation}
 v\cdot n=\frac{v^+}{P^+}.
 \label{eq:plus-projection}
\end{equation}
Equation~\eqref{eq:main-gpd-kinematics} then gives
\begin{equation}
 \begin{aligned}
 P^+&=\frac{p^++p'^+}{2},&\xi&=\frac{p^+-p'^+}{2P^+},\\
 p^+&=(1+\xi)P^+,&p'^+&=(1-\xi)P^+.
 \end{aligned}
\end{equation}
Thus the initial and final nucleons have different longitudinal momenta, even though both are described using the same reference momentum $P^+$.

In the quark region, let $\ell$ and $\ell'$ be the active-quark momenta before and after the hard interaction. In the photon handbag contribution, momentum conservation for the complete hadronic reaction and its hard part reads, respectively,
\begin{equation}
 \begin{aligned}p+q&=p'+q',\\ \ell+q&=\ell'+q'.\end{aligned}
 \label{eq:handbag-momentum-conservation}
\end{equation}
Subtracting these equations gives
\begin{equation}
 p^+-\ell^+=p'^+-\ell'^+\equiv r^+,\qquad
 \ell^+-\ell'^+=p^+-p'^+=2\xi P^+.
\end{equation}
Here $r^+$ is the total longitudinal momentum of the remaining constituents. Their total is the same on the two sides of the quark correlation. The returning quark enters the outgoing nucleon, whose momentum therefore satisfies 
\begin{equation}
 p'^+=\ell'^++r^+.
 \label{eq:returning-quark-momentum}
\end{equation}

The variable $x$ measures the average active-quark momentum in units of $P^+$. Combining its definition with the preceding momentum difference yields
\begin{equation}
 x=\frac{\ell^++\ell'^+}{2P^+},\qquad
 \ell^+=(x+\xi)P^+,\quad \ell'^+=(x-\xi)P^+.
\end{equation}
The quantities $x+\xi$ and $x-\xi$ are consequently fractions relative to the average nucleon momentum. The fractions relative to each quark's own parent nucleon are instead
\begin{equation}
 \frac{\ell^+}{p^+}=\frac{x+\xi}{1+\xi},\qquad
 \frac{\ell'^+}{p'^+}=\frac{x-\xi}{1-\xi}.
\end{equation}
Both quark momenta are positive for $x>\xi>0$. At $\xi=0$, the two nucleon plus momenta coincide and both ratios reduce to $x$~\cite{DiehlGPD}. The integration variable $x$ must also be distinguished from the measured Bjorken variable $x_B$. External kinematics determines $x_B$ and constrains $\xi$, but does not fix the internal value of $x$.

The quark fields in the defining operator are separated along the lightlike direction. A gauge link connects them and makes the color operator gauge invariant. The endpoints are
\begin{equation}
 a=-\frac{\lambda n}{2},\qquad b=\frac{\lambda n}{2}.
 \label{eq:light-ray-endpoints}
\end{equation}
We use the straight Wilson line
\begin{equation}
 \mathcal W(a,b)=\mathcal P\exp\left[
 ig_s\int_b^a\dd z^\rho\,A_\rho(z)\right],
 \qquad A_\rho=A_\rho^cT^c.
 \label{eq:main-Wilson-line}
\end{equation}
Our covariant-derivative convention is
\begin{equation}
 D_\rho=\partial_\rho-ig_sA_\rho.
 \label{eq:covariant-derivative}
\end{equation}
The symbol $\mathcal P$ orders the color matrices along the path from $b$ to $a$. The link transforms at its endpoints so that $\bar q_f(a)\mathcal W(a,b)q_f(b)$ is gauge invariant. Here $q_f$ denotes a quark field of flavor $f$, and $g_s$ is the QCD coupling. The operators are renormalized at a factorization scale $\mu$, using the $\overline{\mathrm{MS}}$ convention. This scale specifies the separation between the quark correlation and the perturbative coefficient in the hard amplitude; the same scheme must be used for both~\cite{DiehlGPD}.

For a flavor-diagonal nucleon matrix element, define the vector and axial correlators
\begin{equation}
 \begin{aligned}
 F^f_{s's}(x,\xi,t;\mu)
 &=\frac12\int_{-\infty}^{\infty}\frac{\dd\lambda}{2\pi}e^{ix\lambda}\\
 &\quad\times\langle N(p',s')|\bar q_f(a)\slsh n\mathcal W(a,b)q_f(b)|N(p,s)\rangle_\mu,\\[5pt]
 \widetilde F^f_{s's}(x,\xi,t;\mu)
 &=\frac12\int_{-\infty}^{\infty}\frac{\dd\lambda}{2\pi}e^{ix\lambda}\\
 &\quad\times\langle N(p',s')|\bar q_f(a)\slsh n\gamma_5\mathcal W(a,b)q_f(b)|N(p,s)\rangle_\mu.
 \end{aligned}
 \label{eq:main-gpd-correlators}
\end{equation}
The indices $s,s'$ specify the initial and final nucleon spins. Our state and spinor normalizations are
\begin{equation}
 \begin{aligned}
 \langle N(p',s')|N(p,s)\rangle
 &=2p^0(2\pi)^3\delta^{(3)}(\bm p'-\bm p)\delta_{s's},\\
 \bar u_N(p,s)u_N(p,s)&=2M.
 \end{aligned}
 \label{eq:nucleon-normalization}
\end{equation}
The factors of $1/2$ in the correlators are part of our convention and agree with the local transition current in Eq.~\eqref{eq:transition-current}.

For a spin-$1/2$ nucleon, the four chiral-even quark GPDs are the invariant coefficient functions in the decompositions
\begin{align}
 F^f_{s's}
 &=\frac12\bar u_N(p',s')\left[
 \slsh n H^f+\frac{i\sigma^{\alpha\beta}n_\alpha\Delta_\beta}{2M}E^f
 \right]u_N(p,s),\nonumber\\
 \widetilde F^f_{s's}
 &=\frac12\bar u_N(p',s')\left[
 \slsh n\gamma_5\widetilde H^f
 +\frac{\Delta\cdot n}{2M}\gamma_5\widetilde E^f
 \right]u_N(p,s).
 \label{eq:main-gpd-decomposition}
\end{align}
Here the tensor matrix is defined by
\begin{equation}
 \sigma^{\alpha\beta}=\frac{i}{2}[\gamma^\alpha,\gamma^\beta].
 \label{eq:sigma-definition}
\end{equation}
Every GPD has arguments $(x,\xi,t;\mu)$. These equations define $H^f,E^f,\widetilde H^f,\widetilde E^f$; the GPDs themselves do not carry the external spin labels. The pair $H,E$ belongs to the vector quark current and the pair $\widetilde H,\widetilde E$ to the axial current. The term multiplying $E$ has the Pauli-type recoil structure, while the term multiplying $\widetilde E$ has the induced-pseudoscalar structure. They contribute to changes of nucleon helicity, but a given nucleon helicity amplitude can contain more than one GPD. The decomposition should therefore not be read as four independent probabilities. We restrict attention to these chirality-conserving operators; quark transversity is described by different operators and does not enter the leading-power amplitudes used here.

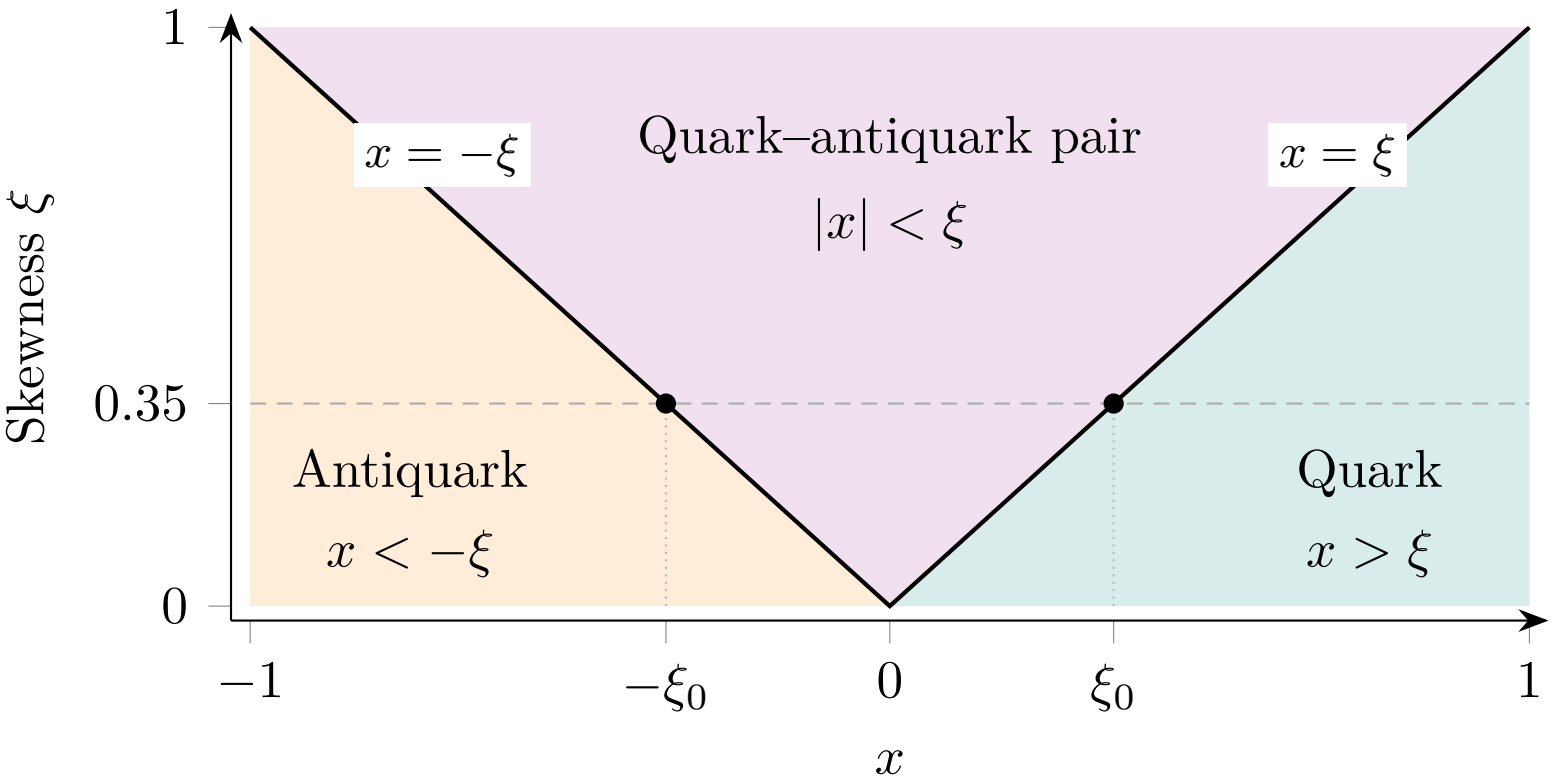
\begin{figure}[tbp]
\centering
\begin{tikzpicture}
\begin{axis}[
 width=.66\linewidth,height=5.6cm,
 xmin=-1,xmax=1,ymin=0,ymax=1,
 xlabel={$x$},ylabel={Skewness $\xi$},
 xtick={-1,-0.35,0,0.35,1},
 xticklabels={$-1$,$-\xi_0$,$0$,$\xi_0$,$1$},
 ytick={0,0.35,1},yticklabels={$0$,$0.35$,$1$},
 axis lines=left,axis line style={-{Stealth[length=2mm]}},
 tick label style={font=\small},label style={font=\small},
 tick align=outside,clip=false,
 enlarge x limits={abs=.03},enlarge y limits={abs=.025}]
 \addplot[draw=none,fill=orange!15] coordinates {(-1,0) (0,0) (-1,1)} -- cycle;
 \addplot[draw=none,fill=violet!12] coordinates {(0,0) (-1,1) (1,1)} -- cycle;
 \addplot[draw=none,fill=teal!15] coordinates {(0,0) (1,0) (1,1)} -- cycle;
 \addplot[black,thick] coordinates {(-1,1) (0,0) (1,1)};
 \addplot[gray!65,densely dashed] coordinates {(-1,.35) (1,.35)};
 \addplot[gray!55,densely dotted] coordinates {(-.35,0) (-.35,.35)};
 \addplot[gray!55,densely dotted] coordinates {(.35,0) (.35,.35)};
 \addplot[only marks,mark=*,mark size=1.7pt,black] coordinates {(-.35,.35) (.35,.35)};
 \node[font=\small,align=center] at (axis cs:-.75,.16)
  {Antiquark\\[3pt]$x<-\xi$};
 \node[font=\small,align=center] at (axis cs:.75,.16)
  {Quark\\[3pt]$x>\xi$};
 \node[font=\small,align=center] at (axis cs:0,.73)
  {Quark--antiquark pair\\[4pt]$|x|<\xi$};
 \node[font=\footnotesize,fill=white,inner sep=2pt] at (axis cs:-.70,.78) {$x=-\xi$};
 \node[font=\footnotesize,fill=white,inner sep=2pt] at (axis cs:.70,.78) {$x=\xi$};
\end{axis}
\end{tikzpicture}
\caption{Longitudinal support of a quark GPD in the $(x,\xi)$ plane, shown for positive skewness. The boundaries $x=\pm\xi$ separate quark correlations (right), antiquark correlations (left), and quark--antiquark pair emission (center). The dashed horizontal line is an illustrative fixed skewness $\xi_0=0.35$; its intersections with the boundaries divide the $x$ integration at $-\xi_0$ and $+\xi_0$. In the right region both $x+\xi$ and $x-\xi$ are positive; in the left both are negative; in the center $x+\xi>0$ and $x-\xi<0$. The diagram describes longitudinal support. At a specified $t$, external nucleon kinematics can further restrict the physically accessible $\xi$.}
\label{fig:gpd-x-xi-support}
\end{figure}

The support in the average parton fraction is $-1\leq x\leq1$. Figure~\ref{fig:gpd-x-xi-support} shows how this interval is divided at positive skewness. The two lines $x=\xi$ and $x=-\xi$ mark where one of the signed quark fractions, $x-\xi$ or $x+\xi$, vanishes. To the right, $x>\xi$, both fractions are positive: the nucleon emits a quark and reabsorbs a quark. To the left, $x<-\xi$, both are negative; reversing the parton-line interpretation gives antiquark emission and reabsorption. The outer regions are commonly called the DGLAP regions.

Between the lines, $-\xi<x<\xi$, the fractions have opposite signs: $x+\xi>0$ but $x-\xi<0$. The negative fraction is then interpreted as an antiquark with positive fraction $\xi-x$. For the convention $\xi>0$, the nucleon emits a quark--antiquark pair carrying fractions $x+\xi$ and $\xi-x$, whose sum is $2\xi$. This central region is commonly called the ERBL region. The names refer to the corresponding QCD evolution equations; the distinction in the figure is the partonic content of the matrix element.

\begin{samepage}
The horizontal line at a fixed $\xi_0$ illustrates the three intervals encountered when integrating over $x$ in one amplitude: the antiquark region, then the pair region, then the quark region. As $\xi_0$ decreases, the central interval narrows. In the limit $\xi\to0$, the outer regions meet at $x=0$; recovering an ordinary parton density also requires $t\to0$. The quark--antiquark interpretation concerns the internal nucleon correlation and does not require an additional observed meson in a photon final state. At nonzero recoil, the GPD remains a correlation in an amplitude rather than an ordinary parton probability, in close analogy to Wigner functions~\cite{BelitskyJiYuan}.

In the forward limit, the diagonal distributions satisfy
\begin{align}
 H^f(x,0,0;\mu)&=f(x;\mu),&
 \widetilde H^f(x,0,0;\mu)&=\Delta f(x;\mu),\nonumber\\
 H^f(-x,0,0;\mu)&=-\bar f(x;\mu),&
 \widetilde H^f(-x,0,0;\mu)&=\Delta\bar f(x;\mu),\qquad 0<x<1.
 \label{eq:main-gpd-forward}
\end{align}
\end{samepage}
Here $f$ is the unpolarized quark density and $\Delta f$ the difference between quark densities with helicity aligned and opposite to the nucleon helicity. The barred functions are antiquark densities. The recoil structures multiplying $E$ and $\widetilde E$ vanish in the forward matrix element, so inclusive parton densities do not fix these two functions~\cite{DiehlGPD,JiDVCS}.

The distinction between flavor-diagonal and flavor-changing operators is important for the weak reactions. A flavor-diagonal proton GPD is defined by a matrix element of $\bar u\Gamma\mathcal W u$ or $\bar d\Gamma\mathcal W d$ between two proton states. The quark flavor is unchanged at the operator insertion, although the proton momentum changes from $p$ to $p'$. Thus ``flavor-diagonal'' does not mean forward: the correlation still depends on $\xi$ and $t$. Here $\Gamma$ denotes the vector or axial projection in Eq.~\eqref{eq:main-gpd-correlators}, and $\mathcal W$ is the same gauge link.

For the charged-current neutron-to-proton transition, the operator is instead $\bar u\Gamma\mathcal W d$. It changes a down quark into an up quark and connects a neutron state to a proton state. Its invariant coefficient functions are denoted by $X^{ud}_{n\to p}$, with $X$ standing for any of the four GPDs. Isospin symmetry relates this transition to the proton functions because the strong interaction treats up and down quarks alike when their mass difference and electromagnetic effects are neglected. In this approximation, the proton and neutron are the two states of one isospin doublet. The flavor-changing operator and the up-minus-down operator are different components of the same isospin structure and share the same underlying strong-interaction matrix element.

Consequently, the GPD describing a neutron-to-proton transition equals the difference between the corresponding up- and down-quark GPDs in the proton:
\begin{equation}
 X^{ud}_{n\to p}=X^{u/p}-X^{d/p},\qquad
 X=H,E,\widetilde H,\widetilde E.
 \label{eq:main-isospin}
\end{equation}
The functions on both sides are evaluated at the same $(x,\xi,t;\mu)$, with the relative nucleon phase chosen so that the vector transition charge is positive. The relation applies to the full nonforward functions, not only to their forward limits~\cite{CorianoGuzziLeadingTwist,Psaker,PireMeson2017}.

The antineutrino reaction uses the conjugate $\bar d\Gamma\mathcal W u$ operator between a proton and a neutron. The Cabibbo factor $V_{ud}$ multiplies the weak amplitude and is not included in the GPDs. We therefore do not introduce an unrelated model for each nucleon transition: a common set of up- and down-quark proton GPDs supplies both the charged-current and neutral-current calculations, with different flavor weights. Isospin symmetry provides this relation, but it does not determine the proton GPDs from ordinary parton densities. Their dependence on nonzero longitudinal and transverse momentum transfer remains part of the hadronic input.

Integrating over $x$ sets the separation of the quark fields to zero and gives a local current. The transition sum rules are consequently
\begin{equation}
 \begin{aligned}
 \int_{-1}^{1}\dd x\,H^{ud}(x,\xi,t;\mu)
 &=F_1^{ud}(t),\\[3pt]
 \int_{-1}^{1}\dd x\,E^{ud}(x,\xi,t;\mu)
 &=F_2^{ud}(t),\\[3pt]
 \int_{-1}^{1}\dd x\,\widetilde H^{ud}(x,\xi,t;\mu)
 &=G_A^{ud}(t),\\[3pt]
 \int_{-1}^{1}\dd x\,\widetilde E^{ud}(x,\xi,t;\mu)
 &=G_P^{ud}(t).
 \end{aligned}
 \label{eq:main-gpd-moments}
\end{equation}
The four form factors on the right-hand side are defined by the local neutron-to-proton vector and axial currents. With the momentum-transfer conventions of Eq.~\eqref{eq:main-gpd-kinematics} and the common nucleon mass $M$ used in the isospin limit, our convention is
\begin{align}
 V_{pn}^{\alpha}
 &\equiv\langle p(p')|\bar u(0)\gamma^\alpha d(0)|n(p)\rangle
 \nonumber\\
 &=\bar u_p(p')\left[
 \gamma^\alpha F_1^{ud}(t)
 +\frac{i\sigma^{\alpha\beta}\Delta_\beta}{2M}F_2^{ud}(t)
 \right]u_n(p).
 \label{eq:local-vector-form-factors}\\
 A_{pn}^{\alpha}
 &\equiv\langle p(p')|\bar u(0)\gamma^\alpha\gamma_5 d(0)|n(p)\rangle
 \nonumber\\
 &=\bar u_p(p')\left[
 \gamma^\alpha\gamma_5G_A^{ud}(t)
 +\frac{\Delta^\alpha}{2M}\gamma_5G_P^{ud}(t)
 \right]u_n(p).
 \label{eq:local-axial-form-factors}
\end{align}
All four form factors are dimensionless functions of the momentum transfer $t$. The superscript $ud$ identifies the flavor-changing quark current; the Cabibbo factor remains outside these hadronic definitions. The charged weak current is 
\begin{equation}
 J^\alpha=V_{pn}^\alpha-A_{pn}^\alpha.
 \label{eq:weak-current-decomposition}
\end{equation}
This convention fixes the relative signs in Eq.~\eqref{eq:transition-current}~\cite{Psaker,DiehlGPD}.

The Dirac form factor $F_1^{ud}$ multiplies the vector-charge structure $\gamma^\alpha$. The Pauli form factor $F_2^{ud}$ multiplies the tensor structure associated with weak magnetism. In the isospin limit, conservation of the vector current relates them to the electromagnetic proton and neutron form factors,
\begin{equation}
 F_i^{ud}(t)=F_i^{p,\mathrm{em}}(t)-F_i^{n,\mathrm{em}}(t),
 \qquad i=1,2.
 \label{eq:transition-electromagnetic-relation}
\end{equation}
Their zero-transfer normalizations are
\begin{equation}
 \begin{aligned}F_1^{ud}(0)&=1,\\F_2^{ud}(0)&=\kappa_p-\kappa_n\simeq3.706.\end{aligned}
 \label{eq:vector-normalizations}
\end{equation}
Here $\kappa_p$ and $\kappa_n$ are the dimensionless anomalous magnetic moments in the usual nucleon magneton convention. These are local-current normalizations, independent of the particular double-distribution profile used for the GPDs.

The axial form factor $G_A^{ud}$ multiplies $\gamma^\alpha\gamma_5$ and describes the nucleon's axial spin response. Its value at zero transfer is the axial coupling $g_A$, taken as $1.27$ in our benchmark. The induced-pseudoscalar form factor $G_P^{ud}$ multiplies $\Delta^\alpha\gamma_5/(2M)$ and contributes to the longitudinal axial response. It is a form factor of the axial current, not a separately inserted pseudoscalar-density matrix element. The factor $1/(2M)$ is part of its definition; conventions with a different mass factor assign a correspondingly different numerical function to the pseudoscalar term. The pion-pole expression in Eq.~\eqref{eq:main-gpd-pion-pole} is the approximation used for this input in our benchmark, rather than its general definition~\cite{BernardAxial}.

The four sum rules in Eq.~\eqref{eq:main-gpd-moments} connect each GPD to its corresponding local-current form factor. These moments are independent of $\xi$ and supply the same local form factors that enter charged-lepton radiation. Their normalization must agree in the GPD and radiation amplitudes. Higher moments in $x$ give matrix elements of local operators with covariant derivatives~\cite{JiSpin}. Lorentz covariance requires their dependence on $\xi$ to be polynomial; this is the polynomiality constraint on a GPD~\cite{PolyakovWeiss}.

Forward limits and form factors do not determine the full dependence on $x,\xi,t$. We use a double-distribution construction to supply that dependence while respecting support and polynomiality~\cite{Amore,RadyushkinNFPD,RadyushkinSymmetries,MusatovRadyushkin}. Its normalized profile specifies how a fixed forward distribution is extended to nonzero longitudinal transfer. Changing that profile can leave both the forward density and the first moments unchanged. Such a change probes one selected aspect of nonforward structure. The rate comparison below also changes the forward input, the momentum-transfer correlation and the regular axial helicity-flip contribution; weak dependence on the profile alone is therefore not interpreted as general GPD insensitivity. The detailed flavor input and profile are given in Section~\ref{sec:input}. We keep the benchmark at $\mu=2$ GeV without evolution; the operator definition itself does not make this restriction.

The pion-pole part of $\widetilde E^{ud}$ is important for relating the photon and pion reactions. In the model used here, for $\xi>0$ it is written
\begin{equation}
 \begin{aligned}
 \widetilde E^{ud}_\pi(x,\xi,t;\mu)
 &=\theta(\xi-|x|)\frac{G_{P,\pi}^{ud}(t)}{2\xi}
 \phi_\pi\!\left(\frac{x+\xi}{2\xi};\mu\right),\\[4pt]
 G_{P,\pi}^{ud}(t)&=\frac{4M^2G_A^{ud}(t)}{m_\pi^2-t}.
 \end{aligned}
 \label{eq:main-gpd-pion-pole}
\end{equation}
The pion distribution amplitude obeys
\begin{equation}
 \int_0^1\dd z\,\phi_\pi(z;\mu)=1.
 \label{eq:pion-da-normalization}
\end{equation}
We introduce the variable
\begin{equation}
 z=\frac{x+\xi}{2\xi}.
 \label{eq:pion-pole-variable}
\end{equation}
This change of variable gives the required pole contribution to the pseudoscalar form factor:
\begin{equation}
 \int_{-1}^{1}\dd x\,\widetilde E^{ud}_\pi(x,\xi,t;\mu)=G_{P,\pi}^{ud}(t).
 \label{eq:pion-pole-moment}
\end{equation}
The analytic model retains this pole contribution alone. More generally,
\begin{equation}
 \widetilde E^{ud}=\widetilde E^{ud}_{\pi}
 +\widetilde E^{ud}_{\rm reg}.
 \label{eq:regular-pseudoscalar-gpd}
\end{equation}
The pion DA fixes the residue associated with the pion pole. Its use as the full shape throughout a spacelike transfer interval, and the omission of the regular term, are additional model assumptions. The pseudoscalar first moment constrains an integral and does not fix this shape. Our GK-based comparison includes a regular term, with its first moment also included in the local current. A change of the normalized pion DA can alter the $x$ dependence without changing this first moment. This supplies a conditional photon--pion relation within the specified pole model, even when $G_P$ is held fixed~\cite{PireMeson2017,ChenPion2024}.

Finally, an exclusive photon measurement does not give a GPD at a single value of $x$. After the isospin relation is used to express the amplitudes through proton flavors, it probes integrals of the form
\begin{equation}
 \mathcal X_a(\xi,t;Q^2,\mu)
 =\sum_f\int_{-1}^{1}\dd x\,
 C_a^f(x,\xi;Q^2,\mu)X^{f/p}(x,\xi,t;\mu).
 \label{eq:main-convolution}
\end{equation}
Here $a$ labels the photon reaction and $C_a^f$ is its short-distance coefficient. These integrals are the Compton form factors. At leading order, the quark propagators give poles at $x=\pm\xi$, with the prescriptions stated in Eq.~\eqref{eq:poles}. Their real parts require principal-value integrals over $x$, while their imaginary parts sample the GPDs at those pole positions. Both parts enter the photon amplitude, which must then be combined with lepton radiation where present and squared to obtain a cross section. Pion production involves related nucleon convolutions with an additional pion-DA factor. Once the universal distributions are specified, these different flavor and spin weights give correlated cross-section predictions. Their comparison with measurements tests the common hadronic input and the hard-scattering description.

\section{Photon amplitudes and cross sections}
\label{sec:amp}
The GPDs enter through the quark photon-emission amplitude. A complete charged-current calculation must also include radiation from the final charged lepton. We first construct their coherent sum and its current-conservation condition, then give the neutral-current amplitude and the differential phase space. The separation of the short-distance coefficient from the nucleon correlation follows the leading-power Compton factorization framework~\cite{CollinsFreund,JiOsborne}, with the weak-current flavor structures specified below.

\subsection{Charged-current photon production}
\begin{figure}[tbp]
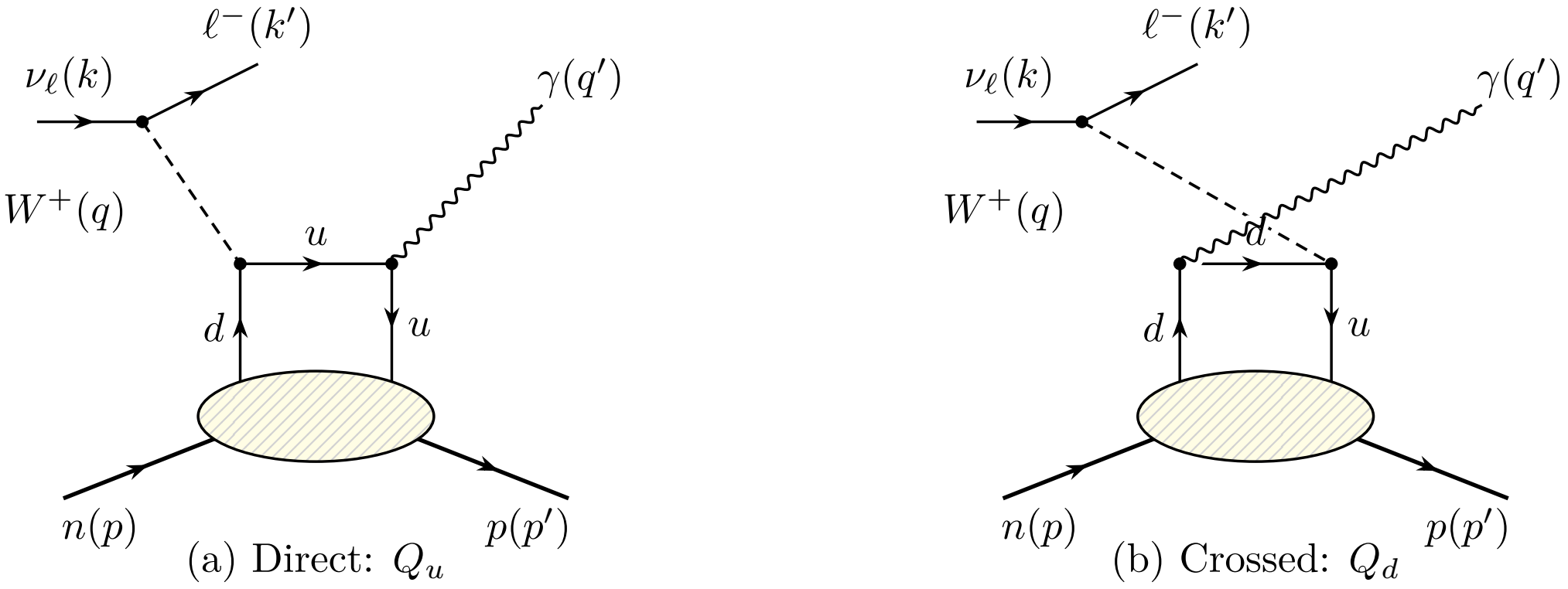

 \centering
 \begin{minipage}[t]{.485\linewidth}\centering\CChandbag{1}\end{minipage}\hfill
 \begin{minipage}[t]{.485\linewidth}\centering\CChandbag{2}\end{minipage}
 \caption{Leading charged-current handbag diagrams for $\nu_\ell n\to\ell^-p\gamma$, following the neutral-current construction of Ref.~\cite{Amore} with $W^+$ exchange and $d\to u$. The real photon couples to the outgoing $u$ segment in (a), with charge $Q_u$, and to the incoming $d$ segment in (b), with charge $Q_d$. The antineutrino pair follows by $W^+\to W^-$, $d\leftrightarrow u$, $n\leftrightarrow p$.}
 \label{fig:cc-handbags}
\end{figure}

\begin{figure}[tbp]
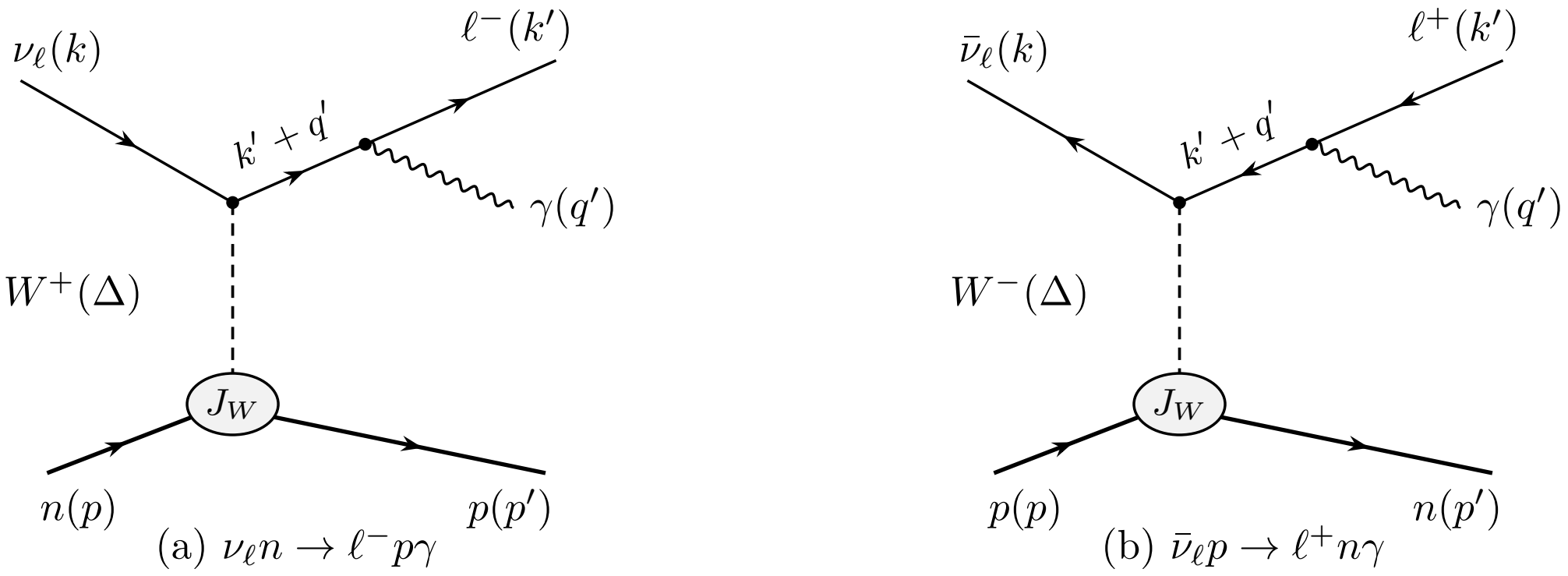

 \centering
 \begin{minipage}[t]{.485\linewidth}\centering\CCBetheHeitler{1}\end{minipage}\hfill
 \begin{minipage}[t]{.485\linewidth}\centering\CCBetheHeitler{2}\end{minipage}
 \caption{Charged-current Bethe--Heitler diagrams for (a) neutrino and (b) antineutrino exclusive photon production. The photon is emitted from the outgoing charged lepton. The hadronic blob is the local transition current with momentum transfer $\Delta=q-q'$.}
 \label{fig:cc-bh}
\end{figure}

In charged-current photon production, the observed photon can be emitted from the quark system or from the outgoing charged lepton. Figures~\ref{fig:cc-handbags} and \ref{fig:cc-bh} show the two mechanisms. They lead to the same external particles, so their amplitudes must be added before taking the absolute square. In particular, lepton radiation is not an independent event background that can simply be subtracted from the GPD contribution.

The relative sign and normalization of these terms are also fixed by electromagnetic current conservation. The photon-emission tensor of a charge-changing quark current is not separately transverse. A term fixed by the local weak current is needed, and its divergence cancels that of charged-lepton radiation. This is the electromagnetic Ward cancellation established in Ref.~\cite{Psaker}. We display it explicitly to fix the neutrino and antineutrino signs and to specify how the leading-power tensor is combined with exact external momenta. The choice of this combination is part of the approximation and is tested by comparing two current-conserving prescriptions.

The first moments in Eq.~\eqref{eq:main-gpd-moments} fix the local $V-A$ transition current:
\begin{equation}
 \begin{aligned}
 J^\nu(\Delta)=\bar u_p(p')\bigg[
 &\gamma^\nu F_1^{ud}+\frac{i\sigma^{\nu\rho}\Delta_\rho}{2M}F_2^{ud}
 -\gamma^\nu\gamma_5G_A^{ud}\\
 &-\frac{\Delta^\nu}{2M}\gamma_5G_P^{ud}\bigg]u_n(p).
 \end{aligned}
 \label{eq:transition-current}
\end{equation}
This is the current used in charged-lepton radiation. We first write the neutrino reaction $\nu_\ell n\to\ell^-p\gamma$ to fix the charge conventions, and then give its antineutrino conjugate. The lightlike momentum and transverse metric are defined by
\begin{equation}
 \begin{aligned}
 \widehat P^\mu&=P^\mu-\frac{P^2}{2}n^\mu,
 &\widehat P^2&=0,&\widehat P\cdot n&=1,\\
 g_\perp^{\mu\nu}&=g^{\mu\nu}-\widehat P^\mu n^\nu-n^\mu\widehat P^\nu.
 \end{aligned}
 \label{eq:lightlike-basis}
\end{equation}
The numerical photon calculation chooses the lightlike direction along the real photon. With exact external momenta this gives
\begin{equation}
 \begin{aligned}
 n^\mu&=\frac{q'^\mu}{P\cdot q'},\\
 \xi&=\frac{Q^2+t}{Q^2(2/x_B-1)+t}.
 \end{aligned}
 \label{eq:photon-aligned-basis}
\end{equation}
The distinction from the leading approximation $x_B/(2-x_B)$ is retained as a specified finite-power choice and is tested on the integrated photon rates.

\clearpage

For an incoming $d$ quark of momentum $a$, momentum conservation fixes the outgoing $u$-quark momentum to
\begin{equation}
 b=a+q-q'.
 \label{eq:quark-line-momentum-conservation}
\end{equation}
The open quark-line kernel is
\begin{equation}
 \begin{aligned}
 K^{\mu\nu}(a,q,q')
 &=Q_u\gamma^\mu\frac{\slsh a+\slsh q}{(a+q)^2+i0}\Gamma^\nu\\
 &\quad+Q_d\Gamma^\nu\frac{\slsh a-\slsh q'}{(a-q')^2+i0}\gamma^\mu,\\
 \Gamma^\nu&=\gamma^\nu(1-\gamma_5).
 \end{aligned}
 \label{eq:kernel}
\end{equation}
The quark charges are $Q_u=2/3$ and $Q_d=-1/3$ in units of $e>0$. The first term emits the photon after the flavor change (Fig.~\ref{fig:cc-handbags}a) and the second before it (Fig.~\ref{fig:cc-handbags}b). Contracting with $q'_\mu$ between on-shell spinors gives
\begin{equation}
 q'_\mu\bar u_u(b)K^{\mu\nu}u_d(a)=(Q_u-Q_d)\,\bar u_u(b)\Gamma^\nu u_d(a)=\bar u_u(b)\Gamma^\nu u_d(a).
 \label{eq:quarkward}
\end{equation}
The divergence is therefore fixed by the charged weak vertex and does not vanish. For the equal-charge electromagnetic case it does. This is the basic reason the charged-current radiative amplitude cannot be treated as in electroproduction. At the hadronic level, the exact Ward identity is
\begin{equation}
 q'_\mu T^{\mu\nu}=J^\nu(\Delta),\qquad\Delta=q-q'.
 \label{eq:hadronic-ward}
\end{equation}
The local transition current is defined in Eq.~\eqref{eq:transition-current}.

The leading-power momentum assignments are
\begin{equation}
 \begin{aligned}
 a&=(x+\xi)\widehat P,&b&=(x-\xi)\widehat P,\\
 q&=-2\xi\widehat P+\frac{Q^2}{4\xi}n,&q'&=\frac{Q^2}{4\xi}n.
 \end{aligned}
 \label{eq:collinear-momenta}
\end{equation}
The two propagator virtualities are therefore
\begin{equation}
 \begin{aligned}(a+q)^2&=\frac{Q^2}{2\xi}(x-\xi),\\
 (a-q')^2&=-\frac{Q^2}{2\xi}(x+\xi).
 \end{aligned}
 \label{eq:quark-virtualities}
\end{equation}
The charge-weighted poles are organized as
\begin{equation}
 C_\pm(x,\xi)=\frac{Q_u}{x-\xi+i0}\pm\frac{Q_d}{x+\xi-i0}.
 \label{eq:poles}
\end{equation}
The transverse projection of the chiral-even density is
\begin{equation}
 \begin{aligned}
 T^{\mu\nu}_{\perp,\mathrm{coll}}&=S^{\mu\nu}\mathscr F_++\mathscr E^{\mu\nu}\mathscr F_-,\\
 \mathscr F_\pm&=\int_{-1}^{1}\dd x\,C_\pm(x,\xi)[F^{ud}(x)-\widetilde F^{ud}(x)].
 \end{aligned}
 \label{eq:projected}
\end{equation}
The tensor structures are
\begin{equation}
 \begin{aligned}S^{\mu\nu}&=-g_\perp^{\mu\nu},\\\mathscr E^{\mu\nu}&=-i\epsilon^{\mu\nu\alpha\beta}\widehat P_\alpha n_\beta.\end{aligned}
 \label{eq:transverse-tensor-structures}
\end{equation}
The direct and crossed orderings carry, respectively,
\begin{equation}
 \frac{Q_u(S+\mathscr E)}{x-\xi+i0},\qquad\frac{Q_d(S-\mathscr E)}{x+\xi-i0}.
 \label{eq:ordered-pole-structures}
\end{equation}
The symmetric structure consequently carries axial as well as vector transition information. The kernel also produces a term fixed by first moments:
\begin{equation}
 T^{\mu\nu}_{\mathrm{loc}}=\frac{8\xi}{Q^2}(Q_u-Q_d)\widehat P^\mu\widehat P^\nu\int_{-1}^{1}\dd x\,[F^{ud}-\widetilde F^{ud}].
 \label{eq:localtensor}
\end{equation}
This term follows from the distributional identity
\begin{equation}
 \frac{x-\xi}{(Q^2/2\xi)(x-\xi+i0)}=\frac{2\xi}{Q^2}.
 \label{eq:local-pole-identity}
\end{equation}
The crossed analogue is treated in the same way. The cancellation holds as a distribution: the pole prescription gives
\begin{equation}
 \begin{aligned}
 \frac{1}{x-\xi+i0}
 &=\operatorname{PV}\frac{1}{x-\xi}-i\pi\delta(x-\xi),\\
 (x-\xi)\operatorname{PV}\frac{1}{x-\xi}&=1,
 \qquad (x-\xi)\delta(x-\xi)=0.
 \end{aligned}
 \label{eq:distributional-pole-cancellation}
\end{equation}
The numerator therefore removes the propagator pole and leaves an unweighted first moment. The collinear current is defined by
\begin{equation}
 J^\nu_{\mathrm{coll}}=2\widehat P^\nu\int\dd x\,[F^{ud}-\widetilde F^{ud}].
 \label{eq:collinear-current}
\end{equation}
We obtain
\begin{equation}
 \begin{aligned}
 T^{\mu\nu}_{\mathrm{coll}}
 &=T^{\mu\nu}_{\perp,\mathrm{coll}}+\frac{\widehat P^\mu}{\widehat P\cdot q'}J^\nu_{\mathrm{coll}},\\
 q'_\mu T^{\mu\nu}_{\mathrm{coll}}&=J^\nu_{\mathrm{coll}}.
 \end{aligned}
 \label{eq:collward}
\end{equation}
A transverse-only leading-power tensor therefore cannot satisfy the Ward identity. The local term is required.

The outgoing charged lepton radiates through the Bethe--Heitler-type diagram of Fig.~\ref{fig:cc-bh}. We define the leptonic current and its photon-emission counterpart by
\begin{equation}
 \begin{aligned}
 L_\nu
 &=\bar u_\ell(k')\gamma_\nu(1-\gamma_5)u_\nu(k),\\[5pt]
 R^\mu{}_\nu
 &=Q_\ell\bar u_\ell(k')\gamma^\mu
 \frac{\slsh k'+\slsh q'+m_\ell}{(k'+q')^2-m_\ell^2+i0}
 \gamma_\nu(1-\gamma_5)u_\nu(k).
 \end{aligned}
 \label{eq:leptonic-radiation-current}
\end{equation}
The external Dirac equation then gives
\begin{equation}
 q'_\mu R^\mu{}_\nu=Q_\ell L_\nu.
 \label{eq:leptonic-radiation-ward}
\end{equation}
The full amplitude is
\begin{equation}
 \begin{aligned}
 \mathcal M&=\frac{eG_FV_{ud}}{\sqrt2}\,\epsilon^*_\mu(q')
 \left[L_\nu T^{\mu\nu}+R^\mu{}_\nu J^\nu(\Delta)\right],\\
 q'_\mu\left[L_\nu T^{\mu\nu}+R^\mu{}_\nu J^\nu\right]
 &=(1+Q_\ell)L_\nu J^\nu=0.
 \end{aligned}
 \label{eq:amplitude}
\end{equation}
The contraction in the second line vanishes identically for $Q_\ell=-1$. This is an amplitude-level check that does not depend on any GPD model. It also means that dropping the nontransverse hadronic term while keeping the lepton diagram is inconsistent.

For any reference vector $r$ with $r\cdot q'\neq0$, define
\begin{equation}
 \begin{aligned}
 T_r^{\mu\nu}&=T^{\mu\nu}-\frac{r^\mu}{r\cdot q'}J^\nu,\\
 R_r{}^\mu{}_\nu&=R^\mu{}_\nu+\frac{r^\mu}{r\cdot q'}L_\nu.
 \end{aligned}
 \label{eq:transverse-current-redefinition}
\end{equation}
The redefined tensors satisfy
\begin{equation}
 q'_\mu T_r^{\mu\nu}=0,\qquad q'_\mu R_r{}^\mu{}_\nu=0.
 \label{eq:redefined-current-ward}
\end{equation}
Their coherent sum leaves the full amplitude unchanged:
\begin{equation}
 L_\nu T^{\mu\nu}+R^\mu{}_\nu J^\nu=L_\nu T_r^{\mu\nu}+R_r{}^\mu{}_\nu J^\nu.
 \label{eq:invariant-current-sum}
\end{equation}
With exact external momenta and a leading-power transverse tensor, we use
\begin{equation}
 \begin{aligned}
 T^{\mu\nu}_{r,\mathrm{app}}
 &=\left(\delta^\mu{}_\alpha-\frac{r^\mu q'_\alpha}{r\cdot q'}\right)T^{\alpha\nu}_{\perp,\mathrm{coll}},\\
 T^{\mu\nu}_{\mathrm{app}}
 &=T^{\mu\nu}_{r,\mathrm{app}}+\frac{r^\mu}{r\cdot q'}J^\nu.
 \end{aligned}
 \label{eq:completion}
\end{equation}
The approximate tensors obey
\begin{equation}
 q'_\mu T_{r,\mathrm{app}}^{\mu\nu}=0,\qquad q'_\mu T_{\mathrm{app}}^{\mu\nu}=J^\nu.
 \label{eq:approximate-current-ward}
\end{equation}
The full radiative amplitude is transverse after charged-lepton emission is included. The construction reduces to Eq.~\eqref{eq:collward} in the collinear limit. We take $r=\widehat P$. This is a prescription, not a calculation of twist-three matrix elements. Different admissible completions differ by power-suppressed transverse pieces, and their size is a systematic that must be assessed.

For $\bar\nu_\ell p\to\ell^+n\gamma$, the hard kernel follows by interchanging $Q_u$ and $Q_d$ and using the $du$ distributions. Its divergence is
\begin{equation}
 q'_\mu T_-^{\mu\nu}=-J_-^\nu.
 \label{eq:antineutrino-hadronic-ward}
\end{equation}
The antilepton currents are
\begin{equation}
 \begin{aligned}
 \bar L_\nu&=\bar v_\nu(k)\gamma_\nu(1-\gamma_5)v_\ell(k'),\\[4pt]
 \bar R^\mu{}_\nu&=Q_\ell\bar v_\nu(k)\gamma_\nu(1-\gamma_5)
 \frac{-\slsh k'-\slsh q'+m_\ell}{2k'\cdot q'+i0}
 \gamma^\mu v_\ell(k').
 \end{aligned}
 \label{eq:antineutrino-leptonic-currents}
\end{equation}
Their Ward identity and the cancellation in the total amplitude read
\begin{equation}
 \begin{aligned}
 q'_\mu\bar R^\mu{}_\nu&=+\bar L_\nu,\\
 -\bar L_\nu J_-^\nu+\bar L_\nu J_-^\nu&=0.
 \end{aligned}
 \label{eq:antineutrino-radiative-ward}
\end{equation}
The relative sign between the two antineutrino amplitudes is therefore fixed by this cancellation. Simply reversing the leptonic trace of the neutrino result omits the change in charge assignment and the negative local divergence, and gives an incorrect interference term.

\subsection{Neutral-current photon production}
\begin{figure}[tbp]
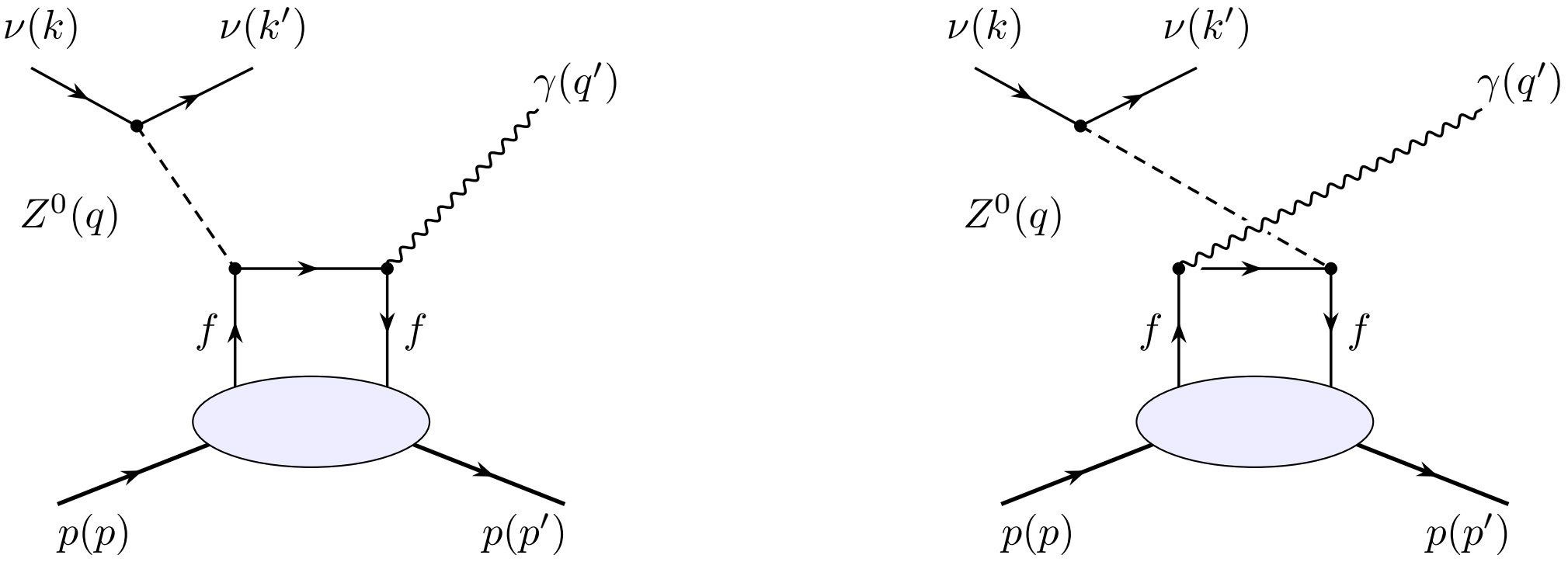

\centering
\begin{minipage}[t]{.485\linewidth}\centering\NChandbag{1}\end{minipage}\hfill
\begin{minipage}[t]{.485\linewidth}\centering\NChandbag{2}\end{minipage}
\caption{Neutral-current photon production on a proton. A $Z^0$ couples to a quark of flavor $f=u,d$, and the real photon is emitted after or before that vertex. The lower blob contains the flavor-diagonal proton GPDs. The proton and quark flavors are unchanged. The antineutrino diagrams have the same hadronic structure with the corresponding antineutrino lepton current. There is no outgoing-charged-lepton radiation diagram.}
\label{fig:nc-handbags}
\end{figure}

For neutral-current production there is no outgoing charged lepton, and the neutrino cannot emit the real photon through a tree-level electromagnetic vertex. The photon therefore comes from the quark system. The quark flavor is unchanged at the neutral weak vertex. Figure~\ref{fig:nc-handbags} makes the difference from charged-current production explicit. Both neutrinos and antineutrinos contribute to the neutral-current proton sample because the escaping lepton does not identify the incident sign.

We use the tree-level neutral quark current
\begin{equation}
 \begin{aligned}
 J_Z^\nu&=\sum_{f=u,d}\bar f\gamma^\nu(g_V^f-g_A^f\gamma_5)f,\\
 g_V^f&=T_3^f-2Q_f\sin^2\theta_W,\qquad g_A^f=T_3^f.
 \end{aligned}
 \label{eq:joint-neutral-current}
\end{equation}
Here $T_3^u=1/2$, $T_3^d=-1/2$ and $\sin^2\theta_W=0.23122$. Strange and heavier-flavor GPDs are set to zero in this benchmark. The coupling convention is fixed by 
\begin{equation}
 \mathcal M_Z=(eG_F/\sqrt2)\epsilon_\mu^*L_\nu T_Z^{\mu\nu}.
 \label{eq:nc-amplitude-normalization}
\end{equation}
There is no Cabibbo factor. Define
\begin{equation}
 I_\pm[Y]=\int_{-1}^{1}\dd x\,
 \left(\frac{1}{x-\xi+i0}\pm\frac{1}{x+\xi-i0}\right)Y(x,\xi,t).
 \label{eq:joint-pole-operators}
\end{equation}
In the tensor conventions used above, the photon-aligned leading-power neutral tensor is
\begin{align}
 T_Z^{\mu\nu}={}&S^{\mu\nu}\sum_fQ_f
       \{g_V^f I_+[F^f]-g_A^f I_+[\widetilde F^f]\}
 \nonumber\\
 &+\mathscr E^{\mu\nu}\sum_fQ_f
       \{g_A^f I_-[F^f]-g_V^f I_-[\widetilde F^f]\}.
 \label{eq:joint-neutral-tensor}
\end{align}
The flavor-diagonal proton correlators $F^f,\widetilde F^f$ use the spinor decomposition of Eq.~\eqref{eq:main-gpd-decomposition} with unchanged external nucleon species. Equal incoming and outgoing quark charges give 
\begin{equation}
 q'_\mu T_Z^{\mu\nu}=0.
 \label{eq:nc-photon-ward}
\end{equation}
There is no charged-lepton radiation diagram. The absence of that diagram does not remove pion misidentification, secondary-photon backgrounds or uncertainties in the nonforward input. Equation~\eqref{eq:joint-neutral-tensor} is a leading-power description, not an all-scale radiative nucleon model.

\subsection{From amplitudes to cross sections}
\label{sec:phase}
The cross section is obtained by squaring the complete amplitude and integrating over allowed final momenta. In invariant form,
\begin{equation}
 \dd\sigma={\overline{|\mathcal M|^2}\over4p\cdot k}\,\dd\Phi_3,
 \qquad p\cdot k=ME_\nu.
 \label{eq:invariant-rate}
\end{equation}
Here $\dd\Phi_3$ is the invariant phase space for the final lepton, nucleon and photon.

 If $\mathcal M_H$ and $\mathcal M_L$ denote hadronic photon emission and charged-lepton radiation in a common gauge prescription, the charged-current rate contains
\begin{equation}
 \overline{|\mathcal M|^2}
 =\overline{|\mathcal M_H|^2}+\overline{|\mathcal M_L|^2}
 +2\operatorname{Re}\overline{\mathcal M_H\mathcal M_L^*}.
 \label{eq:coherent-rate}
\end{equation}
The last term is interference. It can either increase or decrease the rate and cannot be interpreted as a positive event component. Only the complete sum is observable. Its magnitude alone does not determine which squared amplitude dominates. We report the three integrals in a fixed conserved decomposition in Section~\ref{sec:prediction-tests}. A numerical response to a specified GPD change is better defined than a positive ``GPD fraction'' of a coherent rate. The bar indicates the average over the initial nucleon spin and the sum over final spins and photon polarizations; the incoming neutrino has its physical helicity and is not spin averaged.

Resolved photons in this selection must also be distinguished from inclusive QED corrections and soft or collinear radiation. The factorization analysis of Ref.~\cite{TomalakQED} addresses important flavor-dependent radiative effects in accelerator-neutrino scattering. Its correction factors cannot be transferred directly to this exclusive hard-photon sample with invariant-mass and isolation cuts. A matched treatment would have to specify the event definition and avoid counting the same radiation twice. Unresolved real-photon emission below the $0.5$ GeV threshold belongs with the virtual and unresolved-real QED correction to the non-radiative channel. The threshold alone is not a soft expansion valid throughout that interval. The resolved sample instead requires the stated energy, invariant-mass and isolation cuts; an event generator must respect that partition when combining samples. We do not include such higher-order corrections here.

For comparison with kinematic bins we use
\begin{equation}
 {\dd^4\sigma\over\dd x_B\,\dd Q^2\,\dd t\,\dd\phi}
 ={x_By^2\over32(2\pi)^4Q^4\sqrt{1+4M^2x_B^2/Q^2}}
 \overline{|\mathcal M|^2}.
 \label{eq:fourfold}
\end{equation}
Here $\phi$ is the recoil azimuth around the virtual-current direction. This formula is used with the finite-lepton-mass support, rather than extending its integration into forbidden momenta. The following Jacobian relates the invariant phase space to these measured variables.

The final-lepton energy is
\begin{equation}
 E'=E_\nu-Q^2/(2Mx_B).
 \label{eq:final-lepton-energy}
\end{equation}
After integration over the lepton azimuth, the Jacobian is
\begin{equation}
 \begin{aligned}
 \left.\frac{\dd^3\bm k'}{(2\pi)^32E'}\right|_{\rm az}
 &=\frac{\dd E'\dd Q^2}{16\pi^2E_\nu},\\
 \frac{\dd\Phi_3}{\dd x_B\dd Q^2\dd t\dd\phi}
 &=\frac{Q^2}{1024\pi^4E_\nu M^2x_B^2|\bm q|}.
 \end{aligned}
 \label{eq:massive-jacobian}
\end{equation}
The virtual-current three-momentum entering this expression has magnitude
\begin{equation}
 |\bm q|=\sqrt{[Q^2/(2Mx_B)]^2+Q^2}.
 \label{eq:virtual-current-three-momentum}
\end{equation}
The physical final lepton must satisfy
\begin{equation}
 E'\ge m_\ell,\qquad |\cos\theta_\ell|\le1.
 \label{eq:physical-lepton-support}
\end{equation}
In these variables this requires
\begin{equation}
 E'\ge\frac{Q^2+m_\ell^2}{4E_\nu}+\frac{E_\nu m_\ell^2}{Q^2+m_\ell^2}.
 \label{eq:lepton-boundary}
\end{equation}
Using a massless boundary with this Jacobian is inconsistent. The exact hadronic two-body boundary in $t$ is
\begin{equation}
 \begin{aligned}
 t_{\mathrm{fwd,bwd}}
 &=-Q^2-\frac{(W^2-M^2)(W^2-M^2-Q^2)}{2W^2}\\
 &\quad\pm\frac{(W^2-M^2)\sqrt{\lambda(W^2,-Q^2,M^2)}}{2W^2}.
 \end{aligned}
\end{equation}
The function is
\begin{equation}
 \lambda(a,b,c)=a^2+b^2+c^2-2ab-2ac-2bc.
 \label{eq:kallen-function}
\end{equation}

\section{Common input and expected interaction counts}
\label{sec:input}\label{sec:flux}\label{sec:completion}
The cross sections are conditional on the nucleon GPDs, local weak form factors and, for pion production, the meson distribution amplitude. We use one common set of these inputs throughout. In a phenomenological application the nucleon functions can be supplied by parameterizations constrained in other reactions, with their uncertainties propagated through all three amplitudes. No separate DUNE determination of those functions is required.

Studies of electromagnetic Compton scattering quantify the dependence on higher-order coefficient functions~\cite{KumerickiSinglet2007} and develop fitting procedures that account for perturbative order and parametrization choices~\cite{KumerickiFits2008,KumerickiSmallX2010}. They provide context for assessing hadronic-input dependence; the present weak rates use the leading-order coefficients specified above.

The analytic model below gives an explicit test case for the amplitudes and integration. It is not a fitted small-$x$ valence distribution. Its densities vanish as $\beta^{1/2}$, whereas the GK-based valence functions used for comparison behave approximately as $\beta^{-0.48}$ at the input scale. Both complete rate rows are therefore reported together. The GK-based quark input defined in Appendix~\ref{app:validation} uses regular distributions constrained by parton densities, form factors and meson electroproduction~\cite{GK2013,GK2009}. The term GK-based indicates our adaptations of the local normalizations and pion-pole prescription, specified below. This comparison tests how the rates depend on a parametrization constrained in other reactions. It includes an unpolarized sea and Regge-type correlations between momentum fraction and transfer. Its local current is constructed from its own first moments. Neither input has a fitted covariance ensemble; their difference is a comparison of specified models, not a confidence interval.

For the analytic model we use the following valence functions at $\mu=2$ GeV:
\begin{equation}
 u_v(\beta)=\frac{2\beta^{1/2}(1-\beta)^3}{B(3/2,4)},\qquad d_v(\beta)=\frac{\beta^{1/2}(1-\beta)^4}{B(3/2,5)}.
 \label{eq:benchmark-pdfs}
\end{equation}
Here $B$ is the Euler beta function, normalizing the valence integrals to two up quarks and one down quark. The helicity inputs are
\begin{equation}
 \Delta u_v=0.84\frac{u_v}{2},\qquad\Delta d_v=-0.43d_v.
 \label{eq:helicity-forward-input}
\end{equation}
Antiquarks and the $D$-term are absent. The double-distribution transform of Section~6 of Ref.~\cite{Amore} is applied with profile exponent $b=1$ and $b=2$. The forward helicity-flip density is defined by 
\begin{equation}
 e^{ud}(\beta)\equiv E^{ud}(\beta,0,0;\mu)
 =1.673\frac{u_v(\beta)}2+2.033d_v(\beta).
 \label{eq:helicity-flip-forward-input}
\end{equation}
The local-current input is
\begin{equation}
 \begin{aligned}
 F_1^{ud}&=D_V,&F_2^{ud}&=3.706D_V,\\
 G_A^{ud}&=1.27D_A,&G_P^{ud}&=\frac{4M^2G_A^{ud}}{m_\pi^2-t}.
 \end{aligned}
 \label{eq:benchmark-ffs}
\end{equation}
The vector and axial transfer factors are
\begin{equation}
 \begin{aligned}
 D_V(t)&=\left[1-\frac{t}{0.71\,\mathrm{GeV}^2}\right]^{-2},\\
 D_A(t)&=\left[1-\frac{t}{(1.03\,\mathrm{GeV})^2}\right]^{-2}.
 \end{aligned}
 \label{eq:dipole-transfer-factors}
\end{equation}
We use $m_\pi=0.13957$ GeV. The pion-pole term is normalized consistently with the asymptotic pion distribution amplitude. The first moments therefore satisfy the same current as the radiation amplitude. The model is fixed at one scale and carries no evolution, and it is not a PDF-fit result.

The flavor-separated inputs needed for the neutral-current amplitude are
\begin{align}
 (f_H^u,f_H^d)&=(u_v,d_v),&
 (f_E^u,f_E^d)&=(1.673u_v/2,-2.033d_v).\\
 (f_{\widetilde H}^u,f_{\widetilde H}^d)&=(0.84u_v/2,-0.43d_v).
 \label{eq:joint-flavor-input}
\end{align}
The transfer factors are $D_V$ for $H,E$ and $D_A$ for $\widetilde H$. The pion-pole flavor assignments are
\begin{equation}
 \widetilde E^u=\frac{\widetilde E^{ud}}2,\qquad\widetilde E^d=-\frac{\widetilde E^{ud}}2.
 \label{eq:pion-pole-flavor-input}
\end{equation}
These assignments define the analytic model and recover its charged-current transition. They are model choices, not independent flavor measurements.

For $X=H,E,\widetilde H$, the GPD is constructed from a forward function and a normalized double-distribution profile:
\begin{align}
 X^f(x,\xi,t)&=\mathcal T_X(t)\int_0^1\dd\beta
 \int_{-1+\beta}^{1-\beta}\dd\alpha\,
 \delta(x-\beta-\xi\alpha)f_X^f(\beta)\pi_b(\beta,\alpha).\\
 \pi_b(\beta,\alpha)&=
 \frac{\Gamma(2b+2)}{2^{2b+1}\Gamma(b+1)^2}
 \frac{[(1-\beta)^2-\alpha^2]^b}{(1-\beta)^{2b+1}}.
 \label{eq:joint-dd-profile}
\end{align}
The transfer factors in this construction are
\begin{equation}
 \mathcal T_H=\mathcal T_E=D_V,\qquad\mathcal T_{\widetilde H}=D_A.
 \label{eq:gpd-transfer-factors}
\end{equation}
The analytic model uses $b=1$, with the forward densities and flavor assignments of Eqs.~\eqref{eq:benchmark-pdfs}, \eqref{eq:helicity-forward-input}, \eqref{eq:helicity-flip-forward-input} and \eqref{eq:joint-flavor-input}. The choice $b=2$ changes only its normalized nonforward profile. The profile integrates to one in $\alpha$~\cite{MusatovRadyushkin}.

In the phenomenological comparison, the corresponding zero-skewness input has the form
\begin{equation}
 X^f(\beta,0,t)=X^f(\beta,0,0)
 \exp\!\left[t\left(b_X^f-\alpha_X^{\prime f}\ln\beta\right)\right].
 \label{eq:regge-input-correlation}
\end{equation}
The transfer slope depends on the momentum fraction. We use the documented regular quark distributions of Refs.~\cite{GK2013,GK2009}. A public numerical implementation of the GK parametrization is provided by PARTONS (PARtonic Tomography Of Nucleon Software), a C++ framework for calculating GPDs and observables in hard exclusive processes~\cite{PARTONS}. For the comparison developed here, we charge-normalize the approximate valence $H$ densities, use the common PCAC pion-pole prescription with the axial first moment of the GK input, and include a regular $\widetilde E$. The resulting distributions define a modified GK input with fixed parameters; no parameters are fitted to data in this calculation. A calculation with the vector sea removed isolates its effect without changing vector-current first moments.

We compare our implementation directly with the numerical GK routines provided by the PARTONS framework described in Ref.~\cite{PARTONS}. We execute the original C++ numerical and distribution-building function bodies in a standalone test program that supplies containers and Gauss integration. This comparison uses the GPD routines extracted from PARTONS; the cross-section calculation is performed by our own code. Both calculations use $\mu^2=4\,\mathrm{GeV}^2$. Table~\ref{tab:public-gpd-comparison} gives the original public output beside our output; its residual column applies the documented changes to the public values. The comparison also exposes a small additional convention change: the public Pauli normalizations are $(1.67,-2.03)$, whereas ours are $(1.673,-2.033)$. Together with the valence charge normalization and replacement of the public pion pole by the common PCAC pole with our stated masses, these are the changes applied to the public output for the numerical check. Regular sea terms and $\widetilde H$ are unchanged.

After those changes, the largest tested GPD difference divided by $\max(1,|F_{\rm ours}|)$ is $3.8\times10^{-5}$ over all tested points. This is a sampled implementation comparison, not a proof of equality over the full support. The public central-region integration retains its $10^{-9}$ lower cutoff in the forward fraction, while ours integrates to zero. The same external convolution applied to each set of GPDs gives Table~\ref{tab:public-cff-comparison}. We define this diagnostic as
\begin{equation}
 \begin{aligned}
 I_-^{u-d}[F](\xi,t)&=\int_{-1}^{1}\dd x\,
 [F^u(x,\xi,t)-F^d(x,\xi,t)]\\
 &\quad\times\left[\frac{1}{x-\xi+i0}-\frac{1}{x+\xi-i0}\right].
 \end{aligned}
 \label{eq:public-model-CFF-check}
\end{equation}
This difference of the two pole convolutions is the diagnostic reported in Table~\ref{tab:public-cff-comparison}, before weak flavor weights and spinor factors. The largest scaled complex-convolution difference after the documented changes is $3.7\times10^{-5}$. The CFFs here are formed by our common convolution routine from the two GPD implementations; the PARTONS hard-CFF module has not been run.

\begin{table}[tbp]
\centering
\caption{Original public numerical GPDs and the GK-based input used here, including $x=0.199$ just inside $x=\xi=0.20$ and $x=0.005$ at $\xi=0.08$. The first four numerical columns show unadjusted public and present values. The last column is the maximum scaled $u,d$ residual after the documented normalization and pole changes. All GPDs are dimensionless; $\mu=2$ GeV. Residuals below $10^{-14}$ are at numerical round-off.}
\label{tab:public-gpd-comparison}
\footnotesize
\begin{tabular}{lrrrrr}
\toprule
GPD & Public $u$ & Ours $u$ & Public $d$ & Ours $d$ & Adjusted residual\\
\midrule
\multicolumn{6}{c}{$(x,\xi,t/\mathrm{GeV}^2)=(0.100,0.20,-0.25)$} \\
$H$ & 3.39733 & 3.40880 & 2.16422 & 2.15898 & $3.4\times10^{-7}$ \\
$E$ & 1.72582 & 1.73013 & -3.63850 & -3.64289 & $9.4\times10^{-7}$ \\
$\widetilde H$ & 1.51915 & 1.51916 & -0.61214 & -0.61214 & $3.3\times10^{-6}$ \\
$\widetilde E$ & 32.17130 & 33.94978 & -11.53411 & -13.31246 & $3.0\times10^{-6}$ \\
\multicolumn{6}{c}{$(x,\xi,t/\mathrm{GeV}^2)=(0.400,0.30,-1.00)$} \\
$H$ & 0.53244 & 0.53467 & 0.19950 & 0.19881 & $<10^{-14}$ \\
$E$ & 0.23304 & 0.23346 & -0.17561 & -0.17586 & $<10^{-14}$ \\
$\widetilde H$ & 0.56979 & 0.56979 & -0.16733 & -0.16733 & $<10^{-14}$ \\
$\widetilde E$ & 0.68088 & 0.68088 & 0.19454 & 0.19454 & $<10^{-14}$ \\
\multicolumn{6}{c}{$(x,\xi,t/\mathrm{GeV}^2)=(-0.200,0.08,-0.10)$} \\
$H$ & -0.19499 & -0.19499 & -0.19499 & -0.19499 & $<10^{-14}$ \\
$E$ & 0.16408 & 0.16408 & 0.16408 & 0.16408 & $<10^{-14}$ \\
$\widetilde H$ & 0.00000 & 0.00000 & 0.00000 & 0.00000 & $<10^{-14}$ \\
$\widetilde E$ & 0.00000 & 0.00000 & 0.00000 & 0.00000 & $<10^{-14}$ \\
\multicolumn{6}{c}{$(x,\xi,t/\mathrm{GeV}^2)=(0.199,0.20,-0.25)$} \\
$H$ & 2.65666 & 2.66687 & 1.46256 & 1.45823 & $6.0\times10^{-9}$ \\
$E$ & 1.50452 & 1.50762 & -2.12688 & -2.12969 & $1.5\times10^{-8}$ \\
$\widetilde H$ & 1.43892 & 1.43892 & -0.51756 & -0.51756 & $4.7\times10^{-8}$ \\
$\widetilde E$ & 9.79443 & 9.81808 & 2.52275 & 2.49910 & $1.5\times10^{-7}$ \\
\multicolumn{6}{c}{$(x,\xi,t/\mathrm{GeV}^2)=(0.005,0.08,-0.10)$} \\
$H$ & 5.26947 & 5.28928 & 3.25246 & 3.24310 & $1.4\times10^{-5}$ \\
$E$ & 4.75551 & 4.76520 & -7.86233 & -7.87325 & $2.3\times10^{-5}$ \\
$\widetilde H$ & 1.98322 & 1.98330 & -0.91498 & -0.91502 & $3.8\times10^{-5}$ \\
$\widetilde E$ & 169.40419 & 193.81504 & -121.30419 & -145.71281 & $9.0\times10^{-6}$ \\
\bottomrule
\end{tabular}
\end{table}

\begin{table}[tbp]
\centering
\caption{Isovector pole convolutions $I_-^{u-d}[F]$ defined in Eq.~\eqref{eq:public-model-CFF-check}. Public GPDs are integrated with the same external pole operator as ours. The middle column applies the documented modifications before comparison. These dimensionless numbers test the GPD implementation and its convolution, not a separate PARTONS amplitude calculation.}
\label{tab:public-cff-comparison}
\footnotesize
\begin{tabular}{lrrr}
\toprule
GPD & Original public & Adjusted public & Ours\\
\midrule
\multicolumn{4}{c}{$(\xi,t/\mathrm{GeV}^2)=(0.20,-0.25)$} \\
$H$ & $-2.4912-3.7390i$ & $-2.5319-3.7844i$ & $-2.5319-3.7844i$ \\
$E$ & $-16.6517-11.2986i$ & $-16.6786-11.3170i$ & $-16.6786-11.3170i$ \\
$\widetilde H$ & $-4.7033-6.1213i$ & $-4.7033-6.1213i$ & $-4.7034-6.1213i$ \\
$\widetilde E$ & $-210.5072-21.2335i$ & $-229.4766-21.2335i$ & $-229.4770-21.2335i$ \\
\multicolumn{4}{c}{$(\xi,t/\mathrm{GeV}^2)=(0.30,-1.00)$} \\
$H$ & $-0.2770-1.1285i$ & $-0.2825-1.1401i$ & $-0.2825-1.1401i$ \\
$E$ & $-1.9885-2.1557i$ & $-1.9917-2.1592i$ & $-1.9917-2.1592i$ \\
$\widetilde H$ & $-1.6059-2.8931i$ & $-1.6059-2.8931i$ & $-1.6059-2.8931i$ \\
$\widetilde E$ & $-17.2960-3.3600i$ & $-23.0137-3.3600i$ & $-23.0137-3.3600i$ \\
\multicolumn{4}{c}{$(\xi,t/\mathrm{GeV}^2)=(0.08,-0.10)$} \\
$H$ & $-5.1447-7.2045i$ & $-5.2249-7.3078i$ & $-5.2250-7.3078i$ \\
$E$ & $-40.9698-34.8320i$ & $-41.0357-34.8884i$ & $-41.0368-34.8884i$ \\
$\widetilde H$ & $-7.3914-10.2263i$ & $-7.3914-10.2263i$ & $-7.3918-10.2263i$ \\
$\widetilde E$ & $-1149.1556-67.9952i$ & $-1345.1943-67.9952i$ & $-1345.1993-67.9952i$ \\
\bottomrule
\end{tabular}
\end{table}

The first moments also change the local current, as Table~\ref{tab:local-currents} shows. For example, the integrated CC radiation square rises from $2.528$ to $2.994$ when the analytic model is replaced by the GK-based input, an increase of $18.4\%$. Since this part contains no nonlocal GPD convolution, that increase is due entirely to the local-current input. It must be distinguished from sensitivity to the shape of a GPD at fixed moments.

\begin{table}[tbp]
\centering
\caption{Local transition form factors from the moments of the two inputs. The GK-based $G_P$ includes both the PCAC pole and regular $\widetilde E$ moment. These dimensionless functions are also used in the radiation current.}
\label{tab:local-currents}
\small
\begin{tabular}{rlrrrr}
\toprule
$t\ [\mathrm{GeV}^2]$ & Input & $F_1^{ud}$ & $F_2^{ud}$ & $G_A^{ud}$ & $G_P^{ud}$\\
\midrule
-0.25 & Analytic model & 0.54698 & 2.02712 & 0.83179 & 10.88625 \\
-0.25 & GK-based & 0.59332 & 1.79201 & 0.97250 & 16.44714 \\
-1.00 & Analytic model & 0.17239 & 0.63890 & 0.33654 & 1.16426 \\
-1.00 & GK-based & 0.19767 & 0.36997 & 0.51309 & 2.50484 \\
\bottomrule
\end{tabular}
\end{table}

The experimental constraints on the axial current must be distinguished from the internal first-moment checks. In this selection $-t<0.1Q^2\leq0.8\,\mathrm{GeV}^2$, whereas the hard weak-current virtuality satisfies $Q^2\geq2\,\mathrm{GeV}^2$. The form factors in the radiation current are evaluated at the recoil transfer $t$, not at $-Q^2$. Table~\ref{tab:axial-transfer} samples their variation within that allowed transfer range; its rows are not event-weighted averages. The two inputs agree approximately at zero transfer but develop appreciably different slopes. At $t=-0.25\,\mathrm{GeV}^2$, for example, the GK-based $G_A$ and $G_P$ are respectively $17\%$ and $51\%$ larger. Such a change affects both the radiation amplitude and the hadronic tensor.

\begin{table}[tbp]
\centering
\caption{Axial and induced-pseudoscalar transition form factors within the selected transfer interval. All entries are dimensionless and are calculated from the same moments used in the photon amplitudes. They compare the declared inputs and do not represent experimental confidence intervals.}
\label{tab:axial-transfer}
\small
\begin{tabular}{rlrr}
\toprule
$t\ [\mathrm{GeV}^2]$ & Input & $G_A^{ud}$ & $G_P^{ud}$\\
\midrule
$-0.10$ & Analytic & 1.06063 & 31.30832\\
        & GK-based & 1.13476 & 38.83588\\
$-0.25$ & Analytic & 0.83179 & 10.88625\\
        & GK-based & 0.97250 & 16.44714\\
$-0.50$ & Analytic & 0.58668 & 3.98313\\
        & GK-based & 0.76972 & 7.32609\\
$-0.80$ & Analytic & 0.41277 & 1.77648\\
        & GK-based & 0.59856 & 3.67718\\
\bottomrule
\end{tabular}
\end{table}

A useful low-transfer check is the axial radius, defined in our sign convention by
\begin{equation}
 r_A^2=\frac{6}{G_A^{ud}(0)}
 \left.\frac{\dd G_A^{ud}(t)}{\dd t}\right|_{t=0}.
 \label{eq:axial-radius-check}
\end{equation}
With $\hbar c=0.197327\,\mathrm{GeV\,fm}$ for the unit conversion, the analytic and GK-based inputs give $r_A^2=0.440$ and $0.265\,\mathrm{fm}^2$, respectively, or $r_A=0.664$ and $0.515$ fm. These can be compared with $r_A^2=0.46\pm0.22\,\mathrm{fm}^2$ from a model-independent neutrino--deuteron analysis summarized in Ref.~\cite{HillAxial2018}, and $r_A=0.73\pm0.17$ fm from antineutrino--hydrogen scattering~\cite{MINERvAAxial2023}. The analytic radius agrees with both determinations within their quoted one-standard-deviation errors. The GK-based radius lies below the hydrogen central value by about $1.3$ standard deviations; its squared radius lies below the deuterium central value by about $0.9$ standard deviations. These are comparisons of individual reported quantities, not goodness-of-fit tests of the full form factor. Their zero-transfer normalizations, $1.270$ and $1.267$, are approximate benchmark inputs and are not precision fits to beta decay; even their small normalization difference should not be treated as a measured uncertainty.

For the pseudoscalar convention of Eq.~\eqref{eq:local-axial-form-factors}, the coupling customarily quoted for ordinary muon capture is
\begin{equation}
 \bar g_P=\frac{m_\mu}{2M}G_P^{ud}(t_\mu),
 \qquad t_\mu\simeq-0.88m_\mu^2.
 \label{eq:muon-capture-check}
\end{equation}
Our analytic and GK-based inputs give $\bar g_P=8.44$ and $8.86$. These lie within the uncertainty of the muon-capture extraction $8.23\pm0.83$ quoted in Ref.~\cite{HillAxial2018}. This is a check near $t=-0.0098\,\mathrm{GeV}^2$, not a determination of $G_P$ throughout the exclusive selection. In particular, a pion pole plus a regular contribution is a model for the spacelike dependence, and its residue and regular part are not fixed by this one coupling.

The radius and muon-capture comparisons check particular properties of the form factors. They do not establish agreement with all measured differential cross sections over the selected $t$ interval. Such a conclusion would require fitting the data and accounting for the experimental errors and their correlations, which has not been done here. To compare GPD shapes without also changing the local current, Section~\ref{sec:prediction-tests} sets the first moments of both inputs equal. A precision application should use the same experimentally constrained axial and pseudoscalar form factors in the GPD moments and the radiation current, and propagate their uncertainties together.

 The implementation, its parameter choices and the local normalization checks are described in Appendix~\ref{app:validation}.
 
To turn a cross section into an expected count, we multiply by the number of target protons and fold it with the incident flux. For any one sample,
\begin{equation}
 N_{\rm ref}=N_{\rm POT}N_p\int\dd E_\nu\,
 \varphi(E_\nu)\,\sigma_{\rm selected}(E_\nu).
 \label{eq:main-count}
\end{equation}
Here $N_{\rm POT}$ denotes the integrated accelerator exposure in protons on target (POT): the total number of beam protons delivered to the neutrino-production target. An exposure of $10^{21}$ POT is an accumulated proton count; a delivery rate of $10^{21}\,\mathrm{POT}\,\mathrm{yr}^{-1}$ specifies that count per year. The quantity $N_p$ instead counts the free protons available for neutrino scattering in the detector, and $\varphi$ is the neutrino flux per accelerator proton and unit area. The production target and the detector scattering target therefore enter the normalization through different quantities. The cross section $\sigma_{\rm selected}$ is integrated over the stated kinematic cuts. We set the detector efficiency to one, so $N_{\rm ref}$ is the expected number of interactions in an ideal free-proton sample, before any event is lost or misidentified.

We use the public November 2017 G4LBNF near-site spectrum for reverse horn current, which selects an antineutrino-enriched beam~\cite{DUNEFlux2017}. A neutrino component remains in that beam. It contributes to neutral-current photon production on protons, whereas its charge-changing photon reaction would require an initial neutron. It must not be counted as the same charged-current hydrogen reaction. The flux is a historical reference rather than a claim about the latest beam design. Appendix~\ref{app:luminosity} documents the published sources, flux units, target normalization and conversion to effective luminosity.

The main comparison uses the enlarged window
\begin{align}
 3<E_\nu<20\,\mathrm{GeV},\qquad&2<Q^2<8\,\mathrm{GeV}^2,
 &0.08<x_B<0.60,\nonumber\\
 W>2\,\mathrm{GeV},\qquad&0.1<y<0.8,
 &|t|<\min(0.1Q^2,1\,\mathrm{GeV}^2).
 \label{eq:extended-window}
\end{align}
The photon energy and muon-isolation requirements described above are also imposed. At $N_{\rm POT}=10^{21}$ and $N_p=10^{30}$, the photon expectations are
\begin{equation}
 \begin{aligned}
 (N_{\rm CC,\gamma},N_{\rm NC,\gamma})_{\rm analytic}&\simeq(3.1,2.5),\\
 (N_{\rm CC,\gamma},N_{\rm NC,\gamma})_{\rm GK\text{-}based}&\simeq(2.6,4.7).
 \end{aligned}
 \label{eq:extended-counts}
\end{equation}
The analytic NC value contains about $0.828$ antineutrino interactions and $1.70$ neutrino interactions, summed over the active source flavors. The CC value uses the antimuon-neutrino flux. These counts refer to the same free-proton target and exposure, which is essential for a meaningful comparison.

These expectations are normalized to an ideal free-proton population. The selected sample is small even before photon and neutron reconstruction or carbon subtraction. Section~\ref{sec:reconstruction} translates the reference population into hydrogen mass and gives a published target-mass scenario.

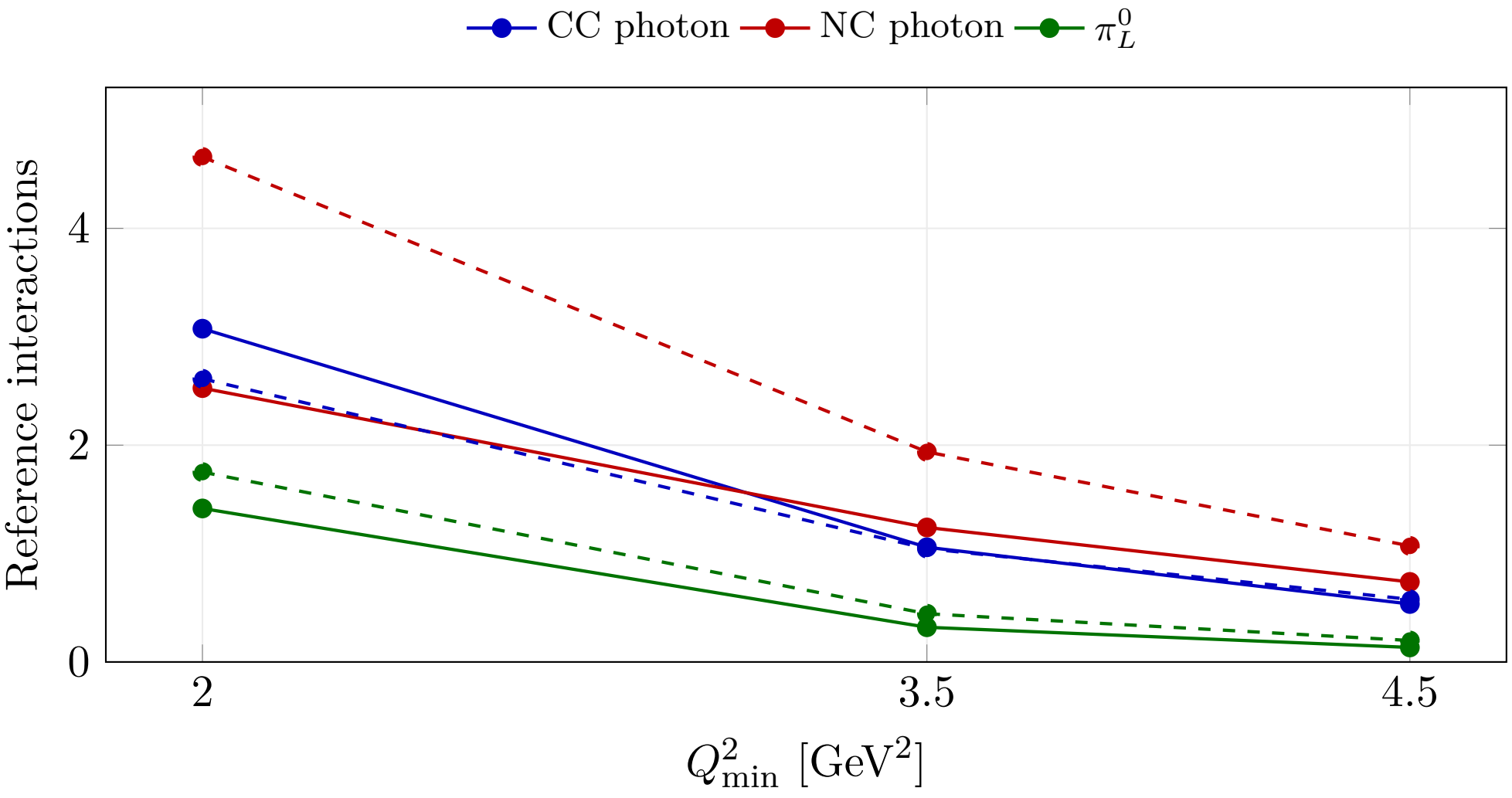
\begin{figure}[tbp]
\centering
\begin{tikzpicture}\begin{axis}[width=.87\linewidth,height=6.5cm,xlabel={$Q^2_{\min}\ [\mathrm{GeV}^2]$},ylabel={Reference interactions},xmin=1.8,xmax=4.7,ymin=0,ymax=5.3,xtick={2,3.5,4.5},grid=major,grid style={gray!15},legend style={font=\footnotesize,draw=none,at={(.5,1.04)},anchor=south},legend columns=3]
\addplot[blue!75!black,solid,mark=*,thick] coordinates {(2,3.074390415) (3.5,1.058312971) (4.5,0.5348104344)};
\addlegendentry{CC photon}
\addplot[red!75!black,solid,mark=*,thick] coordinates {(2,2.526202167) (3.5,1.240860686) (4.5,0.7384815884)};
\addlegendentry{NC photon}
\addplot[green!45!black,solid,mark=*,thick] coordinates {(2,1.416155233) (3.5,0.320197686) (4.5,0.134061938)};
\addlegendentry{$\pi^0_L$}
\addplot[blue!75!black,dashed,forget plot,mark=*,thick] coordinates {(2,2.612224165) (3.5,1.045810278) (4.5,0.577669913)};
\addplot[red!75!black,dashed,forget plot,mark=*,thick] coordinates {(2,4.658577729) (3.5,1.937725689) (4.5,1.070740899)};
\addplot[green!45!black,dashed,forget plot,mark=*,thick] coordinates {(2,1.751503942) (3.5,0.445134065) (4.5,0.1981390838)};
\end{axis}\end{tikzpicture}
\caption{Cumulative hard-scale selections for the analytic model (solid) and GK-based input (dashed). Counts use $10^{21}$ POT, $10^{30}$ free protons, the historical RHC spectrum restricted to $3$--$20$ GeV and unit response. The upper virtuality is $8\,\mathrm{GeV}^2$; NC photons include both beam signs and all active source flavors. Pions use the longitudinal approximation and $\mu_R^2=Q^2$. Channels are shown separately and are not summed.}
\label{fig:extended-counts}
\end{figure}

Increasing the lower virtuality cut to $3.5\,\mathrm{GeV}^2$, with the upper limit fixed at $8\,\mathrm{GeV}^2$, gives CC photon counts of $1.058$ and $1.046$ for the analytic and GK-based inputs, respectively; the corresponding NC photon counts are $1.241$ and $1.938$. At $Q^2_{\min}=4.5\,\mathrm{GeV}^2$, the CC counts become $0.535$ and $0.578$, while the NC counts become $0.738$ and $1.071$. These are distinct final-state samples and are not combined into one photon expectation. A higher hard scale may improve the approximation, but reduces each sample. Figure~\ref{fig:extended-counts} also gives the longitudinal-pion selection for both inputs. Numerical quadrature checks are collected in Appendix~\ref{app:validation}.

\section{Hard exclusive light-meson production at DUNE}
\label{sec:neutral-pion}
The meson calculation addresses the same experimental question as the photon calculation: whether the higher-energy part of the DUNE near-detector beam provides a sample with a hard weak-current virtuality, small nucleon recoil and a fully identified exclusive final state. On a free proton, the charged-current pion reactions are
\begin{equation}
 \nu_\mu p\to\mu^-p\pi^+,\qquad
 \bar\nu_\mu p\to\mu^+p\pi^-,\qquad
 \bar\nu_\mu p\to\mu^+n\pi^0.
\end{equation}
Their different recoil nucleons determine which nucleon matrix elements are needed. Charged-pion production leaves a proton in the final state and admits both quark and gluon GPDs, with interference between their amplitudes. Neutral-pion production changes the proton into a neutron and selects a quark flavor transition; a flavor-singlet gluon operator cannot generate that transition in the isospin limit~\cite{PireMeson2017,ChenPion2024}. We choose the latter channel for the numerical comparison because it uses the same transition GPDs as the charged-current photon amplitude. Calculating the charged-pion rates would additionally require gluon GPDs and their interference with the quark contribution; those rates cannot be obtained by rescaling the neutral-pion result.

For a produced meson with momentum $p_M$, the hadronic invariant is 
\begin{equation}
 W^2=(p'+p_M)^2=(p+q)^2.
 \label{eq:meson-hadronic-invariant}
\end{equation}
The energy relation in Eq.~\eqref{eq:budget} therefore applies to meson production as well. With the same lower $Q^2$ and $W$ cuts and the same upper $y$ cut, the necessary beam-energy bound is again approximately $3.41$ GeV. A pion observed in an event near the beam maximum is not by itself evidence for a hard exclusive mechanism. The selected sample must also satisfy the virtuality, invariant-mass and recoil conditions. Resonance production at lower hadronic masses and pion production on a nucleus require separate descriptions; they are not included in the free-proton GPD rate calculated here.

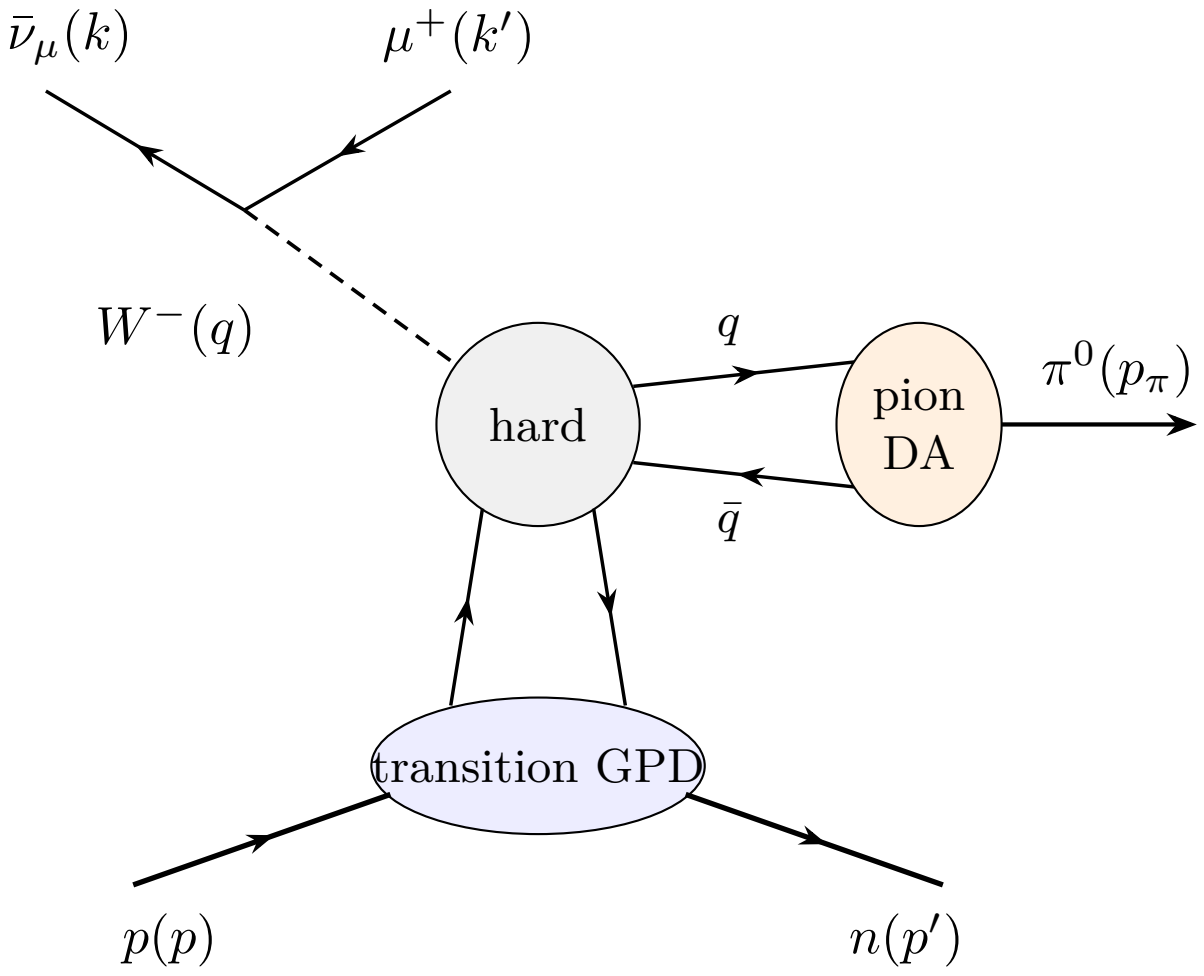
\begin{figure}[tbp]
\centering
\begin{tikzpicture}[x=1.05cm,y=1.05cm,font=\small]
 \coordinate (V) at (-1.85,2.65);
 \draw[cc fermion] (V) -- (-3.10,3.40);
 \draw[cc fermion] (-.55,3.40) -- (V);
 \node[above] at (-2.95,3.44) {$\bar\nu_\mu(k)$};
 \node[above] at (-.50,3.44) {$\mu^+(k')$};
 \draw[cc weak] (V) -- (-.48,1.65);
 \node[anchor=east] at (-1.65,1.90) {$W^-(q)$};
 \draw[fill=gray!12] (0,1.3) circle (.64);
 \node[align=center,font=\footnotesize] at (0,1.3) {hard};
 \draw[cc fermion] (-.55,-.47) -- (-.35,.77);
 \draw[cc fermion] (.35,.77) -- (.55,-.47);
 \draw[fill=blue!7] (0,-.85) ellipse (1.05 and .43);
 \node[font=\footnotesize] at (0,-.85) {transition GPD};
 \draw[cc nucleon] (-2.55,-1.60) -- (-.93,-1.03);
 \draw[cc nucleon] (.93,-1.03) -- (2.55,-1.60);
 \node[below] at (-2.32,-1.65) {$p(p)$};
 \node[below] at (2.32,-1.65) {$n(p')$};
 \draw[cc fermion] (.60,1.54) -- (2.05,1.70);
 \draw[cc fermion] (2.05,.90) -- (.60,1.06);
 \node[above,font=\footnotesize] at (1.20,1.67) {$q$};
 \node[below,font=\footnotesize] at (1.20,.94) {$\bar q$};
 \draw[fill=orange!12] (2.40,1.3) ellipse (.52 and .64);
 \node[align=center,font=\footnotesize] at (2.40,1.30) {pion\\DA};
 \draw[-{Stealth[length=2mm]},line width=.8pt] (2.92,1.30) -- (4.15,1.30);
 \node[above] at (3.65,1.34) {$\pi^0(p_\pi)$};
\end{tikzpicture}
\caption{Factorized description of $\bar\nu_\mu p\to\mu^+n\pi^0$. The lower blue region is the same proton-to-neutron quark correlation used in charged-current photon production. The orange region is an additional input, the pion distribution amplitude (DA), which converts the produced quark--antiquark pair into a pion. The gray region stands for the sum of short-distance quark and hard-gluon diagrams, not a single elementary vertex. A gluon GPD of the nucleon is absent in this isospin-changing channel; hard-gluon exchange inside the subprocess is still required.}
\label{fig:pion-factorization}
\end{figure}

The neutral-pion channel offers a second charge-changing reaction on the same initial proton. The weak interaction produces a quark--antiquark pair that forms a pion, rather than a real photon. In addition to the nucleon GPD, its amplitude therefore needs the pion distribution amplitude: a function describing how the pion's longitudinal momentum is shared by its valence quark and antiquark. The separation into a nucleon GPD, a hard coefficient and a meson DA is the longitudinal leading-power factorization structure~\cite{CollinsFrankfurtStrikman}. Figure~\ref{fig:pion-factorization} separates these two hadronic inputs.

For the longitudinal reference we use $f_\pi=0.131$ GeV, the running coupling defined in Eq.~\eqref{eq:pion-scale-diagnostic} at $\mu_R^2=Q^2$, and the normalized asymptotic pion distribution amplitude:
\begin{equation}
 \phi_\pi(z)=6z(1-z),\qquad
 \int_0^1\dd z\,\phi_\pi(z)=1.
 \label{eq:main-pion-DA}
\end{equation}
The variable $z$ is the pion momentum fraction carried by one member of the pair. The asymptotic form is the large-scale limit of the meson-DA evolution equation~\cite{LepageBrodsky}; using it at a finite scale is an input choice. The longitudinal production amplitude is taken from the established leading-power calculation~\cite{PireMeson2017,ChenPion2024,KopeliovichMeson}. The convolutions and the cross section are specified below. The numerical results below concern neutral-pion production; the charged-pion channels listed above are not included in the predicted interaction counts.

For a generic chiral-even GPD $X$, the neutral-meson flavor numerator in Ref.~\cite{PireMeson2017} is proportional to its isovector symmetric combination. Changing the variable in the term evaluated at $-x$ gives
\begin{equation}
 \begin{aligned}
 &\int_{-1}^{1}\dd x\,
 \frac{X^{ud}(x)+X^{ud}(-x)}{x-\xi+i0}\\
 &\qquad=\int_{-1}^{1}\dd x\,X^{ud}(x)
 \left[\frac{1}{x-\xi+i0}-\frac{1}{x+\xi-i0}\right]
 =I_-[X^{ud}].
 \end{aligned}
 \label{eq:neutral-pion-kernel-derivation}
\end{equation}
With the meson flavor normalization, the convolution is therefore
\begin{equation}
 \begin{aligned}
 \mathcal X_\pi&=\sqrt2 f_\pi I_\pi I_-[X^{ud}],
 \qquad X=H,E,\widetilde H,\widetilde E,\\
 I_\pi&=\int_0^1\dd z\,\frac{\phi_\pi(z)}{1-z}=3,\\
 C_q&=\frac{2\pi C_F\alpha_s V_{ud}}3,
 \qquad C_F=\frac43.
 \end{aligned}
 \label{eq:pion-convolution}
\end{equation}
The vector and axial contributions multiply different nucleon spinor structures, as in Eq.~\eqref{eq:main-gpd-decomposition}. Their common neutral-meson pole operator follows from the weak longitudinal amplitude in Eqs.~(13)--(14) and (34) of Ref.~\cite{PireMeson2017}; it is not inferred from electromagnetic pseudoscalar production. The pion pole is the one already normalized by $G_P$ in the photon input. It is included inside $\mathcal{\widetilde E}_\pi$, rather than added again as an independent exchange amplitude.

The longitudinal benchmark uses massless charged-lepton and meson hard kinematics, with
\begin{equation}
 \xi=\frac{x_B}{2-x_B}.
 \label{eq:pion-skewness}
\end{equation}
In the symmetric nucleon frame its transfer support is
\begin{equation}
 t\leq t_{\rm LT}=-\frac{4M^2\xi^2}{1-\xi^2}.
 \label{eq:pion-transfer-support}
\end{equation}
The unpolarized spin sum gives
\begin{equation}
 \begin{aligned}
 \sigma_L^\pi=\frac{|C_q|^2}{Q^2}\bigg[&
 (1-\xi^2)(|\mathcal H_\pi|^2+|\mathcal{\widetilde H}_\pi|^2)\\
 &-\left(\xi^2+\frac{t}{4M^2}\right)|\mathcal E_\pi|^2
 -\frac{\xi^2t}{4M^2}|\mathcal{\widetilde E}_\pi|^2\\
 &-2\xi^2\operatorname{Re}
 (\mathcal H_\pi\mathcal E_\pi^*
 +\mathcal{\widetilde H}_\pi\mathcal{\widetilde E}_\pi^*)\bigg].
 \end{aligned}
 \label{eq:pion-spin-sum}
\end{equation}
Here $\sigma_L^\pi$ denotes the longitudinal amplitude product in the published convention, not an independently flux-normalized $WN$ cross section. Retaining the nucleon factor in the lepton flux, the azimuth-integrated differential rate is
\begin{equation}
 {\dd^3\sigma_\pi\over\dd x_B\,\dd Q^2\,\dd t}
 ={G_F^2 x_B(1-y)\over128\pi^3Q^2\sqrt{1+4M^2x_B^2/Q^2}}
 \sigma_L^\pi.
 \label{eq:pion-differential}
\end{equation}
The pion benchmark is consequently a longitudinal leading-power calculation, with its own mass and transfer prescription, alongside the finite-muon-mass photon calculation. It does not claim the finite-mass or transverse amplitudes absent from this factorization formula.

The cuts in Eq.~\eqref{eq:extended-window} and $E_\pi>0.5$ GeV define the pion reference region. There is no photon--muon isolation requirement on a pion. The pion formula retains only the longitudinal leading-power amplitude, while the photon calculation uses finite-muon-mass kinematics and exact recoil support. A common set of cuts therefore does not imply equal accuracy of the two approximations.

With the same flux and target normalization as the photon samples, we find
\begin{equation}
\begin{aligned}
 N_{\pi^0,L}^{\rm analytic}&\simeq1.416, & N_{\pi^0,L}^{\rm GK\text{-}based}&\simeq1.752,\\
 N_{\pi^0,L}^{\rm analytic}(Q^2_{\min}=3.5)&\simeq0.320, & N_{\pi^0,L}^{\rm GK\text{-}based}(Q^2_{\min}=3.5)&\simeq0.445,\\
 N_{\pi^0,L}^{\rm analytic}(Q^2_{\min}=4.5)&\simeq0.134, & N_{\pi^0,L}^{\rm GK\text{-}based}(Q^2_{\min}=4.5)&\simeq0.198.
\end{aligned}
\label{eq:pion-counts}
\end{equation}
The upper virtuality is $8\,\mathrm{GeV}^2$ in each case. We keep the longitudinal pion count separate from the photon counts. It is a reference for the longitudinal hard mechanism, rather than a prediction for the full unseparated pion sample. The cut dependence quantifies where this limitation matters: $77.4\%$ of the analytic longitudinal yield and $74.6\%$ of the GK-based yield lie below $Q^2=3.5\,\mathrm{GeV}^2$. Thus most of the count comes from the region in which a transverse contribution deserves particular scrutiny.

There is a weak-process calculation of this effect~\cite{KopeliovichTwist3}. Its transversity-GPD and twist-three pion-DA model gives corrections of a few percent for the charge-changing neutral-pion channel in its displayed kinematics, $Q^2=4\,\mathrm{GeV}^2$, $y=0.5$ and transverse recoil $0.2$ GeV, away from large $x_B$. This result is more relevant than transferring the transverse dominance of some electroproduction channels to a weak reaction. The calculation also requires a transverse-momentum prescription to regularize endpoint-sensitive convolutions. Its numerical correction is therefore conditional on additional hadronic and regularization inputs. It is not a calculated correction to our $Q^2=2$--$8\,\mathrm{GeV}^2$ DUNE flux fold.

For full azimuthal acceptance, the longitudinal--transverse interference integrates to zero. The omitted diagonal transverse contribution can then be expressed without assigning it an uncalculated size:
\begin{equation}
 \begin{aligned}
 R_{T/L}^{\rm sel}&\equiv\frac{N_{\pi,T}^{\rm sel}}{N_{\pi,L}^{\rm sel}},\\
 N_{\pi,L+T}^{\rm sel}&=N_{\pi,L}^{\rm sel}
 \left(1+R_{T/L}^{\rm sel}\right).
 \end{aligned}
 \label{eq:pion-transverse-diagnostic}
\end{equation}
Both counts in the ratio include the appropriate weak leptonic helicity weights, flux and the same pion selection; $N_{\pi,T}^{\rm sel}$ sums the two transverse helicities. This defines a yield ratio, rather than an unweighted virtual-boson cross-section ratio. As an explicit sensitivity example, an assumed $R_{T/L}^{\rm sel}=0.1$ would change the reference analytic and GK-based pion counts from $(1.416,1.752)$ to $(1.558,1.927)$, while $R_{T/L}^{\rm sel}=1$ would give $(2.832,3.503)$. These are algebraic scenarios, not predictions or an uncertainty interval. The few-percent result at the published point cannot exclude a larger flux-weighted correction near our lower cut. Quantifying that correction requires the transversity GPDs, twist-three pion distributions and a specified treatment of the endpoint region, none of which is determined by our four chiral-even GPDs. Nonuniform azimuthal detector acceptance would also restore longitudinal--transverse interference in a selected sample. Consequently the pion row is retained as a longitudinal benchmark and is not used to claim a measurement of the full pion cross section.

The connection to the pion pole provides a more specific test than a comparison of total rates. The induced-pseudoscalar form factor $G_P$ fixes the first moment of the pion-pole term in $\widetilde E$. Its dependence on the quark momentum fraction also contains a pion distribution amplitude. Thus pion production uses a pion DA both in the produced pion and in this contribution to the nucleon GPD, while photon production uses it through the GPD alone. The two calculated reactions have a correlated response when this common model input is changed. A regular $\widetilde E$ contribution or another off-pole prescription can change that response.

This contribution is numerically important in the analytic model. At $E_\nu=10$ GeV, $x_B=0.35$, $Q^2=4\,\mathrm{GeV}^2$ and $t=-0.25\,\mathrm{GeV}^2$, the azimuth-integrated pion differential cross section is $2.16\times10^{-42}\,\mathrm{cm}^2\mathrm{GeV}^{-4}$. Removing the pion-pole term reduces it to about half of its original value. The change includes interference, so it is not a separately measurable positive ``pole fraction.''

For the shape test we replace the asymptotic DA by
\begin{equation}
 \begin{aligned}
 \phi_\pi(z)&=6z(1-z)\left[1+a_2C_2^{3/2}(2z-1)\right],\\
 C_2^{3/2}(u)&=\frac32(5u^2-1).
 \end{aligned}
 \label{eq:pion-da-shape-variation}
\end{equation}
This preserves the normalization for any $a_2$. The lower comparison, $a_2=0.10$ at $\mu=2$ GeV, is close to the local-operator lattice result $a_2=0.116^{+0.019}_{-0.020}$~\cite{PionLattice2019}. We discuss it first. Other lattice reconstructions give broader pion DAs~\cite{PionLattice2022}, so this choice is not asserted to be a universal lattice consensus. The value $a_2=0.22$ used in Refs.~\cite{ChenPion2024,GK2013} is retained as a larger comparison. Neither row is an uncertainty bound. If only the produced-pion DA changes, amplitudes acquire $1+a_2$ and rates acquire $(1+a_2)^2$; the correlated test also changes the normalized pole residue inside the GPD.

A correlated DA change is more informative because the same pion DA also appears in the normalized pion-pole residue. Keeping $G_P$ fixed while replacing that residue's asymptotic profile by the normalized $a_2$ profile multiplies its pole convolution by $1+a_2$, without changing its first moment. The external pion inverse moment supplies another factor $1+a_2$. Thus, if $\mathcal A_{\rm nonpole}$ and $\mathcal A_{\rm pole}$ denote the baseline pion amplitudes, the correlated variation gives
\begin{equation}
 \begin{aligned}
 \mathcal A_\pi(a_2)&=(1+a_2)
 [\mathcal A_{\rm nonpole}+(1+a_2)\mathcal A_{\rm pole}],\\
 \mathcal A_\gamma(a_2)&=\mathcal A_{\gamma,\rm nonpole}
 +(1+a_2)\mathcal A_{\gamma,\rm pole}.
 \end{aligned}
 \label{eq:correlated-pion-DA}
\end{equation}
The local photon-radiation current remains unchanged in this DA test because its form-factor moments are fixed. In the integrated selection, $a_2=0.10$ changes the CC photon count from $3.074$ to $3.534$, approximately $15\%$, and changes the longitudinal pion count from $1.416$ to $1.966$. Both NC photon signs change very little for this particular normalized pole-shape variation. The larger $a_2=0.22$ response is listed separately below. This conditional correlation does not fix an independent regular contribution or establish pion-pole dominance throughout the spacelike interval.

A longitudinal neutral vector meson provides a further comparison on the same free-proton target,
\begin{equation}
 \bar\nu_\mu p\to\mu^+n\rho_L^0,
 \qquad \rho^0\to\pi^+\pi^-.
\end{equation}
At leading order and leading twist, neglecting meson masses, its production amplitude has the same nucleon-GPD dependence as the neutral-pion amplitude, up to an overall phase and the meson decay constant and distribution amplitude~\cite{PireMeson2017}. Define the inverse moment of the produced meson's normalized distribution amplitude by
\begin{equation}
 I_M(\mu)=\int_0^1\dd z\,\frac{\phi_M(z;\mu)}{1-z},
 \qquad M=\pi,\rho.
 \label{eq:light-meson-inverse-moment}
\end{equation}
For the same nucleon GPDs, scale and massless kinematics, the corresponding differential rates obey
\begin{equation}
 \frac{\dd^3\sigma(\bar\nu_\mu p\to\mu^+n\rho_L^0)/
       (\dd x_B\,\dd Q^2\,\dd t)}
      {\dd^3\sigma(\bar\nu_\mu p\to\mu^+n\pi^0)/
       (\dd x_B\,\dd Q^2\,\dd t)}
 =\left|\frac{f_\rho I_\rho}{f_\pi I_\pi}\right|^2.
 \label{eq:rho-pion-comparison}
\end{equation}
For equal asymptotic DA shapes, both inverse moments are three. With $f_\rho=0.216$ GeV and $f_\pi=0.131$ GeV in the convention of Ref.~\cite{PireMeson2017}, the ratio is approximately $2.72$. This proportionality is the established weak longitudinal relation in Sections~IV.2--IV.3 of Ref.~\cite{PireMeson2017}. It relies on the same nucleon input and matched meson-DA conventions. Its application at DUNE would test whether the pion and longitudinal-vector samples follow that common description as the minimum virtuality is increased.

The relation does not supply an additional independent flavor combination when the two produced-meson DA shapes are fixed and equal. It instead tests the production mechanism and the meson inputs. Experimentally, the vector channel requires a pion-pair invariant-mass and angular analysis to separate the longitudinal $\rho^0$ contribution from transverse production and the nonresonant pair continuum. At DUNE energies, the vector-meson mass, decay kinematics and acceptance must also be retained before converting Eq.~\eqref{eq:rho-pion-comparison} into a selected event count. We therefore use the calculated neutral-pion rates for the joint numerical study, while the vector-meson relation specifies a further measurable comparison rather than a fourth rate prediction.

\section{Integrated rates and dependence on the hadronic input}
\label{sec:prediction-tests}
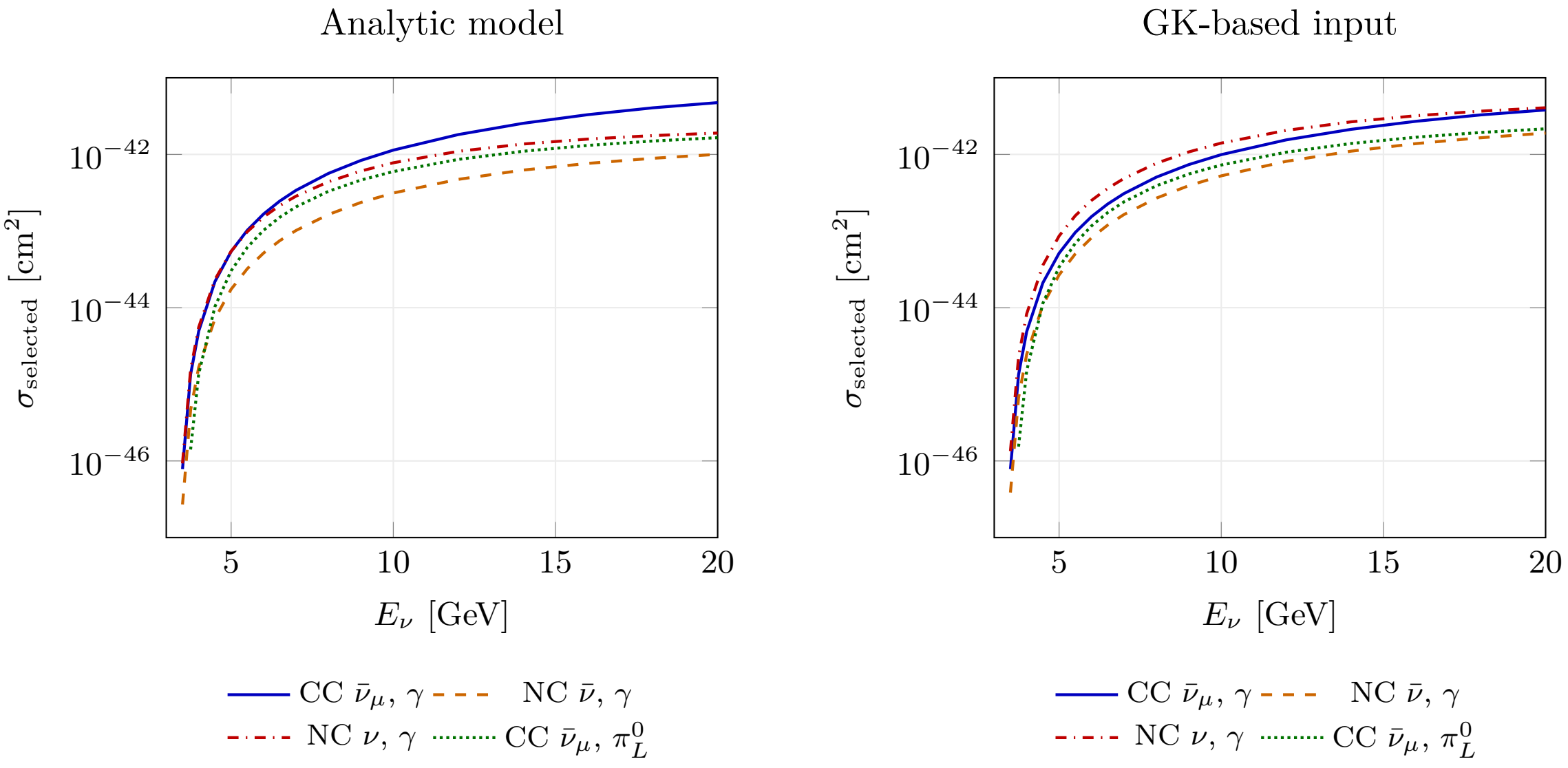
\begin{figure}[tbp]
\centering
\begin{minipage}[t]{.49\linewidth}\centering
\begin{tikzpicture}
\begin{semilogyaxis}[width=.90\linewidth,height=6.0cm,scale only axis=false,
title={Analytic model},title style={font=\small},label style={font=\footnotesize},tick label style={font=\footnotesize},
grid=major,grid style={gray!15},xlabel={$E_\nu\ [\mathrm{GeV}]$},ylabel={$\sigma_{\rm selected}\ [\mathrm{cm}^2]$},
legend style={font=\scriptsize,draw=none,at={(.5,-.28)},anchor=north},legend columns=2,xmin=3,xmax=20,ymin=1e-47,ymax=1e-41]
\addplot[blue!75!black,solid,thick,no marks] coordinates {(3.5,7.818486763e-47) (3.75,1.346815984e-45) (4,4.943463081e-45) (4.5,2.188273645e-44) (5,5.411833419e-44) (5.5,1.025304791e-43) (6,1.668726847e-43) (6.5,2.463291428e-43) (7,3.399154685e-43) (8,5.650624765e-43) (9,8.33792441e-43) (10,1.137154176e-42) (12,1.81388866e-42) (14,2.54520195e-42) (16,3.301098944e-42) (18,4.054502872e-42) (20,4.741745491e-42)};
\addlegendentry{CC $\bar\nu_\mu$, $\gamma$}
\addplot[orange!80!black,dashed,thick,no marks] coordinates {(3.5,2.697678898e-47) (3.75,4.606237205e-46) (4,1.668197195e-45) (4.5,7.197331105e-45) (5,1.740220742e-44) (5.5,3.230339166e-44) (6,5.161024394e-44) (6.5,7.489122574e-44) (7,1.017178607e-43) (8,1.642566694e-43) (9,2.360625163e-43) (10,3.136156983e-43) (12,4.723666671e-43) (14,6.241329614e-43) (16,7.634896804e-43) (18,8.894706589e-43) (20,1.002526902e-42)};
\addlegendentry{NC $\bar\nu$, $\gamma$}
\addplot[red!75!black,dashdotted,thick,no marks] coordinates {(3.5,9.295694726e-47) (3.75,1.560036954e-45) (4,5.561167086e-45) (4.5,2.324808438e-44) (5,5.448737132e-44) (5.5,9.815079314e-44) (6,1.524025149e-43) (6.5,2.152840036e-43) (7,2.851141876e-43) (8,4.397752113e-43) (9,6.06997971e-43) (10,7.775813297e-43) (12,1.096714591e-42) (14,1.366266495e-42) (16,1.584983702e-42) (18,1.760192922e-42) (20,1.899651544e-42)};
\addlegendentry{NC $\nu$, $\gamma$}
\addplot[green!45!black,densely dotted,thick,no marks] coordinates {(3.75,1.410315835e-46) (4,1.368237659e-45) (4.5,1.033425046e-44) (5,3.031408369e-44) (5.5,6.143841679e-44) (6,1.023873261e-43) (6.5,1.514065785e-43) (7,2.067066699e-43) (8,3.300009322e-43) (9,4.624357484e-43) (10,5.975179415e-43) (12,8.597849674e-43) (14,1.098913014e-42) (16,1.310391653e-42) (18,1.494754607e-42) (20,1.653565131e-42)};
\addlegendentry{CC $\bar\nu_\mu$, $\pi^0_L$}
\end{semilogyaxis}\end{tikzpicture}\end{minipage}
\hfill
\begin{minipage}[t]{.49\linewidth}\centering
\begin{tikzpicture}
\begin{semilogyaxis}[width=.90\linewidth,height=6.0cm,scale only axis=false,
title={GK-based input},title style={font=\small},label style={font=\footnotesize},tick label style={font=\footnotesize},
grid=major,grid style={gray!15},xlabel={$E_\nu\ [\mathrm{GeV}]$},ylabel={$\sigma_{\rm selected}\ [\mathrm{cm}^2]$},
legend style={font=\scriptsize,draw=none,at={(.5,-.28)},anchor=north},legend columns=2,xmin=3,xmax=20,ymin=1e-47,ymax=1e-41]
\addplot[blue!75!black,solid,thick,no marks] coordinates {(3.5,7.822877899e-47) (3.75,1.338211382e-45) (4,4.862203955e-45) (4.5,2.112099838e-44) (5,5.138834489e-44) (5.5,9.599376829e-44) (6,1.543562413e-43) (6.5,2.254779909e-43) (7,3.083475253e-43) (8,5.050427806e-43) (9,7.365438585e-43) (10,9.93342844e-43) (12,1.54685895e-42) (14,2.12303517e-42) (16,2.704397147e-42) (18,3.277347097e-42) (20,3.801675186e-42)};
\addlegendentry{CC $\bar\nu_\mu$, $\gamma$}
\addplot[orange!80!black,dashed,thick,no marks] coordinates {(3.5,3.868870297e-47) (3.75,6.682668405e-46) (4,2.45484145e-45) (4.5,1.085409002e-44) (5,2.675932646e-44) (5.5,5.045930734e-44) (6,8.165589502e-44) (6.5,1.197637934e-43) (7,1.641345991e-43) (8,2.68937555e-43) (9,3.910122694e-43) (10,5.252776724e-43) (12,8.114951085e-43) (14,1.101590842e-42) (16,1.38313343e-42) (18,1.650225319e-42) (20,1.899094407e-42)};
\addlegendentry{NC $\bar\nu$, $\gamma$}
\addplot[red!75!black,dashdotted,thick,no marks] coordinates {(3.5,1.344377162e-46) (3.75,2.289199206e-45) (4,8.302697938e-45) (4.5,3.580573001e-44) (5,8.615394162e-44) (5.5,1.587111332e-43) (6,2.512112974e-43) (6.5,3.60820386e-43) (7,4.848339976e-43) (8,7.661149601e-43) (9,1.078237116e-42) (10,1.405965077e-42) (12,2.057042041e-42) (14,2.659966439e-42) (16,3.198010558e-42) (18,3.66742606e-42) (20,4.063475805e-42)};
\addlegendentry{NC $\nu$, $\gamma$}
\addplot[green!45!black,densely dotted,thick,no marks] coordinates {(3.75,1.537664982e-46) (4,1.499168264e-45) (4.5,1.14305564e-44) (5,3.388131742e-44) (5.5,6.938877356e-44) (6,1.168175118e-43) (6.5,1.74433854e-43) (7,2.403448848e-43) (8,3.902843464e-43) (9,5.552514721e-43) (10,7.27028865e-43) (12,1.068419059e-42) (14,1.387643516e-42) (16,1.676388555e-42) (18,1.933148224e-42) (20,2.15739935e-42)};
\addlegendentry{CC $\bar\nu_\mu$, $\pi^0_L$}
\end{semilogyaxis}\end{tikzpicture}\end{minipage}

\caption{Selected free-proton cross sections for the analytic model (left) and GK-based input (right), before flux multiplication. All curves integrate Eq.~\eqref{eq:extended-window} with the reaction-dependent energy and isolation restrictions. CC photons include hadronic emission, radiation and interference; NC photons are separated by beam sign. Photon recoil support and the muon mass are retained. Pions use the longitudinal leading-power prescription and $\mu_R^2=Q^2$. Both inputs have fixed $\mu=2$ GeV. Lines connect computed nodes and carry no theory-uncertainty band.}
\label{fig:selected-cross-sections}
\end{figure}

\begin{figure}[tbp]
\centering
\begin{minipage}[t]{.49\linewidth}\centering
\begin{tikzpicture}
\begin{semilogyaxis}[width=.90\linewidth,height=6.0cm,scale only axis=false,
title={Analytic model},title style={font=\small},label style={font=\footnotesize},tick label style={font=\footnotesize},
grid=major,grid style={gray!15},xlabel={$Q^2\ [\mathrm{GeV}^2]$},ylabel={$\dd^3\sigma/(\dd x_B\,\dd Q^2\,\dd t)$},
legend style={font=\scriptsize,draw=none,at={(.5,-.28)},anchor=north},legend columns=2,xmin=2.5,xmax=5.2,ymin=1e-43,ymax=5e-41,ylabel style={font=\scriptsize}]
\addplot[blue!75!black,solid,thick,no marks] coordinates {(2.6,1.064087962e-41) (2.7,9.90451844e-42) (2.8,9.236157967e-42) (2.9,8.627695359e-42) (3,8.072257593e-42) (3.1,7.563977823e-42) (3.2,7.097818643e-42) (3.3,6.669431198e-42) (3.4,6.275041967e-42) (3.5,5.911361091e-42) (3.6,5.575507624e-42) (3.7,5.264948185e-42) (3.8,4.977446298e-42) (3.9,4.711020306e-42) (4,4.463908229e-42) (4.1,4.234538262e-42) (4.2,4.021503883e-42) (4.3,3.823542768e-42) (4.4,3.639518837e-42) (4.5,3.46840691e-42) (4.6,3.309279546e-42) (4.7,3.161295702e-42) (4.8,3.023690935e-42) (4.9,2.895768904e-42) (5,2.776893972e-42) (5.1,2.666484752e-42)};
\addlegendentry{CC $\bar\nu_\mu$, $\gamma$}
\addplot[orange!80!black,dashed,thick,no marks] coordinates {(2.6,3.574569393e-42) (2.7,3.36599643e-42) (2.8,3.172332574e-42) (2.9,2.992290694e-42) (3,2.824726809e-42) (3.1,2.668620872e-42) (3.2,2.523060546e-42) (3.3,2.387227431e-42) (3.4,2.260385349e-42) (3.5,2.141870316e-42) (3.6,2.031081947e-42) (3.7,1.927476046e-42) (3.8,1.830558209e-42) (3.9,1.739878276e-42) (4,1.655025502e-42) (4.1,1.575624355e-42) (4.2,1.501330821e-42) (4.3,1.431829185e-42) (4.4,1.366829176e-42) (4.5,1.306063468e-42) (4.6,1.249285454e-42) (4.7,1.196267287e-42) (4.8,1.146798129e-42) (4.9,1.100682596e-42) (5,1.057739369e-42) (5.1,1.017799955e-42)};
\addlegendentry{NC $\bar\nu$, $\gamma$}
\addplot[red!75!black,dashdotted,thick,no marks] coordinates {(2.6,6.436272808e-42) (2.7,6.212491307e-42) (2.8,6.002632372e-42) (2.9,5.80550137e-42) (3,5.620035529e-42) (3.1,5.445286406e-42) (3.2,5.280405045e-42) (3.3,5.124629369e-42) (3.4,4.977273415e-42) (3.5,4.837718124e-42) (3.6,4.705403425e-42) (3.7,4.579821404e-42) (3.8,4.460510404e-42) (3.9,4.347049896e-42) (4,4.239056014e-42) (4.1,4.136177665e-42) (4.2,4.038093111e-42) (4.3,3.944506978e-42) (4.4,3.855147613e-42) (4.5,3.769764758e-42) (4.6,3.688127491e-42) (4.7,3.610022395e-42) (4.8,3.535251938e-42) (4.9,3.463633021e-42) (5,3.394995689e-42) (5.1,3.329181972e-42)};
\addlegendentry{NC $\nu$, $\gamma$}
\addplot[green!45!black,densely dotted,thick,no marks] coordinates {(2.6,9.324783539e-42) (2.7,8.302496424e-42) (2.8,7.412253067e-42) (2.9,6.633520238e-42) (3,5.949496266e-42) (3.1,5.346339071e-42) (3.2,4.812572322e-42) (3.3,4.338624588e-42) (3.4,3.916468775e-42) (3.5,3.539337828e-42) (3.6,3.201498975e-42) (3.7,2.898073226e-42) (3.8,2.624890135e-42) (3.9,2.378370242e-42) (4,2.155429359e-42) (4.1,1.953400245e-42) (4.2,1.769968161e-42) (4.3,1.603117608e-42) (4.4,1.451088083e-42) (4.5,1.312337192e-42) (4.6,1.18550974e-42) (4.7,1.069411751e-42) (4.8,9.629885308e-43) (4.9,8.65306084e-43) (5,7.755353206e-43) (5.1,6.929385811e-43)};
\addlegendentry{CC $\bar\nu_\mu$, $\pi^0_L$}
\end{semilogyaxis}\end{tikzpicture}\end{minipage}
\hfill
\begin{minipage}[t]{.49\linewidth}\centering
\begin{tikzpicture}
\begin{semilogyaxis}[width=.90\linewidth,height=6.0cm,scale only axis=false,
title={GK-based input},title style={font=\small},label style={font=\footnotesize},tick label style={font=\footnotesize},
grid=major,grid style={gray!15},xlabel={$Q^2\ [\mathrm{GeV}^2]$},ylabel={$\dd^3\sigma/(\dd x_B\,\dd Q^2\,\dd t)$},
legend style={font=\scriptsize,draw=none,at={(.5,-.28)},anchor=north},legend columns=2,xmin=2.5,xmax=5.2,ymin=1e-43,ymax=5e-41,ylabel style={font=\scriptsize}]
\addplot[blue!75!black,solid,thick,no marks] coordinates {(2.6,1.002694803e-41) (2.7,9.347287655e-42) (2.8,8.732619997e-42) (2.9,8.174868193e-42) (3,7.667219476e-42) (3.1,7.203889914e-42) (3.2,6.779939377e-42) (3.3,6.391124736e-42) (3.4,6.033782435e-42) (3.5,5.704733845e-42) (3.6,5.401208426e-42) (3.7,5.120780948e-42) (3.8,4.861319858e-42) (3.9,4.620944577e-42) (4,4.397989976e-42) (4.1,4.190976685e-42) (4.2,3.998586131e-42) (4.3,3.819639481e-42) (4.4,3.653079772e-42) (4.5,3.497956703e-42) (4.6,3.353413636e-42) (4.7,3.218676429e-42) (4.8,3.093043829e-42) (4.9,2.975879163e-42) (5,2.866603133e-42) (5.1,2.764687547e-42)};
\addlegendentry{CC $\bar\nu_\mu$, $\gamma$}
\addplot[orange!80!black,dashed,thick,no marks] coordinates {(2.6,5.45534062e-42) (2.7,5.122536647e-42) (2.8,4.814800537e-42) (2.9,4.529799762e-42) (3,4.265485092e-42) (3.1,4.020048455e-42) (3.2,3.791888169e-42) (3.3,3.579580075e-42) (3.4,3.381853419e-42) (3.5,3.197570599e-42) (3.6,3.025710049e-42) (3.7,2.86535173e-42) (3.8,2.715664742e-42) (3.9,2.575896733e-42) (4,2.445364777e-42) (4.1,2.323447516e-42) (4.2,2.209578334e-42) (4.3,2.103239438e-42) (4.4,2.003956689e-42) (4.5,1.911295077e-42) (4.6,1.824854748e-42) (4.7,1.744267518e-42) (4.8,1.669193781e-42) (4.9,1.599319784e-42) (5,1.534355203e-42) (5.1,1.474030992e-42)};
\addlegendentry{NC $\bar\nu$, $\gamma$}
\addplot[red!75!black,dashdotted,thick,no marks] coordinates {(2.6,1.007876734e-41) (2.7,9.710732134e-42) (2.8,9.367123457e-42) (2.9,9.045659607e-42) (3,8.744337227e-42) (3.1,8.461389694e-42) (3.2,8.195252838e-42) (3.3,7.944536498e-42) (3.4,7.708000793e-42) (3.5,7.484536195e-42) (3.6,7.273146719e-42) (3.7,7.072935665e-42) (3.8,6.883093475e-42) (3.9,6.702887335e-42) (4,6.531652239e-42) (4.1,6.36878329e-42) (4.2,6.213729019e-42) (4.3,6.06598559e-42) (4.4,5.925091743e-42) (4.5,5.790624369e-42) (4.6,5.662194633e-42) (4.7,5.539444556e-42) (4.8,5.422044006e-42) (4.9,5.30968803e-42) (5,5.202094494e-42) (5.1,5.099001976e-42)};
\addlegendentry{NC $\nu$, $\gamma$}
\addplot[green!45!black,densely dotted,thick,no marks] coordinates {(2.6,1.217125257e-41) (2.7,1.083690366e-41) (2.8,9.674905994e-42) (2.9,8.658458384e-42) (3,7.765630311e-42) (3.1,6.978354282e-42) (3.2,6.281650719e-42) (3.3,5.663026432e-42) (3.4,5.112003986e-42) (3.5,4.619750628e-42) (3.6,4.178783609e-42) (3.7,3.782734584e-42) (3.8,3.426160046e-42) (3.9,3.10438787e-42) (4,2.813392397e-42) (4.1,2.549692187e-42) (4.2,2.31026591e-42) (4.3,2.092482813e-42) (4.4,1.894044991e-42) (4.5,1.712939217e-42) (4.6,1.547396613e-42) (4.7,1.395858732e-42) (4.8,1.256948923e-42) (4.9,1.129448083e-42) (5,1.012274035e-42) (5.1,9.044639425e-43)};
\addlegendentry{CC $\bar\nu_\mu$, $\pi^0_L$}
\end{semilogyaxis}\end{tikzpicture}\end{minipage}

\caption{Azimuth-integrated differential cross sections for the analytic model (left) and GK-based input (right) at $E_\nu=10$ GeV, $x_B=0.35$ and $t=-0.25\,\mathrm{GeV}^2$. CC photons include the accepted photon--muon angles, radiation and interference; NC photons have no muon-isolation restriction. Pions are longitudinal only. The interval satisfies the stated $y,W,t$ cuts. Both inputs use $\mu=2$ GeV and pions use $\mu_R^2=Q^2$. Cross-section units are $\mathrm{cm}^2\mathrm{GeV}^{-4}$. No flux or detector response is applied.}
\label{fig:differential-Q2-cross-sections}
\end{figure}
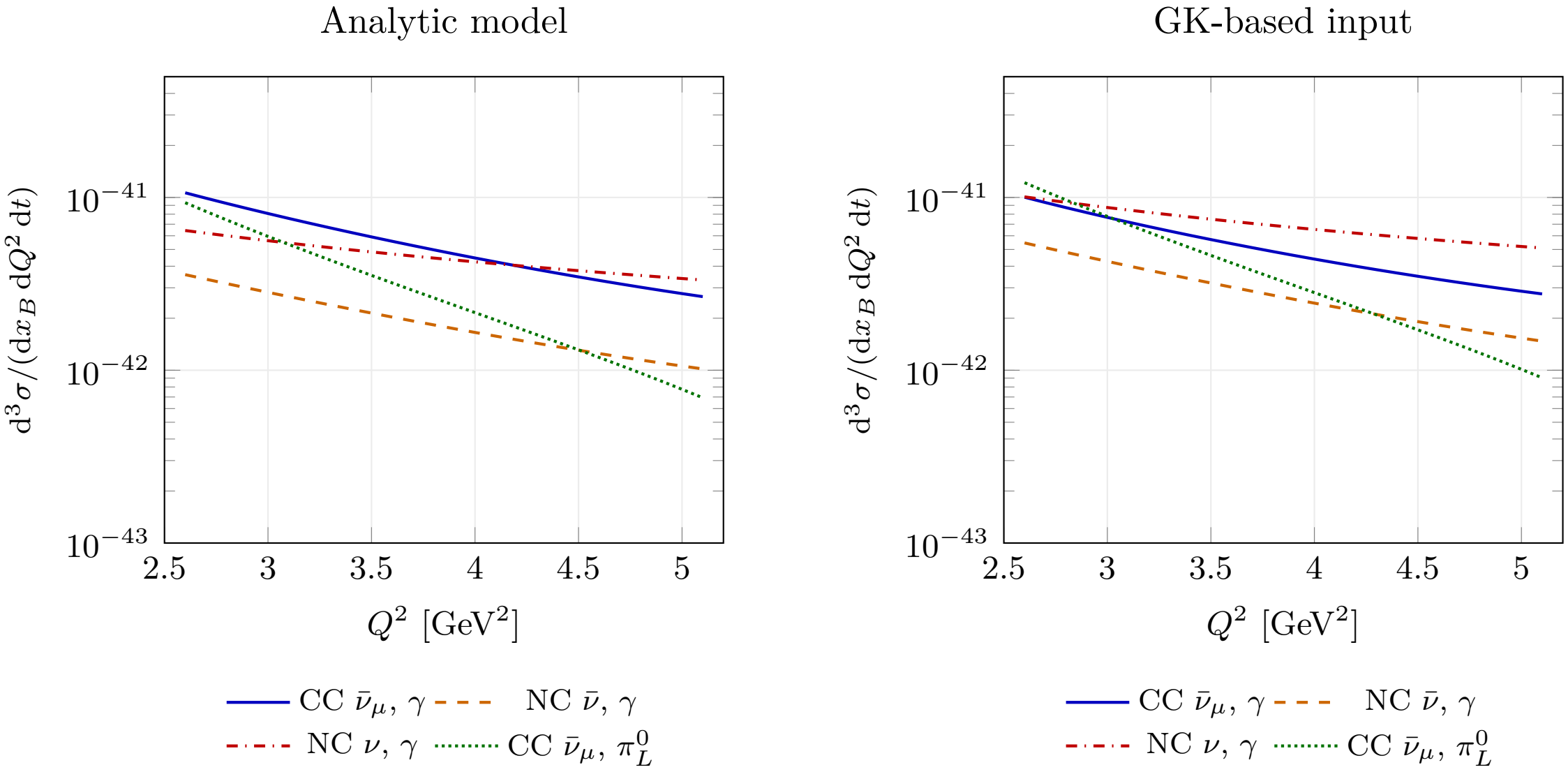

The elementary cross sections and the expected interaction counts answer different questions. Figure~\ref{fig:selected-cross-sections} shows cross sections integrated over the selection at each incident energy, before multiplying by the beam spectrum. Figure~\ref{fig:differential-Q2-cross-sections} instead holds the energy, Bjorken variable and recoil fixed and integrates only the azimuth. Each figure gives separate panels for the analytic model and GK-based input. Their numerical precision must be distinguished from the uncertainty of the input and of the hard-scattering approximation.

For charged-current photons we use the conserved split specified in Eqs.~\eqref{eq:transverse-current-redefinition}--\eqref{eq:completion}. Its hadronic part contains the transverse GPD convolutions; the radiation part contains the lepton diagram and the local completion. The integrated rate takes the form
\begin{equation}
 \begin{aligned}
 N_{\rm CC,\gamma}&=N_H+N_R+N_I,\\
 N_I&=2\operatorname{Re}\langle\mathcal M_H\mathcal M_R^*\rangle_{\rm flux,cuts}.
 \end{aligned}
 \label{eq:integrated-component-counts}
\end{equation}
The brackets include phase space, flux and target normalization. Only the sum is observable. The split has a stated completion convention, and the interference is signed; these terms are not three independent event categories.

\begin{table}[tbp]
\centering
\caption{Integrated photon components for both inputs, the historical RHC flux, $10^{21}$ POT and $10^{30}$ free protons. The conserved CC split uses $r=\widehat P$ and the local moments of each input. The digits specify numerical benchmarks, not theoretical accuracy.}
\label{tab:integrated-photon-components}
\begin{tabular}{llrrrr}
\toprule
Input & Reaction & $N_H$ & $N_R$ & $N_I$ & Total\\
\midrule
Analytic & CC $\bar\nu_\mu p$ & 2.263 & 2.528 & -1.716 & 3.074 \\
Analytic & NC $\bar\nu p$ & 0.828 & 0.000 & 0.000 & 0.828 \\
Analytic & NC $\nu p$ & 1.698 & 0.000 & 0.000 & 1.698 \\
GK-based & CC $\bar\nu_\mu p$ & 3.738 & 2.994 & -4.119 & 2.612 \\
GK-based & NC $\bar\nu p$ & 1.432 & 0.000 & 0.000 & 1.432 \\
GK-based & NC $\nu p$ & 3.227 & 0.000 & 0.000 & 3.227 \\
\bottomrule
\end{tabular}
\end{table}

For the analytic model the interference reduces the diagonal sum by $35.8\%$; the corresponding GK-based reduction is $61.2\%$. Going from the analytic to the GK-based input increases $N_H$ by $1.475$ and $N_R$ by $0.466$, while changing $N_I$ by $-2.403$. Their sum changes by $-0.462$. Thus the smaller total does not mean a smaller hadronic amplitude. This is a coherent, prescription-defined decomposition. There is no unique positive GPD-sensitive event fraction; we instead give total-rate responses to consistently normalized input changes.

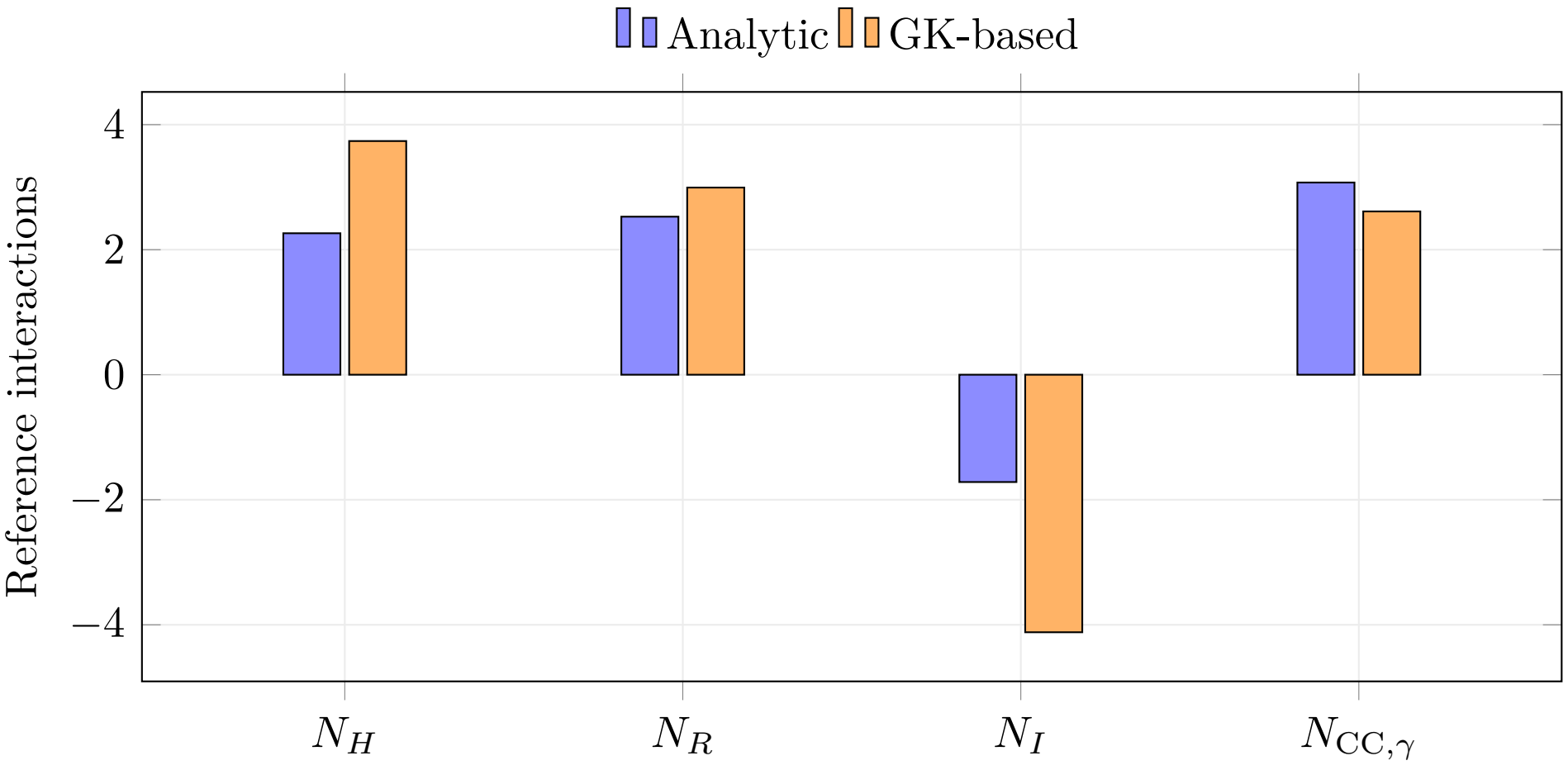
\begin{figure}[tbp]
\centering
\begin{tikzpicture}
\begin{axis}[width=.83\linewidth,height=6.3cm,ybar,bar width=13pt,
 xmin=.4,xmax=4.6,xtick={1,2,3,4},
 xticklabels={$N_H$,$N_R$,$N_I$,$N_{\rm CC,\gamma}$},
 ylabel={Reference interactions},grid=major,grid style={gray!15},
 tick label style={font=\small},label style={font=\small},
 legend style={draw=none,font=\small,at={(.5,1.03)},anchor=south},legend columns=2]
\addplot[fill=blue!45] coordinates {(1,2.262850259) (2,2.528031698) (3,-1.716491542) (4,3.074390415)};
\addlegendentry{Analytic}
\addplot[fill=orange!60] coordinates {(1,3.737836451) (2,2.993830759) (3,-4.119443045) (4,2.612224165)};
\addlegendentry{GK-based}
\end{axis}
\end{tikzpicture}
\caption{Conserved CC photon components for the two inputs, with the normalization and cuts of Table~\ref{tab:integrated-photon-components}. The GK-based hadronic square is larger, but its stronger destructive interference gives a smaller total. Components are not separate experimental event samples.}
\label{fig:integrated-components}
\end{figure}

The input comparisons are collected in Table~\ref{tab:input-comparisons}. The profile change keeps the forward distributions, transfer factors and local moments fixed. The GK-based comparison changes several ingredients together: the regular distributions, their transfer slopes, the unpolarized sea, the regular $\widetilde E$ and the corresponding local moments. Its difference from the analytic model is not assigned a statistical probability. Removing its sea is a separate diagnostic; the flavor-symmetric vector sea cancels in the charged-current transition but survives the neutral-current flavor weights.

\begin{table}[tbp]
\centering
\caption{Reference interactions with $\mu_R^2=Q^2$ for the longitudinal pion, at the flux, cuts and normalization of Table~\ref{tab:integrated-photon-components}. NC photons include both signs. Rows are alternative inputs, not uncertainty intervals.}
\label{tab:input-comparisons}
\begin{tabular}{lrrr}
\toprule
Input choice & CC photon & NC photon & Longitudinal $\pi^0$\\
\midrule
Analytic model & 3.074 & 2.526 & 1.416 \\
Profile $b=2$ & 3.108 & 2.600 & 1.416 \\
Alternative vector form factors & 3.248 & 2.569 & 1.467 \\
GK-based quark input & 2.612 & 4.659 & 1.752 \\
GK-based, vector sea removed & 2.612 & 4.303 & 1.752 \\
GK-based, regular $\widetilde E$ removed & 2.587 & 4.768 & 1.525 \\
\bottomrule
\end{tabular}
\end{table}

The GK-based input changes the CC photon, NC photon and longitudinal pion counts by about $-15\%$, $+84\%$ and $24\%$, respectively. These opposite responses are not a common rescaling of all exclusive channels. The added information relative to the established weak-Compton and meson calculations~\cite{Psaker,PireMeson2017,ChenPion2024} is obtained by changing shared inputs under the same flux and cuts. Local-moment matching below shows that the charged-current photon difference can reside almost entirely in interference, even at nearly unchanged integrated hadronic intensity. The normalized pion-DA variation of Eq.~\eqref{eq:correlated-pion-DA} instead changes the photon and pion convolutions together while leaving the local currents fixed. The neutral-current forward-input/transfer-law comparison further shows that these two dependencies cannot be assigned independent additive effects. These are calculated relations between the channels, rather than a new factorization theorem or an independent extraction of four GPDs. Removing its flavor-symmetric vector sea leaves the charge-changing rates unchanged and reduces its combined NC count by $7.6\%$. The sea does not account for the entire difference. In the lowest Bjorken interval, $0.08<x_B<0.20$, the analytic model gives CC and NC count fractions of $22.4\%$ and $10.0\%$; the corresponding GK-based fractions are $17.6\%$ and $18.1\%$. These are fractions of the selected external kinematics; the convolution samples internal parton fractions that differ from $x_B$.

The GK-based comparison changes local form factors as well as the normalized nonlocal distributions. To separate these effects in the CC amplitude, we construct a reference-moment hybrid. Let $X_G^{ud}$ denote any of the four full GK-based transition GPDs and let $M_X^G(t)$ be its first moment. With the ordering $X=(H,E,\widetilde H,\widetilde E)$, the target moments are
\begin{equation}
 \begin{aligned}
 M_X^{\rm ref}(t)&=\left(F_1^{ud},F_2^{ud},G_A^{ud},G_{P,\rm PCAC}^{ud}\right)_{\rm analytic},\\
 G_{P,\rm PCAC}^{ud}(t)&=\frac{4M^2G_A^{ud}(t)}{m_\pi^2-t},\\
 X_{\rm hyb}^{ud}(x,\xi,t)&=
 \frac{M_X^{\rm ref}(t)}{M_X^G(t)}X_G^{ud}(x,\xi,t).
 \end{aligned}
 \label{eq:matched-moment-hybrid}
\end{equation}
The isoscalar GPD is unchanged. The factor depends only on $t$, so it preserves the normalized $x,\xi$ dependence at each transfer and preserves polynomiality if the original input satisfies it. For $\widetilde E$, the rescaling applies to the full pole-plus-regular distribution: its total moment, rather than the regular term alone, is set to the reference PCAC expression. The local radiation current is recomputed from those matched moments and is exactly the analytic-model current. These are the empirically motivated reference dipoles already used in this paper, not a new global form-factor fit.

\begin{table}[tbp]
\centering
\caption{Charged-current photon components and longitudinal neutral-pion counts for the moment and pole comparisons, under the same RHC $3$--$20$ GeV flux, $10^{21}$ POT, $10^{30}$ free protons and cuts as Table~\ref{tab:input-comparisons}. Pions use $\mu_R^2=Q^2$ and the asymptotic DA. The public-code row uses its literal skewness-dependent pole and a matching pointwise radiation current; it is a code diagnostic, not a physical local-form-factor model. The last row instead has a $t$-only pole moment.}
\label{tab:matched-moment-pole-rates}
\footnotesize
\begin{tabular}{lrrrrr}
\toprule
Input & $N_H$ & $N_R$ & $N_I$ & CC total & $\pi^0_L$\\
\midrule
Analytic model & 2.263 & 2.528 & -1.716 & 3.074 & 1.416 \\
GK-based, PCAC & 3.738 & 2.994 & -4.119 & 2.612 & 1.752 \\
GK, reference moments & 2.239 & 2.528 & -2.997 & 1.769 & 1.128 \\
GK, public code pole (diagnostic) & 3.433 & 2.991 & -3.951 & 2.473 & 1.642 \\
GK, $t$-only vertex pole & 2.397 & 2.983 & -3.382 & 1.998 & 1.202 \\
\bottomrule
\end{tabular}
\end{table}

The matched-moment CC count is $1.769$, compared with $2.612$ for the full GK-based input and $3.074$ for the analytic model. Its radiation square is exactly the analytic value, $2.528$, as required by identical local currents. Its hadronic square is close to the analytic value, but the signed interference changes from $-1.716$ to $-2.997$. The residual total-rate difference from the analytic model is $-42.5\%$ at those fixed moments. Along this specified matching operation, the total changes by $-0.843$ interactions from the full GK-based row. Thus the original $-15\%$ total-rate comparison cannot be identified with GPD-shape sensitivity. Matching the moments also changes the hadronic amplitude and its interference; the effect of a local-current choice cannot be inferred from $N_R$ alone. This hybrid comparison is a specified shape test at fixed moments, not a data-driven GPD uncertainty or a unique separation into independently measurable contributions.

The origin of this change can be isolated directly in the conserved decomposition. Denoting the difference between the hybrid and analytic calculations by $\Delta$, we obtain
\begin{equation}
 (\Delta N_H,\Delta N_R,\Delta N_I)
 =(-0.02426,\,0,\,-1.28087),\qquad
 \Delta N_{\rm CC}=-1.30513.
 \label{eq:hybrid-interference-difference}
\end{equation}
Thus approximately $98\%$ of the total-rate change comes from the interference term in this prescription, while the hadronic square changes by only about $1\%$. The total rate is sensitive to how the hadronic amplitude overlaps with the fixed radiation amplitude, even when the integrated hadronic intensity is nearly unchanged.

To make that statement quantitative, let $\langle A,B\rangle$ include the spin sums, selected phase space, positive flux weight and common normalization. A normalized real overlap is
\begin{equation}
 \begin{aligned}
 \rho_{HR}&=\frac{\operatorname{Re}\langle\mathcal M_H,\mathcal M_R\rangle}
 {\sqrt{\langle\mathcal M_H,\mathcal M_H\rangle
 \langle\mathcal M_R,\mathcal M_R\rangle}}
 =\frac{N_I}{2\sqrt{N_HN_R}},\qquad |\rho_{HR}|\leq1,\\
 (\rho_{HR}^{\rm analytic},\rho_{HR}^{\rm GK},\rho_{HR}^{\rm hybrid})
 &\simeq(-0.359,-0.616,-0.630).
 \end{aligned}
 \label{eq:normalized-amplitude-overlap}
\end{equation}
The bound follows from the Cauchy--Schwarz inequality. A more negative overlap means stronger destructive interference. It depends on the relative complex phases and on the distribution of amplitude magnitudes across helicities and kinematics. It is not generally the cosine of a single relative phase: equal integrated norms do not imply equal pointwise magnitudes. The present comparison therefore establishes a change in coherent overlap at fixed local moments, without isolating a phase-only effect. Such a separation would require helicity- and kinematics-resolved complex amplitudes. The GPD interpretation remains conditional on the input families and conserved completion used here.

The original public pion pole requires a separate qualification. Its numerical implementation~\cite{PARTONS} has the following isovector first moment on its physical branch:
\begin{equation}
 \begin{aligned}
 P_{\rm pub}(\xi,t)&=
 \frac{2\sqrt2 M_0 f_\pi g_{\pi NN}}{m_0^2-t}
 \frac{\Lambda_N^2-m_0^2}{\Lambda_N^2-[t-t_0(\xi,t)]}
 \Theta[t_0(\xi,t)-t],\\
 x_0&=\frac{2\xi}{1+\xi+(t/\mu^2)(1/2-\xi)},
 \qquad \epsilon_0^2=\frac{4M_0^2x_0^2}{\mu^2},\\
 t_0&=-\mu^2\,
 \frac{\bigl[2(1-x_0)(1-\sqrt{1+\epsilon_0^2})+\epsilon_0^2\bigr]}
 {\bigl[4x_0(1-x_0)+\epsilon_0^2\bigr]}.
 \end{aligned}
 \label{eq:public-pole-moment}
\end{equation}
Here the public constants are $M_0=0.938272013$ GeV, $m_0=0.1349766$ GeV, $f_\pi=0.131$ GeV, $g_{\pi NN}=13.4$, $\Lambda_N=0.51$ GeV and $\mu^2=4\,\mathrm{GeV}^2$. The pole has the normalized asymptotic DA in $|x|<\xi$ and opposite signs for $u,d$. Its residue depends on $\xi$ through $t_0$, so its first moment is not a local form factor of $t$ alone. For example, at $t=-0.25\,\mathrm{GeV}^2$, the pole moments at $\xi=0.08$ and $0.20$ are $8.637$ and $11.463$. Both points lie in the allowed external domain. This dependence violates the required skewness independence of the first moment in the local-current sum rule if the literal function is interpreted as a universal GPD.

The literal public-code comparison holds the regular GK input fixed and uses the pole moment $P_{\rm pub}$. To maintain the photon Ward cancellation point by point, the diagnostic radiation current uses
\begin{equation}
 G_P^{\rm diag}(\xi,t)=G_{P,\rm reg}^{G}(t)+P_{\rm pub}(\xi,t).
 \label{eq:public-pole-diagnostic-current}
\end{equation}
The other three local factors are unchanged. Its CC photon and pion counts are $2.473$ and $1.642$. Ward cancellation alone does not make the skewness-dependent current a physical local matrix element. This row therefore cannot be interpreted as an admissible universal-GPD uncertainty. To give a local-current-consistent alternative, the last row of Table~\ref{tab:matched-moment-pole-rates} explicitly sets $t_0=0$ in the pion-vertex factor, with the pole present throughout the spacelike region. Its pole moment and full pseudoscalar form factor depend only on $t$; this declared alternative is not the unmodified public code. It gives $1.998$ CC photons and $1.202$ longitudinal pions. The two rows expose different pole assumptions and are not a fitted systematic-error band. Neither restores an independent absolute normalization test of the pion hard amplitude.

The neutral-current rate depends jointly on the forward functions and their transfer dependence. Table~\ref{tab:nc-forward-transfer} displays the four combinations of forward functions and transfer laws. ``Forward input'' includes all regular distributions, their specified profiles and normalizations, and the presence or absence of regular $\widetilde E$. For the analytic transfer law the regular vector and axial distributions have the stated dipole factors. For the GK transfer law they carry their specified Regge factors; in the analytic-forward row the vector and axial slopes are $0.9$ and $0.45\,\mathrm{GeV}^{-2}$, respectively. At every corner the pion pole follows that corner's axial moment. Thus the matrix crosses complete declared inputs and does not hold their local currents fixed; the distinct CC hybrid above performs that latter test.

\begin{table}[tbp]
\centering
\caption{NC photon counts in the four combinations of forward input and transfer law, under identical RHC flux, target and cuts. The diagonal entries are the original analytic and GK-based endpoints. The off-diagonal entries combine the forward functions of one input with the transfer law of the other. Both beam signs are included.}
\label{tab:nc-forward-transfer}
\small
\begin{tabular}{lrr}
\toprule
Forward input & Analytic transfer law & GK transfer law\\
\midrule
Analytic & 2.526 & 3.649 \\
GK-based & 5.307 & 4.659 \\
\bottomrule
\end{tabular}
\end{table}

At fixed analytic forward functions, changing to the GK transfer law increases the NC count by $+1.123$; at fixed GK forward functions, it changes the count by $-0.649$. The effect therefore changes sign. A direct measure of this interaction is
\begin{equation}
 \begin{aligned}
 \Delta_{FT}&=N(G,G)-N(G,A)-N(A,G)+N(A,A)\\
 &\simeq-1.772.
 \end{aligned}
 \label{eq:nc-forward-transfer-interaction}
\end{equation}
The first argument labels forward input and the second transfer law. The nonzero difference shows that an additive, path-independent division into forward and transfer effects is unavailable. The four combinations in Table~\ref{tab:nc-forward-transfer} demonstrate sensitivity to both the forward functions and their transfer dependence. They do not assign a universal fraction of the NC enhancement to valence, sea or transfer effects.

In the regular-$\widetilde E$-removed row of Table~\ref{tab:input-comparisons}, the local current is changed as well. Its pseudoscalar form factor becomes the pole moment alone,
\begin{equation}
 G_P^{ud}\longrightarrow G_{P,\pi}^{ud}
 =G_P^{ud}-\int_{-1}^{1}\dd x\,\widetilde E^{ud}_{\rm reg}(x,\xi,t).
 \label{eq:regular-removal-current}
\end{equation}
Thus the CC difference includes a consistent change of the radiation current and is not a fixed-form-factor GPD variation. The full and regular-removed rows pass the photon Ward check for both beam signs at all tested points, with maximum relative residual below $10^{-12}$.

The alternative vector-form-factor row uses dipole Sachs functions converted consistently to Dirac and Pauli functions. It also adjusts the GPD flavor moments to the new local form factors. A consistent change of representation alone leaves a cross section unchanged; the row changes the underlying input parametrization. Its effect on exclusive photon production is computed here, rather than inferred from an elastic cross section.

A second set of diagnostics changes finite-power prescriptions or the pion DA for each input family separately. The photon reference uses the photon-aligned skewness in Eq.~\eqref{eq:photon-aligned-basis}. In the ``leading skewness'' row we replace only the GPD arguments by $x_B/(2-x_B)$, retaining exact external momenta, cuts and the conserved local term. This isolates a finite-power argument choice, rather than a full kinematic power correction. The pion already uses leading skewness. The completion row replaces $r=\widehat P$ by $r=p$ in the conserved radiation term. For the correlated DA rows, only the normalized pion-pole shape in $\widetilde E$ and the produced-pion inverse moment are changed. In particular, the GK regular $\widetilde E$ and all local form factors remain fixed. The two photon Ward identities continue to hold for both beam signs.

\begin{table}[tbp]
\centering
\caption{Prescription and correlated DA tests performed separately on the analytic model and GK-based input. NC photons include both beam signs. Pions use $\mu_R^2=Q^2$. DA changes hold local $G_P$ and regular $\widetilde E$ fixed and modify only the pole shape and produced-pion inverse moment. These differences do not bound all omitted corrections.}
\label{tab:prescription-comparisons}
\small
\begin{tabular}{llrrr}
\toprule
Input & Choice & CC photon & NC photon & $\pi^0_L$\\
\midrule
Analytic & Reference & 3.074 & 2.526 & 1.416 \\
Analytic & Leading skewness & 2.897 & 2.483 & 1.416 \\
Analytic & Completion $r=p$ & 3.058 & 2.526 & 1.416 \\
Analytic & DA $a_2=0.10$ & 3.534 & 2.526 & 1.966 \\
Analytic & DA $a_2=0.22$ & 4.163 & 2.526 & 2.833 \\
GK-based & Reference & 2.612 & 4.659 & 1.752 \\
GK-based & Leading skewness & 2.409 & 4.449 & 1.752 \\
GK-based & Completion $r=p$ & 2.588 & 4.659 & 1.752 \\
GK-based & DA $a_2=0.10$ & 3.138 & 4.659 & 2.414 \\
GK-based & DA $a_2=0.22$ & 3.872 & 4.660 & 3.458 \\
\bottomrule
\end{tabular}
\end{table}

For the analytic model, the leading-skewness change gives CC and NC responses of $-5.8\%$ and $-1.7\%$, and the CC completion response is $-0.52\%$. The corresponding GK-based responses are $-7.8\%$, $-4.5\%$ and $-0.92\%$. The $a_2=0.10$ DA change gives CC and pion responses of $+14.9\%$, $+38.8\%$ for the analytic model and $+20.1\%$, $+37.8\%$ for GK. The larger $a_2=0.22$ comparison is retained separately. The responses must be calculated for each input; a cancellation percentage alone does not determine their size or sign.

The small profile response does not characterize the uncertainty of the full distributions. In particular, the alternative regular distributions and the pole-plus-regular axial input can change a rate more than a change of the profile exponent. The correlated DA test is conditional on the adopted decomposition of $\widetilde E$; it does not establish pole dominance at every spacelike transfer or fix an independently variable regular contribution.

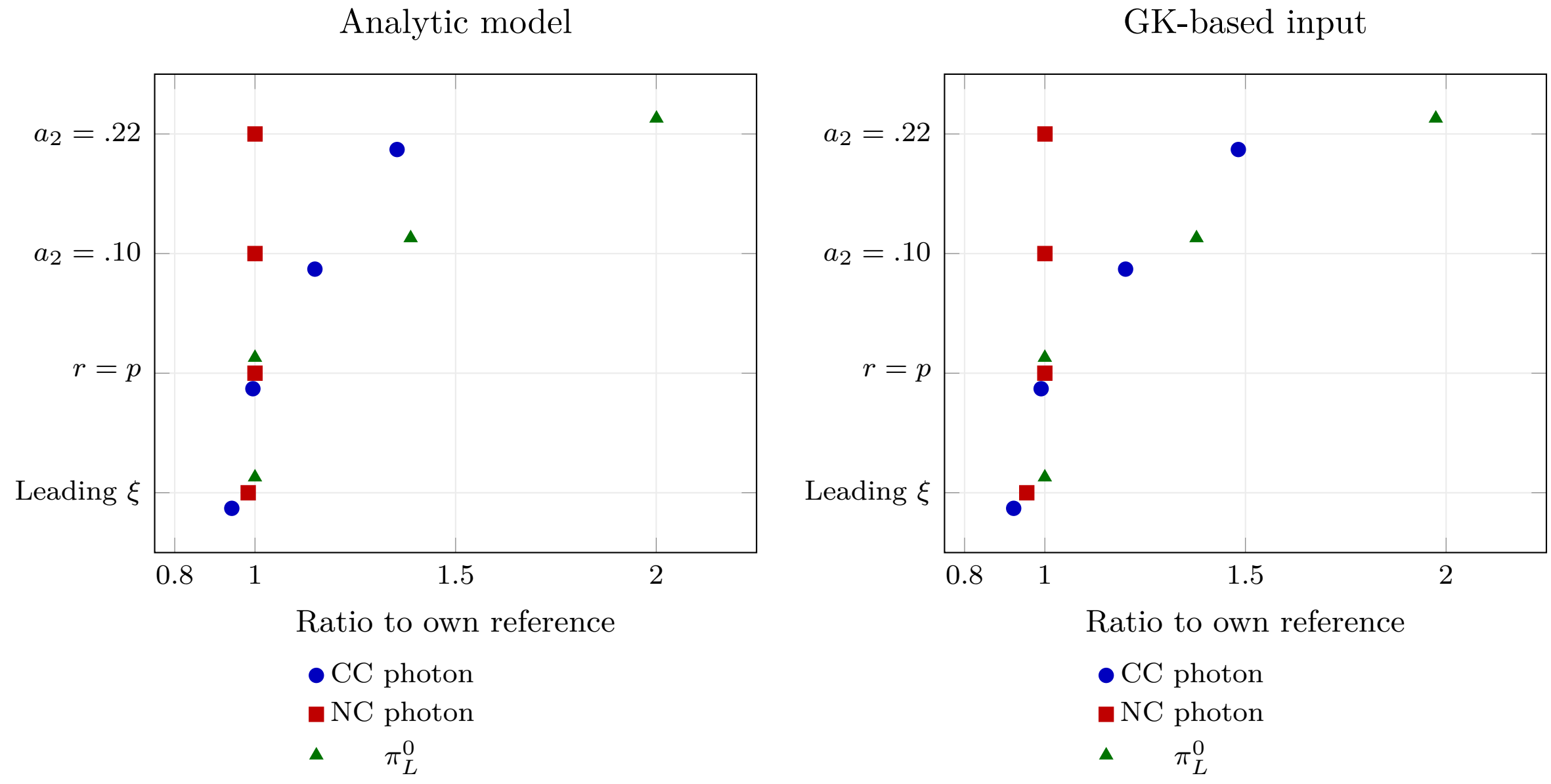
\begin{figure}[tbp]
\centering
\begin{minipage}[t]{.49\linewidth}\centering\begin{tikzpicture}
\begin{axis}[width=\linewidth,height=6.4cm,title={Analytic model},title style={font=\small},xmin=.75,xmax=2.25,ymin=.5,ymax=4.5,xtick={.8,1,1.5,2},ytick={1,2,3,4},yticklabels={{Leading $\xi$},{$r=p$},{$a_2=.10$},{$a_2=.22$}},tick label style={font=\scriptsize},xlabel={Ratio to own reference},label style={font=\footnotesize},grid=major,grid style={gray!15},legend style={font=\scriptsize,draw=none,at={(.4,-.2)},anchor=north},legend columns=1]
\addplot[only marks,color=blue!75!black,mark=*] coordinates {(0.94221267,0.87) (0.99480455,1.87) (1.1493645,2.87) (1.3541446,3.87)};
\addlegendentry{CC photon}
\addplot[only marks,color=red!75!black,mark=square*] coordinates {(0.98307899,1) (1,2) (1.000023,3) (1.0000571,4)};
\addlegendentry{NC photon}
\addplot[only marks,color=green!45!black,mark=triangle*] coordinates {(1,1.13) (1,2.13) (1.3880013,3.13) (2.000635,4.13)};
\addlegendentry{$\pi^0_L$}
\end{axis}\end{tikzpicture}\end{minipage}
\hfill
\begin{minipage}[t]{.49\linewidth}\centering\begin{tikzpicture}
\begin{axis}[width=\linewidth,height=6.4cm,title={GK-based input},title style={font=\small},xmin=.75,xmax=2.25,ymin=.5,ymax=4.5,xtick={.8,1,1.5,2},ytick={1,2,3,4},yticklabels={{Leading $\xi$},{$r=p$},{$a_2=.10$},{$a_2=.22$}},tick label style={font=\scriptsize},xlabel={Ratio to own reference},label style={font=\footnotesize},grid=major,grid style={gray!15},legend style={font=\scriptsize,draw=none,at={(.4,-.2)},anchor=north},legend columns=1]
\addplot[only marks,color=blue!75!black,mark=*] coordinates {(0.92237362,0.87) (0.99077063,1.87) (1.2012659,2.87) (1.4822912,3.87)};
\addlegendentry{CC photon}
\addplot[only marks,color=red!75!black,mark=square*] coordinates {(0.95498669,1) (1,2) (1.0001522,3) (1.0003394,4)};
\addlegendentry{NC photon}
\addplot[only marks,color=green!45!black,mark=triangle*] coordinates {(1,1.13) (1,2.13) (1.3780508,3.13) (1.9744218,4.13)};
\addlegendentry{$\pi^0_L$}
\end{axis}\end{tikzpicture}\end{minipage}

\caption{Prescription and DA rate responses for the analytic model (left) and GK-based input (right). Each denominator is that panel\textquotesingle s own reference in Table~\ref{tab:prescription-comparisons}. Pions use $\mu_R^2=Q^2$ throughout. Points compare specified calculations and are not probability intervals.}
\label{fig:rate-input-response}
\end{figure}

For every pion rate and curve the reference renormalization scale is $\mu_R^2=Q^2$. We use the one-loop coupling
\begin{equation}
 \alpha_s(\mu_R^2)=
 \frac{0.30}{1+\dfrac{9(0.30)}{4\pi}
 \ln\!\left(\dfrac{\mu_R^2}{4\,\mathrm{GeV}^2}\right)}.
 \label{eq:pion-scale-diagnostic}
\end{equation}
The three choices of renormalization scale give
\begin{equation}
 \begin{aligned}
 (N_{\pi^0,L}^{\rm analytic},N_{\pi^0,L}^{\rm GK\text{-}based})
 \big|_{\mu_R^2=Q^2/2}&\simeq(2.014,2.486),\\
 (N_{\pi^0,L}^{\rm analytic},N_{\pi^0,L}^{\rm GK\text{-}based})
 \big|_{\mu_R^2=Q^2}&\simeq(1.416,1.752),\\
 (N_{\pi^0,L}^{\rm analytic},N_{\pi^0,L}^{\rm GK\text{-}based})
 \big|_{\mu_R^2=2Q^2}&\simeq(1.051,1.301).
 \end{aligned}
 \label{eq:pion-scale-counts}
\end{equation}
The factorization scale and GPD input remain fixed at $\mu=2$ GeV. This scale interval is a leading-order diagnostic, not a next-to-leading-order (NLO) error estimate or a prediction of the omitted transverse amplitudes. The impact of NLO corrections on GPD extraction has been studied for longitudinal vector-meson electroproduction and combined electromagnetic fits~\cite{CuicNLO2023}. Applying higher-order corrections to our charged-current neutral-pion rate requires the corresponding weak hard amplitude; the electromagnetic vector-meson results cannot be transferred as a common multiplicative factor. 

A single-point pion comparison makes the off-pole convention explicit. We choose the published neutral-pion configuration $s=20\,\mathrm{GeV}^2$, $y=0.7$, $Q^2=4\,\mathrm{GeV}^2$ and $\Delta_T=0$, giving $x_B\simeq0.2989$ and $t\simeq-0.1123\,\mathrm{GeV}^2$. The regular charge-normalized GK-based input is held fixed, the rho pole is absent, and both the produced-pion DA and normalized pion-pole DA use $a_2=0.22$. Here $\alpha_s(Q^2)=0.30$. After the Goldberger--Treiman conversion, Eq.~(27) of Ref.~\cite{ChenPion2024} replaces the pole moment as follows:
\begin{equation}
 \frac{4M^2G_A(t)}{m_\pi^2-t}
 \longrightarrow\frac{4M^2G_A(0)}{m_\pi^2-t}.
 \label{eq:matched-pion-pole-switch}
\end{equation}
The respective azimuth-integrated differential rates are
\begin{equation}
 \begin{aligned}
 \left.\frac{\dd^3\sigma_{\pi,L}}{\dd x_B\,\dd Q^2\,\dd t}\right|_{G_A(t)}
 &\simeq6.7548\times10^{-42}\,\mathrm{cm}^2\,\mathrm{GeV}^{-4},\\
 \left.\frac{\dd^3\sigma_{\pi,L}}{\dd x_B\,\dd Q^2\,\dd t}\right|_{G_A(0)}
 &\simeq8.6411\times10^{-42}\,\mathrm{cm}^2\,\mathrm{GeV}^{-4}.
 \end{aligned}
 \label{eq:matched-pion-pole-rates}
\end{equation}
The pole-prescription switch thus changes this rate by about $27.9\%$. Independently evaluating the nucleon spinor amplitude and Eqs.~(37)--(39) of Ref.~\cite{ChenPion2024}, with identical complex CFFs in both evaluations, agrees with both numbers to better than $10^{-11}$ relatively. This checks the spin sum, measure conversion and pole switch. It does not independently test the common hard coefficient, pion inverse moment or absolute normalization of our integrated pion counts. Their absolute leading-order normalization rests on Eqs.~(13)--(14), (25)--(26) and (34) of Ref.~\cite{PireMeson2017}, with the conventions stated above. We have not reproduced a published absolute pion cross section with the complete original fit. The shared-CFF comparison must therefore not be read as an independent validation of the $1.4$ and $1.8$ event normalizations.

At the lower virtuality cut, nucleon-mass and recoil corrections need not be small. Varying the minimum $Q^2$, the skewness argument or the completion samples specific choices but does not determine the full correction. In particular, no twist-three matrix elements, matched nucleon-pole model or higher-order photon coefficient functions are included. A nucleon Born term and the deeply virtual amplitude are descriptions of the same weak Compton tensor in different regimes; adding them without a matching prescription would not provide a controlled uncertainty estimate. The calculated hard contribution must therefore remain distinct from a complete model of radiative neutrino--nucleon scattering at a few GeV. A vertex-level size diagnostic can nevertheless be stated. At the lowest weak virtuality $Q^2=2\,\mathrm{GeV}^2$, the analytic dipoles give $D_V(-Q^2)\simeq0.069$ and $G_A(-Q^2)/G_A(0)\simeq0.120$. They suppress weak elastic vertices relative to zero transfer. These factors alone are not a Born-amplitude estimate: the nucleon propagators, electromagnetic vertices, off-shell prescription and matching still enter. We therefore do not convert them into a fractional correction or a bound on the selected photon count.

\begin{figure}[tbp]
\centering
\begin{minipage}[t]{.49\linewidth}\centering
\begin{tikzpicture}
\begin{semilogyaxis}[width=.90\linewidth,height=6.0cm,scale only axis=false,
title={Analytic model},title style={font=\small},label style={font=\footnotesize},tick label style={font=\footnotesize},
grid=major,grid style={gray!15},xlabel={$E_\nu\ [\mathrm{GeV}]$},ylabel={$\dd N/\dd E_\nu\ [\mathrm{GeV}^{-1}]$},
legend style={font=\scriptsize,draw=none,at={(.5,-.28)},anchor=north},legend columns=2,xmin=3,xmax=20,ymin=1e-5,ymax=2]
\addplot[blue!75!black,solid,thick,no marks] coordinates {(3.375,0.0003019791874) (3.625,0.01020106439) (3.875,0.03054870795) (4.125,0.05367505308) (4.375,0.05732369653) (4.625,0.05199264599) (4.875,0.04818606168) (5.125,0.05075393738) (5.375,0.05636186514) (5.625,0.06146760321) (5.875,0.06799814414) (6.125,0.08041253924) (6.375,0.09035115079) (6.625,0.1023494858) (6.875,0.1072003292) (7.125,0.1222795056) (7.375,0.1275597741) (7.625,0.1383851215) (7.875,0.1410590444) (8.125,0.1631354982) (8.375,0.1754410568) (8.625,0.1710274506) (8.875,0.1901969859) (9.125,0.2007485689) (9.375,0.2107762995) (9.625,0.2334553332) (9.875,0.2257226229) (10.125,0.2313452728) (10.375,0.240784064) (10.625,0.2621766558) (10.875,0.2636263731) (11.125,0.2832065916) (11.375,0.276518565) (11.625,0.2949051027) (11.875,0.2781552437) (12.125,0.2792980199) (12.375,0.268533726) (12.625,0.3057085363) (12.875,0.2826881601) (13.125,0.3087151007) (13.375,0.3003701728) (13.625,0.2946482051) (13.875,0.2824338141) (14.125,0.2934822604) (14.375,0.2961830457) (14.625,0.2855372116) (14.875,0.2951390054) (15.125,0.252496208) (15.375,0.2462493544) (15.625,0.2343563995) (15.875,0.208260529) (16.125,0.2571900929) (16.375,0.2057398132) (16.625,0.1756788065) (16.875,0.1785656202) (17.125,0.237384146) (17.375,0.1807969382) (17.625,0.1384046118) (17.875,0.1708024595) (18.125,0.1978003651) (18.375,0.1499201842) (18.625,0.142164325) (18.875,0.1332411283) (19.125,0.1181382919) (19.375,0.142826023) (19.625,0.1726949481) (19.875,0.1624847631)};
\addlegendentry{CC photon}
\addplot[red!75!black,dashed,thick,no marks] coordinates {(3.375,0.000124844346) (3.625,0.004356653305) (3.875,0.01376652501) (4.125,0.0270468816) (4.375,0.0342361655) (4.625,0.03877324418) (4.875,0.04523026522) (5.125,0.05493031119) (5.375,0.06337852299) (5.625,0.07161579232) (5.875,0.08364623813) (6.125,0.09104823306) (6.375,0.1034631664) (6.625,0.1149739454) (6.875,0.1221410568) (7.125,0.1298134508) (7.375,0.137627294) (7.625,0.1424549094) (7.875,0.1455448505) (8.125,0.1570344176) (8.375,0.1602508272) (8.625,0.1652641886) (8.875,0.176461428) (9.125,0.1749991521) (9.375,0.1821986741) (9.625,0.2011852887) (9.875,0.2041736094) (10.125,0.1821999376) (10.375,0.2041298425) (10.625,0.208815725) (10.875,0.2080232787) (11.125,0.2039506573) (11.375,0.2243421038) (11.625,0.2171506925) (11.875,0.2199348466) (12.125,0.2178826933) (12.375,0.2317032361) (12.625,0.2273079715) (12.875,0.2044715899) (13.125,0.2341923009) (13.375,0.2200924302) (13.625,0.214826857) (13.875,0.2190121683) (14.125,0.2074109186) (14.375,0.210101115) (14.625,0.2015666311) (14.875,0.2169999172) (15.125,0.2105095173) (15.375,0.1868815608) (15.625,0.1704547109) (15.875,0.1781008318) (16.125,0.1773295781) (16.375,0.1566287665) (16.625,0.1537218866) (16.875,0.1580727083) (17.125,0.1649302994) (17.375,0.1574321933) (17.625,0.1379993791) (17.875,0.1699047772) (18.125,0.1296824176) (18.375,0.1315852106) (18.625,0.117916971) (18.875,0.1145433123) (19.125,0.1107457184) (19.375,0.1094273522) (19.625,0.1232491725) (19.875,0.1258374546)};
\addlegendentry{NC photon}
\addplot[green!45!black,densely dotted,thick,no marks] coordinates {(3.625,0.001009593968) (3.875,0.007329758316) (4.125,0.02110994676) (4.375,0.02628673733) (4.625,0.02661865663) (4.875,0.02648814394) (5.125,0.02919721695) (5.375,0.03344369033) (5.625,0.03714278783) (5.875,0.04155550651) (6.125,0.04936716038) (6.375,0.05551639576) (6.625,0.06269839291) (6.875,0.0653261998) (7.125,0.07379400058) (7.375,0.07603525751) (7.625,0.08170264638) (7.875,0.08264866114) (8.125,0.09443768053) (8.375,0.1000375918) (8.625,0.09630785793) (8.875,0.1059799687) (9.125,0.1103838615) (9.375,0.1141334914) (9.625,0.1247495466) (9.875,0.1192302399) (10.125,0.1204163646) (10.375,0.1231868753) (10.625,0.1320913504) (10.875,0.1310125008) (11.125,0.1390161557) (11.375,0.1342250672) (11.625,0.1417029413) (11.875,0.1324199719) (12.125,0.1313782791) (12.375,0.1245105806) (12.625,0.1398771431) (12.875,0.1277629412) (13.125,0.1379410833) (13.375,0.1327919962) (13.625,0.1289748094) (13.875,0.1224843796) (14.125,0.1259006411) (14.375,0.1255050914) (14.625,0.1195975097) (14.875,0.1222706196) (15.125,0.1035241427) (15.375,0.09997425207) (15.625,0.09426122187) (15.875,0.08302464651) (16.125,0.1015425072) (16.375,0.08038426644) (16.625,0.06795615409) (16.875,0.06841459908) (17.125,0.09011918433) (17.375,0.06803518242) (17.625,0.05164430799) (17.875,0.0632177232) (18.125,0.07263686039) (18.375,0.05463503217) (18.625,0.05142714042) (18.875,0.04785582619) (19.125,0.04213868952) (19.375,0.05060411364) (19.625,0.06079055942) (19.875,0.05683723038)};
\addlegendentry{$\pi^0_L$}
\end{semilogyaxis}\end{tikzpicture}\end{minipage}
\hfill
\begin{minipage}[t]{.49\linewidth}\centering
\begin{tikzpicture}
\begin{semilogyaxis}[width=.90\linewidth,height=6.0cm,scale only axis=false,
title={GK-based input},title style={font=\small},label style={font=\footnotesize},tick label style={font=\footnotesize},
grid=major,grid style={gray!15},xlabel={$E_\nu\ [\mathrm{GeV}]$},ylabel={$\dd N/\dd E_\nu\ [\mathrm{GeV}^{-1}]$},
legend style={font=\scriptsize,draw=none,at={(.5,-.28)},anchor=north},legend columns=2,xmin=3,xmax=20,ymin=1e-5,ymax=2]
\addplot[blue!75!black,solid,thick,no marks] coordinates {(3.375,0.0003021487895) (3.625,0.01013978151) (3.875,0.03011228521) (4.125,0.05220497681) (4.375,0.05540201094) (4.625,0.04981546284) (4.875,0.04584480707) (5.125,0.04793220128) (5.375,0.05288081204) (5.625,0.05730555277) (5.875,0.06302794392) (6.125,0.07412544011) (6.375,0.08286362407) (6.625,0.09342071489) (6.875,0.09741613258) (7.125,0.1106101874) (7.375,0.1148630784) (7.625,0.124176037) (7.875,0.1262250614) (8.125,0.1455117673) (8.375,0.1559479415) (8.625,0.1515948065) (8.875,0.1681884153) (9.125,0.1770126059) (9.375,0.1852599796) (9.625,0.2046324505) (9.875,0.19738681) (10.125,0.2016265957) (10.375,0.2089889006) (10.625,0.2267339103) (10.875,0.2272580273) (11.125,0.2434406324) (11.375,0.237083493) (11.625,0.2522642848) (11.875,0.2374384372) (12.125,0.2377357814) (12.375,0.2277765541) (12.625,0.2584832241) (12.875,0.2383207476) (13.125,0.2595629215) (13.375,0.2519194096) (13.625,0.2465518529) (13.875,0.2358261262) (14.125,0.2444552343) (14.375,0.2460398734) (14.625,0.2365988411) (14.875,0.2439779528) (15.125,0.2082648485) (15.375,0.2026892793) (15.625,0.1925216127) (15.875,0.1707672724) (16.125,0.2104882536) (16.375,0.1680544852) (16.625,0.143236139) (16.875,0.1453358029) (17.125,0.1928879675) (17.375,0.1466755141) (17.625,0.112114628) (17.875,0.1381595364) (18.125,0.1597924528) (18.375,0.12097435) (18.625,0.1145901427) (18.875,0.1072844266) (19.125,0.09502723476) (19.375,0.1147730923) (19.625,0.1386446552) (19.875,0.1303291306)};
\addlegendentry{CC photon}
\addplot[red!75!black,dashed,thick,no marks] coordinates {(3.375,0.0001792883377) (3.625,0.006330375635) (3.875,0.02026392325) (4.125,0.04062956216) (4.375,0.05200733675) (4.625,0.05976670367) (4.875,0.0706039733) (5.125,0.08677148689) (5.375,0.1011202917) (5.625,0.1153498414) (5.875,0.1359648622) (6.125,0.1490172387) (6.375,0.1706451521) (6.625,0.1908782575) (6.875,0.2041638654) (7.125,0.2181996077) (7.375,0.2329452992) (7.625,0.2421671143) (7.875,0.2484771723) (8.125,0.2690037311) (8.375,0.2756630487) (8.625,0.2856861382) (8.875,0.3060422979) (9.125,0.3043673433) (9.375,0.3182579722) (9.625,0.3528794258) (9.875,0.3597741075) (10.125,0.3213774476) (10.375,0.3629028093) (10.625,0.37248128) (10.875,0.3726257961) (11.125,0.3658972362) (11.375,0.4055119711) (11.625,0.3927524527) (11.875,0.3999180658) (12.125,0.3977763223) (12.375,0.4264718207) (12.625,0.41868799) (12.875,0.3779142509) (13.125,0.4357260533) (13.375,0.4106988712) (13.625,0.4022477385) (13.875,0.4122079807) (14.125,0.3912086194) (14.375,0.3982423072) (14.625,0.3836995784) (14.875,0.4156966573) (15.125,0.4065045597) (15.375,0.3611532861) (15.625,0.3304396217) (15.875,0.3482548152) (16.125,0.3458072093) (16.375,0.3079314864) (16.625,0.3046702542) (16.875,0.3146119265) (17.125,0.3271343775) (17.375,0.3154430816) (17.625,0.278695206) (17.875,0.3444278124) (18.125,0.2603490499) (18.375,0.2676576142) (18.625,0.2400506286) (18.875,0.2343970843) (19.125,0.2279372178) (19.375,0.2245305496) (19.625,0.2531568529) (19.875,0.2599576165)};
\addlegendentry{NC photon}
\addplot[green!45!black,densely dotted,thick,no marks] coordinates {(3.625,0.001100758605) (3.875,0.008027469177) (4.125,0.02328702647) (4.375,0.02906381211) (4.625,0.0295950259) (4.875,0.02957382823) (5.125,0.03277108357) (5.375,0.03771602931) (5.625,0.04210218717) (5.875,0.04733233734) (6.125,0.0565066012) (6.375,0.06384594498) (6.625,0.07244286893) (6.875,0.07582052981) (7.125,0.08607609779) (7.375,0.08915063795) (7.625,0.09618271713) (7.875,0.09761125512) (8.125,0.1119732962) (8.375,0.1191361316) (8.625,0.1151171561) (8.875,0.127074448) (9.125,0.1328149197) (9.375,0.1378406424) (9.625,0.1511543521) (9.875,0.1448828119) (10.125,0.1467894927) (10.375,0.1506830693) (10.625,0.1620752653) (10.875,0.161201949) (11.125,0.171485782) (11.375,0.1659610348) (11.625,0.1755809104) (11.875,0.1644008737) (12.125,0.1634655013) (12.375,0.1552936894) (12.625,0.1748518323) (12.875,0.1600448621) (13.125,0.1731359298) (13.375,0.1669823838) (13.625,0.1624657446) (13.875,0.1545442119) (14.125,0.1591335674) (14.375,0.158929084) (14.625,0.1517170099) (14.875,0.1553706228) (15.125,0.1317619574) (15.375,0.127440448) (15.625,0.1203355769) (15.875,0.1061409127) (16.125,0.1300040354) (16.375,0.1030701204) (16.625,0.08726103868) (16.875,0.08797281535) (17.125,0.116039125) (17.375,0.08771798317) (17.625,0.06666943973) (17.875,0.08170990822) (18.125,0.09399729438) (18.375,0.07078558471) (18.625,0.06670639848) (18.875,0.06214384871) (19.125,0.05477971906) (19.375,0.06585485156) (19.625,0.07919348768) (19.875,0.07411843808)};
\addlegendentry{$\pi^0_L$}
\end{semilogyaxis}\end{tikzpicture}\end{minipage}

\caption{Selected event-energy densities for the analytic model (left) and GK-based input (right), with the historical RHC spectrum, $10^{21}$ POT, $10^{30}$ free protons and unit response. Values are averages in the $0.25$ GeV flux bins used here; cross sections are linearly interpolated between computed energy nodes. NC photons sum both beam signs. Pions are longitudinal only with $\mu_R^2=Q^2$. The calculation stops at $20$ GeV; no statement about the missing higher-energy contribution follows from this plot.}
\label{fig:event-energy}
\end{figure}
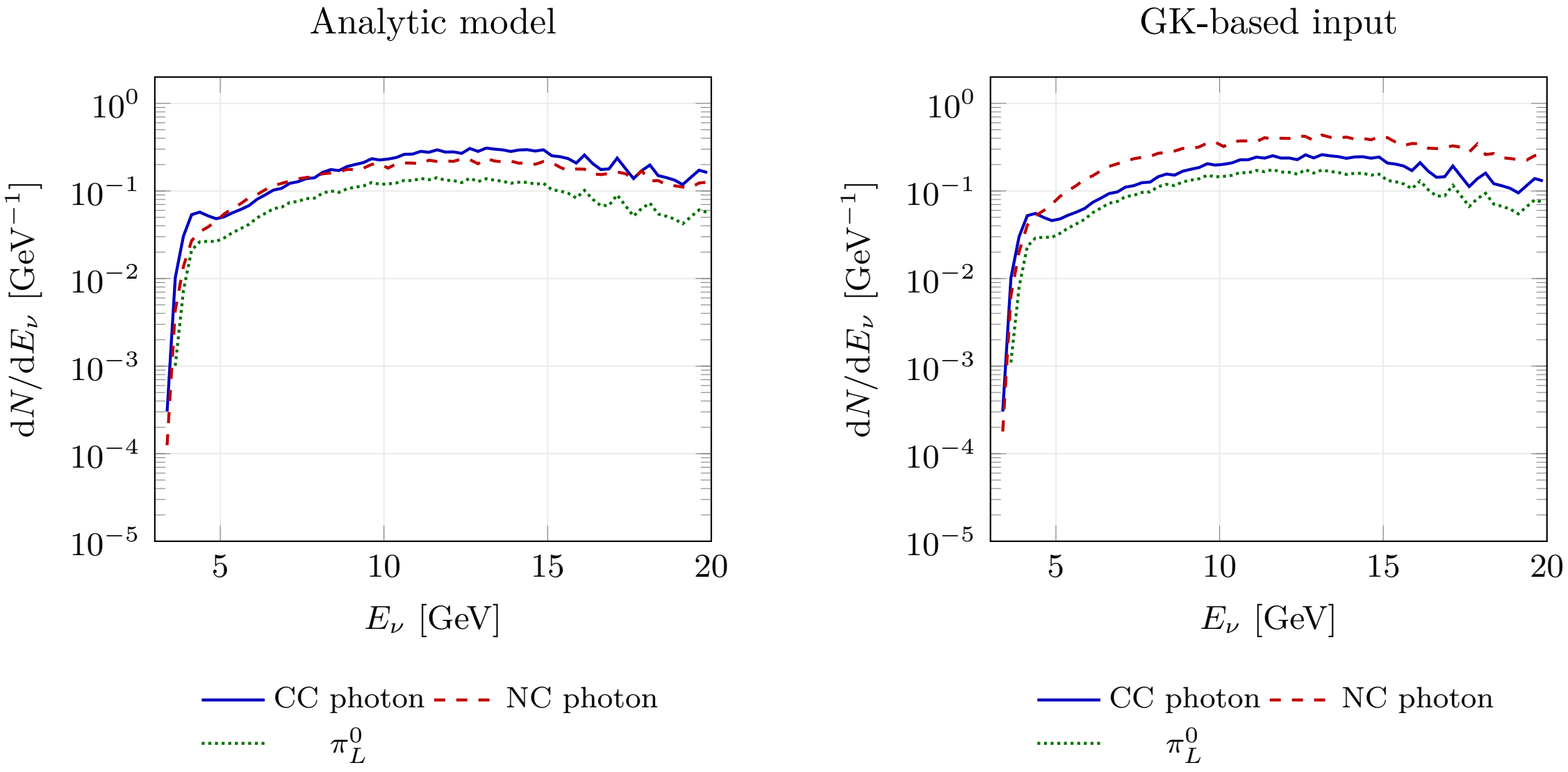

The incident-energy distribution is needed to interpret the flux fold. For a single species it is
\begin{equation}
 \frac{\dd N_c}{\dd E_\nu}
 =N_pN_{\rm POT}\,\varphi_s(E_\nu)\,
 \sigma_{c,s}^{\rm selected}(E_\nu).
 \label{eq:event-energy-distribution}
\end{equation}
For NC photons we sum this expression over incident neutrino and antineutrino species. Figure~\ref{fig:event-energy} and Table~\ref{tab:energy-fractions} use the same $3$--$20$ GeV RHC interval as the headline counts. The higher-energy tail is important even though the incident flux falls: increasing energy opens a larger accepted hard phase space. The fractions in the table are conditional on this interval, rather than fractions of an untruncated beam prediction. The last three columns explicitly show the cumulative counts when the upper energy limit is $10$, $15$ or $20$ GeV. The reference calculation truncates the energy integral at $20$ GeV, although the archived source tables extend to higher energies. No contribution above this boundary is included in the quoted counts, and its size is not evaluated here. Every quoted count remains an explicitly truncated benchmark. Since each complete selected cross section and each incident flux is nonnegative, extending the energy integral can only increase the count:
\begin{equation}
 N_c^{\rm full}=N_c^{3\text{--}20}
 +N_c^{>20}\geq N_c^{3\text{--}20},\qquad N_c^{>20}\geq0.
 \label{eq:truncated-rate-lower-bound}
\end{equation}
The inequality is strict if a nonzero accepted flux is present above $20$ GeV. The stated hard cuts exclude the region below $3$ GeV for the free stationary proton. These are lower bounds within the same specified amplitude, input and selection, not lower bounds on a physical detector yield after uncomputed corrections or reconstruction losses. Approximately $25$--$32\%$ of the calculated counts already arise from $15$--$20$ GeV. The tail beyond $20$ GeV must therefore be evaluated with a complete flux table before interpreting the benchmarks as full-spectrum counts.

\begin{table}[tbp]
\centering
\caption{Energy-tail fractions (percent) and cumulative counts for both inputs. All fractions have the corresponding $3$--$20$ GeV count as denominator; $N_{<E_c}$ integrates from $3$ GeV to $E_c$. Normalization is $10^{21}$ POT and $10^{30}$ free protons. NC photons include both beam signs, and pions are longitudinal with $\mu_R^2=Q^2$.}
\label{tab:energy-fractions}
\small
\begin{tabular}{llrrrrr}
\toprule
Input & Channel & $E>10$ & $E>15$ & $N_{<10}$ & $N_{<15}$ & $N_{<20}$\\
\midrule
Analytic & CC $\gamma$ & 75.9 & 30.1 & 0.742 & 2.148 & 3.074 \\
Analytic & NC $\gamma$ & 71.8 & 29.5 & 0.711 & 1.780 & 2.526 \\
Analytic & $\pi^0_L$ & 70.7 & 24.9 & 0.416 & 1.064 & 1.416 \\
GK-based & CC $\gamma$ & 74.4 & 28.8 & 0.669 & 1.859 & 2.612 \\
GK-based & NC $\gamma$ & 74.1 & 31.9 & 1.204 & 3.170 & 4.659 \\
GK-based & $\pi^0_L$ & 72.0 & 25.9 & 0.490 & 1.298 & 1.752 \\
\bottomrule
\end{tabular}
\end{table}

For NC photons, both beam polarities can be compared because the hydrogen final state is allowed for both neutrinos and antineutrinos. Table~\ref{tab:fhc-nc-comparison} folds each polarity's own spectrum. The FHC spectrum used here starts at $6$ GeV, so both polarities are restricted to the common $6$--$20$ GeV interval for this comparison. It is not a prediction of the full FHC yield and should not be compared directly with an RHC count integrated from $3$ GeV. The fixed exposure is the same POT allocation in each row; the table does not assume equal calendar running or an experimental covariance between polarities.

\begin{table}[tbp]
\centering
\caption{NC photon counts for equal $10^{21}$ POT and $10^{30}$ free protons, restricted in both horn polarities to the common incident-energy range $6<E_\nu<20$ GeV. Neutrinos and antineutrinos are summed over active source flavors. These rows use their own historical FHC or RHC spectrum; they are not the $3$--$20$ GeV headline counts.}
\label{tab:fhc-nc-comparison}
\small
\begin{tabular}{llrrr}
\toprule
Input & Polarity & $N_{\bar\nu}$ & $N_\nu$ & Total\\
\midrule
Analytic & RHC & 0.787 & 1.630 & 2.417 \\
Analytic & FHC & 0.414 & 3.350 & 3.764 \\
GK-based & RHC & 1.369 & 3.118 & 4.486 \\
GK-based & FHC & 0.723 & 6.369 & 7.092 \\
\bottomrule
\end{tabular}
\end{table}

\section{Experimental interpretation and reconstruction}
\label{sec:reconstruction}
The normalization can be related to the hydrogen-target studies for the SAND environment~\cite{DUNEND,SANDDetector2025,SolidHydrogen}. A polypropylene target contains free hydrogen as well as carbon nuclei. A separately measured graphite target permits a normalized carbon contribution to be subtracted. This provides a statistical hydrogen sample, rather than an event-by-event tag of every hydrogen interaction. The published study uses a representative $5$-tonne plastic target with about $0.7$ tonnes of hydrogen~\cite{SolidHydrogen}. We use that documented scenario for a mass scaling; it is not an assertion about a final installed fiducial mass or a demonstrated efficiency for the hard exclusive cuts.

The three channels require different measured final states. Charged-current photons and neutral pions have a charged muon and a recoil neutron. The neutron is needed to test that the event is exclusive and to reconstruct its kinematics; a neutron efficiency cannot be inferred from the elementary cross section. Neutral-current photons instead have a recoil proton and a photon, while the final neutrino escapes. Measuring the two visible particles constrains the incident energy under the hypothesis of scattering on one free proton at rest.

We define the measured proton--photon four-momentum by
\begin{equation}
 h=p'+q'.
 \label{eq:visible-hadronic-momentum}
\end{equation}
We choose the beam as the $z$ direction. Requiring the missing final neutrino to be massless gives
\begin{equation}
 E_\nu^{\rm rec}=\frac{-(h-p)^2}{2(M-h^0+h^z)},\qquad p=(M,\bm0).
 \label{eq:joint-nc-reconstruction}
\end{equation}
This relation assumes a stationary free proton and a complete exclusive final state. Missing particles or target motion change the reconstruction problem.

That neutral-current reconstruction is useful in principle but can amplify measurement errors. The energy formula contains a denominator proportional to $Q^2/E_\nu$. When this quantity is small, a small change in the measured proton--photon four-momentum can produce a much larger change in reconstructed beam energy. The true-energy bins used for our calculation must therefore not be interpreted as demonstrated detector resolution.

The sensitivity of this reconstruction to the measured momenta can be stated explicitly. For true massless-neutrino kinematics, the denominator of Eq.~\eqref{eq:joint-nc-reconstruction} obeys
\begin{equation}
 D_h=2(M-h^0+h^z)=\frac{Q^2}{E_\nu}.
 \label{eq:nc-reconstruction-denominator}
\end{equation}
Differentiation gives
\begin{equation}
 \left\|\nabla_h E_\nu^{\rm rec}\right\|_2
 ={2\sqrt2\,E'_\nu\over D_h}
 ={2\sqrt2\,E_\nu E'_\nu\over Q^2}.
 \label{eq:nc-conditioning}
\end{equation}
The norm is Euclidean over the four measured components of $h$. The outgoing-neutrino energy is
\begin{equation}
 E'_\nu=E_\nu-Q^2/(2Mx_B).
 \label{eq:nc-outgoing-neutrino-energy}
\end{equation}
The norm in Eq.~\eqref{eq:nc-conditioning} measures how strongly errors in the measured momenta can be amplified in the reconstructed neutrino energy. It does not specify the detector's actual momentum resolution. Its values are about $13.8$ at $(E_\nu,x_B,Q^2)=(5,0.35,2)$, $27.7$ at $(10,0.35,4)$ and $415$ at $(20,0.20,2)$ in GeV units. Direct differentiation and exact energy recovery check this identity numerically. As $Q^2/E_\nu$ decreases, this amplification becomes larger. An equation that determines the neutrino energy for perfectly measured particles therefore does not, by itself, establish how precisely an experiment can determine it.

The pion channel must also be separated from a photon sample. A $\pi^0$ normally gives two decay photons; losing one can make it resemble a single-photon event. The detector analysis should assign each event to one reconstructed category and include the probability of moving between categories. Such misidentification is different from the quantum interference of the two single-photon emission mechanisms in Eq.~\eqref{eq:coherent-rate}. Pion decays are not added coherently to the one-photon amplitude, nor should the same exclusive events be added again to an inclusive generator sample that already contains them.

A measurement of a flux-averaged cross section can be compared directly with the prediction for externally specified GPDs. It need not reconstruct their full $x,\xi,t$ dependence. With the small counts in the reference calculation, broad kinematic regions, cross-section limits and comparisons between identifiable final states are the appropriate first observables. Differential measurements require enough events in each accepted bin. The reference counts must also be propagated through the detector response and background subtraction before a running time can be assigned to an experimentally useful sample.

The reference population corresponds to
\begin{equation}
 M_H=N_p m_H\simeq1.67\,\mathrm{tonnes}
 \quad\text{for }N_p=10^{30}.
 \label{eq:hydrogen-reference-mass}
\end{equation}
For the same incident spectrum and cuts, a hydrogen mass of $0.7$ tonnes gives the following counts for the two inputs, before detector losses:
\begin{equation}
 \begin{aligned}
 (N_{\rm CC,\gamma},N_{\rm NC,\gamma},N_{\pi^0,L})_{\rm analytic}
 &\simeq(1.286, 1.057, 0.592),\\
 (N_{\rm CC,\gamma},N_{\rm NC,\gamma},N_{\pi^0,L})_{\rm GK\text{-}based}
 &\simeq(1.093, 1.949, 0.733)
 \end{aligned}
 \quad\text{per }10^{21}\,\mathrm{POT}.
 \label{eq:published-target-counts}
\end{equation}
These values use the reference mass conversion above. They give average interaction counts before reconstruction and selection. Photon identification, recoil-neutron reconstruction, exclusivity and carbon subtraction remain to be applied. The neutron time-of-flight and calorimetric capabilities discussed in Refs.~\cite{SANDDetector2025,CalorimeterNeutrons} motivate a detector study, but do not fix its channel-specific response.

To state what survives selection, let $\bar\epsilon_{c,m}$ be the efficiency averaged over the selected differential cross section for channel $c$ and input $m$. It includes fiducial acceptance, particle reconstruction and the additional experimental selection, with respect to the theoretical cuts already imposed. For the $0.7$-tonne target the signal mean is
\begin{equation}
 S_{c,m}=\bar\epsilon_{c,m}
 \left(\frac{N_{\rm POT}^{\rm RHC}}{10^{21}}\right)
 N_{c,m}^{(0.7)}.
 \label{eq:selected-signal-scaling}
\end{equation}
Here $N_{c,m}^{(0.7)}$ is the corresponding entry of Eq.~\eqref{eq:published-target-counts}. The effective efficiencies generally differ between channels and can differ between GPD inputs because their kinematic distributions differ. The inclusive efficiencies discussed in the cited detector studies do not determine these three efficiencies. We therefore cannot supply a validated number of reconstructed signal events without a dedicated response study.

Table~\ref{tab:selection-scenarios} shows how many signal events would remain for several assumed efficiencies. It assumes $10^{22}$ POT allocated entirely to the antineutrino-enriched mode with the reference spectral shape unchanged. This is an exposure scenario, not a DUNE running schedule or a claim about the available polarity allocation. For transparency a common efficiency is assumed for all three channels and both inputs; the rows vary that assumed efficiency. The pion column continues to refer only to the longitudinal hard contribution. At $20\%$ efficiency, even this exposure leaves only approximately one to four events per channel. At the original $10^{21}$ POT all entries are smaller by a factor of ten. Efficiencies obtained in a future detector study can be substituted independently in Eq.~\eqref{eq:selected-signal-scaling}.

\begin{table}[tbp]
\centering
\caption{Conditional selected signal means for $0.7$ tonnes of hydrogen, $10^{22}$ RHC POT and the same $3$--$20$ GeV spectrum and theoretical cuts. Each pair is analytic/GK-based. The efficiencies are assumed common values for illustration, not simulated or measured DUNE efficiencies. Backgrounds and migrations between categories are not included.}
\label{tab:selection-scenarios}
\small
\begin{tabular}{rrrr}
\toprule
Assumed efficiency & CC photon & NC photon & Longitudinal $\pi^0$\\
\midrule
$100\%$ & $12.86/10.93$ & $10.57/19.49$ & $5.92/7.33$\\
$50\%$  & $6.43/5.46$   & $5.28/9.74$   & $2.96/3.66$\\
$20\%$  & $2.57/2.19$   & $2.11/3.90$   & $1.18/1.47$\\
$10\%$  & $1.29/1.09$   & $1.06/1.95$   & $0.59/0.73$\\
\bottomrule
\end{tabular}
\end{table}

We first compare the two predictions assuming that the final states can be identified separately and that the efficiencies and average backgrounds are known. Let $n_c$ be the observed count in channel $c$, and $B_c$ its expected background. The analytic and GK-based inputs are denoted by $A$ and $G$. The Poisson probability of the observed counts, $\mathcal L_m$, and a measure of the difference between the predictions, $q_{G:A}$, are
\begin{equation}
 \begin{aligned}
 \mathcal L_m&=\prod_c
 \frac{\lambda_{c,m}^{n_c}e^{-\lambda_{c,m}}}{n_c!},
 &\lambda_{c,m}&=S_{c,m}+B_c,\\
 q_{G:A}&\equiv2\,\mathbb E_G
 \left[\ln\frac{\mathcal L_G}{\mathcal L_A}\right]\\
 &=2\sum_c\left[
 \lambda_{c,A}-\lambda_{c,G}
 +\lambda_{c,G}\ln\frac{\lambda_{c,G}}{\lambda_{c,A}}
 \right].
 \end{aligned}
 \label{eq:counting-information}
\end{equation}
Here $\lambda_{c,m}$ is the total expected count, including background, predicted by input $m$. The expectation $\mathbb E_G$ averages over repetitions of the measurement assuming the GK-based prediction. If the two predictions coincide, $q_{G:A}=0$; a larger value means that their event counts are easier to distinguish. The reverse comparison $q_{A:G}$ assumes the analytic prediction instead. These quantities compare two specified inputs and do not measure the uncertainty of an extracted GPD. With so few events, converting $\sqrt q$ directly into a number of standard deviations would be unreliable. We therefore also calculate the event-count probabilities explicitly below. An experimental comparison must additionally account for uncertainties in efficiencies, fluxes and backgrounds, using independent measurements to constrain them.

For the $20\%$ efficiency row, assuming no background and no uncertainty in the normalization, the CC photon, NC photon and longitudinal pion contributions to $q_{G:A}$ are $0.061$, $1.202$ and $0.062$, respectively. They sum to $1.325$; assuming the analytic input instead gives $q_{A:G}=1.103$. More than $90\%$ of this difference between predicted counts comes from NC photons. With perfect efficiency, the combined value would be $q_{G:A}=6.627$. Adding the pion channel in this way assumes that its longitudinal contribution can be separated and that the omitted terms can be assessed. These numbers describe a comparison under the stated assumptions; they do not establish what a detector can achieve or rule out information from other observables.

The NC example gives a direct interpretation of the small sample. At $20\%$ efficiency, the two inputs predict averages of $2.113$ and $3.897$ events. An experiment records an integer count, which fluctuates from one repetition to another. If the analytic prediction is correct, the probability of observing six or more events is $2.10\%$, whereas the probability of five or more is about $6.4\%$. Six is therefore the smallest integer threshold for which the chance of rejecting a correct analytic prediction is below $5\%$. However, if the GK-based prediction is correct, six or more events occur in only $19.9\%$ of repetitions, about one in five. In most repetitions this counting rule would consequently fail to distinguish the inputs, even with no background. Observing fewer than six events would not establish that the analytic input is correct. The example concerns the total NC count under the stated assumptions, rather than a determination of the full GPDs.

Background events make the two predictions harder to distinguish because they also fluctuate. For example, assume that the average background equals the GK-based signal in each channel and is known exactly. The combined $q_{G:A}$ at $20\%$ efficiency then decreases from $1.325$ to $0.545$. This assumed background illustrates its effect; it is not a DUNE background prediction. An uncertain background would require additional control measurements. The hydrogen measurement has a related limitation: subtracting the average carbon contribution does not remove the statistical fluctuations in the plastic and graphite samples.

For independent plastic and graphite event counts, a simplified subtraction obeys
\begin{equation}
 \widehat N_H=N_{\rm CH_2}-c_C N_C,
 \qquad
 \operatorname{Var}(\widehat N_H)=N_{\rm CH_2}+c_C^2N_C.
 \label{eq:carbon-subtraction-variance}
\end{equation}
Here $c_C$ includes the relative carbon populations, exposures and response normalization. The expression assumes Poisson counts and a known subtraction coefficient. Uncertainty in that coefficient and imperfectly matched acceptance add further contributions. Efficiencies and purities reported for inclusive or low-virtuality topologies cannot be transferred to the present hard selection without a response calculation. When these samples contain few events, their two integer counts should be compared with their predicted Poisson probabilities separately, including the uncertainties in efficiency and relative normalization. Their subtracted difference is not itself a Poisson count.

For this reference beam and hard selection, the first experimental objectives would be a search for exclusive-photon events above background, a cross section averaged over a broad accepted region if enough events remain, or an upper limit. A differential GPD extraction, longitudinal--transverse separation or precision comparison of the two input models is not supported by the counting examples. As a simple limiting case, zero observed events with zero known background gives the one-sided $90\%$ Poisson signal limit
\begin{equation}
 S_{90}=-\ln(0.10)=2.303.
 \label{eq:zero-count-limit}
\end{equation}
Converting it to a cross-section limit still requires the measured exposure, efficiency and flux normalization. This example does not apply unchanged after carbon subtraction or with uncertain backgrounds. A full-spectrum calculation, a different beam configuration or a different hard selection could alter the available sample, but needs its own cross sections and response assessment; the $3$--$20$ GeV scenarios above cannot establish a limit on all future DUNE possibilities.

To separate the elementary beam-sign dependence from the spectral weighting, Table~\ref{tab:nc-fixed-ratios} gives $\sigma_\nu^{\rm selected}(E)/\sigma_{\bar\nu}^{\rm selected}(E)$ at the same energy and identical NC cuts, without a flux fold. The fixed-energy ratios are about two to three, substantially smaller than the analytic flux-averaged ratio of $11.1$. The harder residual-neutrino spectrum therefore supplies a substantial additional enhancement. These two effects should not be identified with one another.

\begin{table}[tbp]
\centering
\caption{Fixed-energy NC photon ratios on a proton with the same accepted region in numerator and denominator. The $15$ GeV point is integrated directly, not interpolated from adjacent energy nodes.}
\label{tab:nc-fixed-ratios}
\begin{tabular}{rrr}
\toprule
$E_\nu$ [GeV] & Analytic & GK-based\\
\midrule
6 & 2.953 & 3.076 \\
10 & 2.479 & 2.677 \\
15 & 2.130 & 2.361 \\
\bottomrule
\end{tabular}
\end{table}

The NC normalization also depends on the residual neutrino component of the RHC beam. In the $3$--$20$ GeV spectrum used here, neutrinos supply $15.7\%$ of the fluence and $67.2\%$ of the analytic NC count. The corresponding separately flux-averaged selected cross sections have ratio $11.1$. The GK-based input gives a neutrino count fraction of $69.3\%$. These fractions depend on the chosen hadronic input as well as the spectrum. If only the residual-neutrino normalization changes, the analytic model gives the first-order response
\begin{equation}
 \frac{\delta N_{\rm NC}}{N_{\rm NC}}
 \simeq0.672\,
 \frac{\delta\varphi_\nu}{\varphi_\nu}.
 \label{eq:nc-wrong-sign-response}
\end{equation}
The coefficient is simply the neutrino count fraction, $N_\nu/(N_\nu+N_{\bar\nu})$; it becomes approximately $0.693$ for the GK-based input. A flux-shape uncertainty requires the full energy-dependent fold. We do not supply an experimental flux covariance or infer one from this normalization response.

At the DUNE near-detector baseline of approximately $574$ m, standard three-flavor oscillations are negligible over the energy range considered~\cite{DUNEND}. We therefore use the unoscillated near-site spectra, retaining their intrinsic neutrino and antineutrino flavor components. These components arise from particle decays in the beam source. The calculated rates describe exclusive scattering at the near detector.

\section{Conclusions}
\label{sec:summary}
We have evaluated reference cross sections for exclusive charged-current photons, neutral-current photons and longitudinal neutral pions in a common free-proton near-detector setting. The photon calculation retains the coherent sum of hadronic emission and charged-lepton radiation, with local moments normalized consistently and the established electromagnetic Ward identity enforced. Its integrated decomposition quantifies the hadronic, radiation and interference terms in a stated conserved prescription. These components must not be interpreted as independent positive experimental samples.

Both complete input rows are essential to the interpretation. At $10^{21}$ POT and $10^{30}$ free protons, the analytic model gives approximately $(3.1, 2.5, 1.4)$ CC photon, NC photon and longitudinal-pion interactions, while the GK-based input gives $(2.6, 4.7, 1.8)$. Pions use $\mu_R^2=Q^2$; scale changes to $Q^2/2$ and $2Q^2$ give intervals $[1.05,2.01]$ and $[1.30,2.49]$ for the two pion counts. These are separate scale tests, not complete theory uncertainties. The reference population is about $1.7$ tonnes of hydrogen. A published $0.7$-tonne scenario gives about $(1.3, 1.1, 0.6)$ and $(1.1, 1.9, 0.7)$, respectively, before losses and backgrounds. For an illustrative $10^{22}$ RHC POT and $20\%$ efficiency, the corresponding selected signal means are only $(2.57,2.11,1.18)$ and $(2.19,3.90,1.47)$. Even if the GK-based input is correct and there is no background, the NC count would cross the stated threshold for rejecting the analytic input in only $19.9\%$ of repetitions, about one in five. Thus this reference scenario supports a rare-process search or broad-bin limit, rather than a claimed determination of the GPDs or a robust separation of these two inputs. The assumed efficiency is not a detector result; a calendar duration additionally requires a specified polarity allocation and delivery schedule.

The analytic model functions have no empirical small-$x$ justification and are not singled out as the preferred physical prediction. The NC forward-input/transfer-law matrix displays a large interaction: the transfer effect changes sign between the two forward inputs. The same input change also increases the CC hadronic square and its destructive interference, explaining why the total can decrease. At $a_2=0.10$, CC photon counts increase by about $15\%$ for the analytic model and $20\%$ for GK, while longitudinal-pion counts increase by about $38\%$ for each. These responses are comparable to the original CC difference between the two inputs. The value $0.22$ remains a larger historical comparison. With the GK transition moments matched to the reference dipoles and PCAC expression, the CC photon count becomes $1.769$, a $-42.5\%$ difference from the analytic result at identical local currents. About $98\%$ of this difference comes from the signed interference term. The normalized real overlap changes from $-0.359$ to $-0.630$; this measures coherent overlap rather than a uniquely determined relative phase. The literal public pole has a skewness-dependent first moment and is reported only as a pointwise code diagnostic; the separately defined $t$-only pion-vertex row provides a local-current-consistent alternative. These tests neither establish leading-twist dominance at DUNE nor fix an independently variable regular contribution.

The local-current checks compare the models' axial radii and muon-capture couplings with published determinations, but do not establish a global form-factor fit over the selected transfer range. Likewise, the existing weak-process twist-three calculation motivates neither an assumed order-one transverse enhancement nor a universal few-percent error for our low-$Q^2$ flux fold. Since about three quarters of the pion yield lies below $3.5\,\mathrm{GeV}^2$, that channel remains explicitly a longitudinal benchmark. The electromagnetic-kernel and independent Bethe--Heitler checks, the internal meson spin-sum and measure checks, and the numerical convergence tests constrain the implementation. They do not calculate omitted higher orders, transverse pion production or nucleon power corrections. The integrated prescription and scale variations expose selected dependencies rather than bound all those terms. The positive omitted-energy contribution makes the truncated counts lower bounds on the same model integrated over the full spectrum, with strict increase for nonzero accepted flux above $20$ GeV. This statement is not a bound on omitted theory corrections or detector yields. The reference cross sections provide a starting point for phenomenological input and detector studies, with the small selected sample and the present theoretical limits kept explicit.

\section*{Acknowledgements}
This work is supported by INFN under the Iniziativa Specifica QG-sky.

\appendix
\section*{Appendices}
The hadronic input and numerical validation checks are specified below, followed by the published beam-flux inputs and their conversion into an effective neutrino--proton luminosity. Together these details fix the conventions and normalization used for the reference rates.

\section{Input conventions and numerical validation}
\label{app:validation}\label{app:benchmarks}
The calculations use one common operator normalization and distinguish numerical implementation checks from estimates of physical accuracy. This appendix specifies the phenomenological input and the amplitude and integration checks used for the reported rates.

\subsection{Phenomenological comparison input}
The regular $H,E,\widetilde H$ and $\widetilde E$ inputs follow the quark parametrizations summarized in Ref.~\cite{GK2013}, with the valence and sea $E$ choice documented in Ref.~\cite{GK2009} and the public implementation~\cite{PARTONS}. They are evaluated at $\mu^2=4\,\mathrm{GeV}^2$ and are not evolved. We retain only $u,d$ quarks, so the NC comparison does not include a strange-quark sea. The regular valence distributions use profile exponent one; vector sea distributions use exponent two. The vector sea is odd in $x$, is equal for $u$ and $d$, and has vanishing vector first moment. Polarized sea distributions are zero in this specified input.

At zero transfer, the approximate valence $H$ functions are proportional to
\begin{equation}
 \begin{aligned}
 h_v^u(\beta)&\propto\beta^{-0.48}(1-\beta)^3
 (1.52+2.88\sqrt\beta),\\
 h_v^d(\beta)&\propto\beta^{-0.48}(1-\beta)^3
 (0.76+3.11\sqrt\beta-3.99\beta).
 \end{aligned}
 \label{eq:gk-valence-H}
\end{equation}
We normalize their integrals to two and one, respectively; the unadjusted approximate integrals are $1.99159$ and $1.00355$. The forward $E$ functions have beta powers $4$ and $5.6$, a common small-$\beta$ power $-0.48$, and integrals $\kappa_u=1.673$, $\kappa_d=-2.033$. The regular $\widetilde H$ functions have the same small-$\beta$ power and $(1-\beta)^3$, with polynomial coefficients $(0.170,1.340,0.120)$ and $(-0.320,-1.427,0.692)$ in powers $1,\beta,\beta^2$; their integrals are $0.926$ and $-0.341$. The regular $\widetilde E$ inputs are
\begin{equation}
 \widetilde e_{\rm reg}^u(\beta)=14\beta^{-0.48}(1-\beta)^5,
 \qquad
 \widetilde e_{\rm reg}^d(\beta)=4\beta^{-0.48}(1-\beta)^5.
 \label{eq:gk-regular-Et}
\end{equation}
In Eq.~\eqref{eq:regge-input-correlation}, the valence vector distributions have $(b,\alpha')=(0,0.9\,\mathrm{GeV}^{-2})$, the regular $\widetilde H$ has $(0,0.45\,\mathrm{GeV}^{-2})$, and regular $\widetilde E$ has $(0.9,0.45)\,\mathrm{GeV}^{-2}$. The common vector sea uses profile exponent two and
\begin{equation}
 \begin{aligned}
 h_{\rm sea}^{u,d}(\beta)
 &=1.68\beta^{-1.10}(1-\beta)^5\\
 &\quad\times(0.123-0.327\sqrt\beta+0.692\beta-0.486\beta^{3/2}),\\
 e_{\rm sea}^{u,d}(\beta)&=-0.155\beta^{-1.10}(1-\beta)^7,\\
 \alpha'_{\rm sea}&=0.15\,\mathrm{GeV}^{-2},\\
 b_{\rm sea}&=\left[2.58+0.25\ln\!\frac{0.880354}{0.880354+4}\right]\mathrm{GeV}^{-2}.
 \end{aligned}
 \label{eq:gk-vector-sea}
\end{equation}
For the vector sea, the positive- and negative-$\beta$ terms are combined before integration in the central region. Their cancellation is needed at the small-$\beta$ endpoint; separately divergent contributions are not integrated independently.

For both input families, the pole part is the normalized expression in Eq.~\eqref{eq:main-gpd-pion-pole}, with the axial form factor obtained from that family's $\widetilde H$ moment. In the GK-based input, the local $G_P$ additionally includes the moment of regular $\widetilde E$. The reference rows do not import the public pion-vertex prescription; its literal-code and separately defined $t$-only rate tests are given in Table~\ref{tab:matched-moment-pole-rates}. This common pole prescription, the valence charge normalization and the stated small Pauli-normalization adjustment define the changes from the public numerical implementation tested in Tables~\ref{tab:public-gpd-comparison} and \ref{tab:public-cff-comparison}. The resulting weak rates are not attributed to an unchanged GK fit. No rho-pole term, gluon distribution, fitted parameter covariance or D-term variation is added.

\subsection{Amplitude and integration checks}
\label{sec:bench}\label{app:lepton-masses}
A fixed-point comparison prevents confusion between a free-neutron neutrino benchmark and the free-proton antineutrino reaction. At $E_\nu=10$ GeV, $x_B=0.35$, $Q^2=4\,\mathrm{GeV}^2$ and $t=-0.25\,\mathrm{GeV}^2$, the analytic model gives the azimuth-integrated differential rates
\begin{equation}
 \begin{aligned}
 \frac{\dd^3\sigma(\nu_\mu n\to\mu^-p\gamma)}{\dd x_B\,\dd Q^2\,\dd t}
 &\simeq2.7464\times10^{-41}\,\mathrm{cm}^2\,\mathrm{GeV}^{-4},\\
 \frac{\dd^3\sigma(\bar\nu_\mu p\to\mu^+n\gamma)}{\dd x_B\,\dd Q^2\,\dd t}
 &\simeq4.4639\times10^{-42}\,\mathrm{cm}^2\,\mathrm{GeV}^{-4}.
 \end{aligned}
 \label{eq:explicit-charge-benchmarks}
\end{equation}
Both retain the physical muon mass and the stated isolation cut. Their massless-muon limits are $2.7506\times10^{-41}$ and $4.4726\times10^{-42}$ in the same units. The mass effect is small here, but the channel difference is substantial. The photon curves in the main text use the antineutrino--proton reaction and a finite muon mass.

The neutral weak hard tensor is checked with independent quark traces for vector and axial couplings. Setting the axial coupling to zero and assigning the electromagnetic charge at both vertices recovers the vector electromagnetic coefficient, including its relative pole prescriptions. The largest tested absolute hard-kernel difference is below $10^{-12}$. Separately, a direct electromagnetic spinor calculation with both incoming- and outgoing-electron Bethe--Heitler diagrams is compared with the unpolarized expression implemented in Gepard~\cite{Gepard,BMK}. With identical constant Dirac and Pauli form factors, proton mass and azimuth convention, the nine tested points agree to better than $10^{-10}$ relatively. The electron and nucleon spin averages are included. This exact Bethe--Heitler check and the hard electromagnetic tensor check test complementary parts of the implementation. A further pure-$H$ electromagnetic benchmark uses
\begin{equation}
 \mathcal H=2,\qquad \mathcal E=\widetilde{\mathcal H}=\widetilde{\mathcal E}=0.
 \label{eq:em-validation-cffs}
\end{equation}
It includes both lepton diagrams and their interference with Compton scattering, and approaches the published leading-twist result as $Q^2$ increases at fixed $x_B,y,t,\phi$. At the largest formal test scale, $Q^2=8192\,\mathrm{GeV}^2$, the squared-Compton and interference terms differ by about $0.11\%$ and $0.34\%$, while the coherent total differs by less than $6\times10^{-6}$ relatively. These high-scale points test conventions and normalization, not DUNE kinematic access. Finite-power prescriptions differ at moderate scales, so this limit check is not used as a physical error estimate for the DUNE rates.

For the pion channel, the symmetric flavor numerator is checked against Eq.~\eqref{eq:neutral-pion-kernel-derivation}. Its spin sum agrees with independent Dirac traces at nonzero recoil to better than $10^{-12}$. The matched configuration of Eqs.~\eqref{eq:matched-pion-pole-switch}--\eqref{eq:matched-pion-pole-rates} independently evaluates the published spinor amplitude and measure with the same complex CFFs. These internal tests do not independently validate their common absolute hard normalization; the pion rates adopt the leading-order formulas of Ref.~\cite{PireMeson2017}.

The analytic convolutions satisfy the first three moment constraints to $10^{-12}$ in their benchmark checks. Photon Ward identities, physical-versus-covariant polarization sums and independent spinor-versus-trace comparisons hold to round-off at the tested points. In the GK-based implementation, the tested regular first moments agree with the analytic beta-function integrals to about $1.4\times10^{-8}$ in absolute units. Increasing the convolution order from $64$ to $96$ changes the tested pole integrals by at most $1.3\times10^{-6}$ relatively.

The integration tests cover both input families, the matched local moments and the pole alternatives. Direct integration reproduces the hybrid first moments with a maximum absolute residual of $2.2\times10^{-9}$. The matched-current radiation square equals that of the analytic model to numerical precision. Increasing the phase-space cubature from order three to four and the photon azimuth order from four to six at $5$ and $10$ GeV changes the tested CC photon and longitudinal-pion rates by at most $0.063\%$ and $0.054\%$, respectively. The tested NC replacement integrals change by less than $0.005\%$ under the cubature increase. Coarsening the energy grid changes the folded NC and pion counts by less than $0.74\%$ and $1.32\%$. These checks quantify numerical stability, not hadronic or power-correction uncertainties.

\section{Published flux inputs and effective neutrino luminosity}
\label{app:luminosity}
The event counts in this paper use a published beam prediction as an external input. The near-detector conceptual design report describes the flux and cross-section measurement program~\cite{DUNEND}. The numerical spectrum used here is the GLoBES-format near-site flux from the public November 2017 G4LBNF release, associated with the beam design used for the DUNE technical design report~\cite{DUNEFlux2017,DUNETDRPhysics,DUNEFlux}. We cite the report and the numerical release separately: the tabulated values, rather than a digitization of a report figure, determine our flux integrals. The near-site tables are archived among the ancillary files of Ref.~\cite{DUNEFluxDocumentation}. This appendix records their normalization and its conversion into an effective neutrino--proton luminosity.

The incident flux is supplied by a beam calculation, which propagates secondary hadrons and their neutrino decays to a specified observation location. Detector response enters subsequently when the incident neutrinos interact and the final particles are reconstructed. Section~II of the simulation report documents a nominal near-site location $574$ m downstream of the start of Horn~1, separate FHC and RHC spectra, and GLoBES differential-flux units of neutrinos per GeV, per square metre and per POT~\cite{DUNEFluxDocumentation}. Our benchmark uses the RHC near-site table in the \texttt{OptimizedEngineeredNov2017} release, with G4LBNF version \texttt{v3r5p4} and the \texttt{QGSP\_BERT} hadron-production model~\cite{DUNEFlux2017}. 
Let $s$ label a neutrino or antineutrino species and $r$ the horn polarity. The spectrum per accelerator proton is
\begin{equation}
 \begin{aligned}
 \varphi_s^{(r)}(E_\nu,\bm b)
 &=\frac{1}{N_{\rm POT}^{(r)}}
 \frac{\dd^2N_{s,\rm cross}^{(r)}}{\dd A_\perp\,\dd E_\nu},\\
 [\varphi_s^{(r)}]&=\mathrm{cm}^{-2}\mathrm{GeV}^{-1}\mathrm{POT}^{-1}.
 \end{aligned}
 \label{eq:lumi-flux-definition}
\end{equation}
Here $\bm b$ specifies a transverse position and $\dd A_\perp$ is an area element perpendicular to the beam at the detector. The numerator counts neutrinos crossing that surface, including those that never interact. The area is therefore neither the production-target area nor the microscopic interaction cross section. The published normalization already includes the propagation geometry; no additional geometrical dilution factor is applied to it. For a specified spectrum that scales with proton delivery, the accumulated exposure and fluence are
\begin{equation}
 \begin{aligned}
 N_{\rm POT}^{(r)}(T)&=\int_0^T\dd t\,
                  \dot N_{\rm POT}^{(r)}(t),\\
 \Phi_s^{(r)}(E_\nu)&=N_{\rm POT}^{(r)}\,
                      \overline\varphi_s^{(r)}(E_\nu).
 \end{aligned}
 \label{eq:lumi-exposure-fluence}
\end{equation}
The second line has units $\mathrm{cm}^{-2}\mathrm{GeV}^{-1}$. The bar denotes a spectrum representative of the scattering target. More generally, for a nonuniform beam it is the proton-density-weighted average
\begin{equation}
 \begin{aligned}
 \overline\varphi_s^{(r)}(E_\nu)
 &=\frac{1}{N_p}\int_V\dd^3\bm r\,
 n_p(\bm r)\varphi_s^{(r)}(E_\nu,\bm r),\\
 N_p&=\int_V\dd^3\bm r\,n_p(\bm r).
 \end{aligned}
 \label{eq:lumi-target-average}
\end{equation}
The density $n_p$ counts free target protons per volume. The present reference uses the nominal published near-site spectrum as representative of the target; it does not perform the spatial weighting for a particular SAND fiducial geometry. In either case, multiplying the target-averaged fluence by $N_p$ accounts for the scattering material. Multiplying again by the detector's transverse area would count the geometry twice.

For an incident-energy interval $\mathcal I$, define the effective integrated luminosity for species $s$ by
\begin{equation}
 \begin{aligned}
 \mathcal L_s^{(r)}(\mathcal I)
 &=N_pN_{\rm POT}^{(r)}\int_{\mathcal I}\dd E_\nu\,
                       \overline\varphi_s^{(r)}(E_\nu),\\
 1\,\mathrm{fb}&=10^{-39}\,\mathrm{cm}^2,
 \qquad 1\,\mathrm{fb}^{-1}=10^{39}\,\mathrm{cm}^{-2}.
 \end{aligned}
 \label{eq:lumi-definition}
\end{equation}
This is a neutrino--proton exposure. It is not obtained from the accelerator proton count alone: the neutrino yield and its transport to the near site are contained in $\varphi_s^{(r)}$. Because the beam is broad in energy, a single integrated luminosity must be used with a consistently flux-averaged cross section. For one incident species and unit detector response,
\begin{equation}
 \begin{aligned}
 \langle\sigma_{c,s}\rangle_{\varphi_s}
 &=\frac{\displaystyle\int_{\mathcal I}\dd E_\nu\,
       \overline\varphi_s^{(r)}(E_\nu)\sigma_{c,s}^{\rm selected}(E_\nu)}
       {\displaystyle\int_{\mathcal I}\dd E_\nu\,
       \overline\varphi_s^{(r)}(E_\nu)},\\
 N_{c,s}&=\mathcal L_s^{(r)}\langle\sigma_{c,s}\rangle_{\varphi_s}.
 \end{aligned}
 \label{eq:lumi-averaged-rate}
\end{equation}
Here $c$ labels the selected reaction. With several incident species, their flux-weighted rates must be summed. A total-flux average can also be defined, but its cross section is specific to that species mixture. The separate neutrino and antineutrino luminosities are not interchangeable.

For the numerical example, the RHC near-site excerpt used here has $68$ bins of width $0.25$ GeV covering $3<E_\nu<20$ GeV, with centers from $3.125$ to $19.875$ GeV. We treat each tabulated differential flux as constant within its bin. Conversion from the published inverse-square-metre units to inverse-square-centimetre units multiplies the flux by $10^{-4}$. Summing the bin densities times their widths gives
\begin{equation}
 \int_{3\,\mathrm{GeV}}^{20\,\mathrm{GeV}}\dd E_\nu\,
 \varphi_{\bar\nu_\mu}^{\rm RHC}(E_\nu)
 \simeq2.24894\times10^{-8}\,
 \mathrm{cm}^{-2}\mathrm{POT}^{-1}.
 \label{eq:lumi-antinu-integral}
\end{equation}
At the manuscript's reference values $N_{\rm POT}=10^{21}$ and $N_p=10^{30}$, this implies
\begin{equation}
 \begin{aligned}
 \int_{\mathcal I}\dd E_\nu\,\Phi_{\bar\nu_\mu}^{\rm RHC}(E_\nu)
 &\simeq2.24894\times10^{13}\,\mathrm{cm}^{-2},\\
 \mathcal L_{\bar\nu_\mu p}^{\rm RHC}
 &\simeq2.24894\times10^{43}\,\mathrm{cm}^{-2}
  =2.24894\times10^4\,\mathrm{fb}^{-1}.
 \end{aligned}
 \label{eq:lumi-antinu-numerical}
\end{equation}
These values refer only to the incident-energy interval. The virtuality, invariant-mass, recoil, produced-particle energy and isolation cuts are included in $\sigma^{\rm selected}$, rather than imposed again on the incident flux. The large luminosity in inverse femtobarns is consistent with a small selected count because the corresponding exclusive cross sections are small. Dividing the existing charged-current counts by this luminosity gives
\begin{equation}
 \begin{aligned}
 \langle\sigma_{\rm CC,\gamma}\rangle_{\varphi_{\bar\nu_\mu}}
 &\simeq1.36704\times10^{-4}\,\mathrm{fb},\\
 \langle\sigma_{\rm CC,\pi^0}\rangle_{\varphi_{\bar\nu_\mu}}
 &\simeq6.29699\times10^{-5}\,\mathrm{fb}.
 \end{aligned}
 \label{eq:lumi-selected-cross-sections}
\end{equation}
Multiplication by Eq.~\eqref{eq:lumi-antinu-numerical} reproduces approximately $3.07439$ photon and $1.41616$ longitudinal neutral-pion interactions at $\mu_R^2=Q^2$. These averages describe the flux fold; they are not cross sections at a single representative energy.

For the neutral-current sample, summing the source components of the same flux table gives
\begin{equation}
 \begin{aligned}
 \int_{3\,\mathrm{GeV}}^{20\,\mathrm{GeV}}\dd E\,
 \varphi_{\nu+\bar\nu}^{\rm RHC}(E)
 &\simeq2.70661\times10^{-8}\,\mathrm{cm}^{-2}\mathrm{POT}^{-1},\\
 \mathcal L_{\nu+\bar\nu,p}^{\rm RHC}
 &\simeq2.70661\times10^4\,\mathrm{fb}^{-1},\\
 \langle\sigma_{\rm NC,\gamma}\rangle_{\varphi_{\nu+\bar\nu}}
 &\simeq9.33345\times10^{-5}\,\mathrm{fb}.
 \end{aligned}
 \label{eq:nc-mixture-luminosity}
\end{equation}
The luminosity uses the reference exposure and target population. Multiplying the mixture-averaged selected cross section by it gives $2.52620$ interactions for the analytic model. This average includes the different neutrino and antineutrino cross sections with their RHC spectral weights.

The reference proton count is independent of the assumed accelerator exposure and is not an assertion about the installed free-hydrogen mass. Likewise, converting POT into running years requires an explicit annual delivery and allocation between horn polarities. The historical beam specification quotes $1.1\times10^{21}$ POT per year at $120$ GeV and $1.2$ MW~\cite{DUNETDRPhysics,DUNEFlux}; it is a reference operating assumption, not a guaranteed exposure for each polarity. Ramp-up, operating time and polarity allocation must be specified before assigning a calendar duration to any luminosity.

Finally, a future measurement constrains the beam prediction using control reactions, including neutrino--electron scattering with a precisely calculable cross section~\cite{DUNEND,NuElectronFlux}. The use of this reaction as a flux constraint has been demonstrated experimentally~\cite{MINERvAFlux}. That independent calibration distinguishes a flux constraint from an extraction of the rare photon or pion cross section itself. Our calculation uses the published central beam spectrum without a fitted flux covariance. Detector efficiency, exclusivity, neutron reconstruction and carbon subtraction enter the conversion to selected signal counts and are not supplied by the incident-flux file. Additional digits in this appendix document that normalization; they do not imply a corresponding theoretical accuracy.

\end{document}